%% file: main.tex
\documentclass[letterpaper,twocolumn,10pt]{article}
\usepackage{usenix}

\usepackage{tikz}
\usepackage{amsmath}

\usepackage{xspace}
\usepackage{listings}
\usepackage{multirow}
\usepackage{pgfplots,pgfplotstable}
\usepackage{pifont}
\usepackage{pdfpages}
\usepackage[colorinlistoftodos]{todonotes}
\usepackage[normalem]{ulem}
\usepackage{zlmtt}
\usepackage[fixed]{fontawesome5}
\usepackage[flushleft]{threeparttable}
\usepackage[most]{tcolorbox}
\usepackage{colortbl}
\usepackage{tikzpeople}
\usepackage{graphicx}
\usepackage{fontawesome5}
\usepackage{xcolor}
\usetikzlibrary{tikzmark, shapes,calendar,matrix,calc,fit, decorations, overlay-beamer-styles, positioning, decorations,snakes, decorations.pathreplacing, backgrounds, patterns, patterns.meta, arrows.meta, shadows}
\usepackage{pgf-pie}
\input{sections/macros.tex}
\input{snippets/listing_config.tex}
\usepackage{forest}
\usepackage{adjustbox}
\usepackage{enumitem}
\usepackage{balance}
\usepackage{booktabs}
\usepackage{tabularx}
\usepackage{stfloats}
\usepackage{subcaption}
\usepackage{array}
\usepackage{xurl}

\usepackage{filecontents}

\begin{document}

\date{}

\title{\Large \bf Playing with Fire: A Systematic Study of\\ Infrastructure-as-Code Security and its Ecosystem}

\author{
  {\rm Mojtaba Moazen\textsuperscript{*}}\\
  KTH Royal Institute of Technology\\
  \and
  {\rm David Spielmann\textsuperscript{*}}\\
  University of St.\ Gallen
  \and
  {\rm Luca Di Grazia}\\
  University of St.\ Gallen
  \and
  {\rm Matteo Biagiola}\\
  University of St.\ Gallen\\
  Universit\`{a} della Svizzera italiana
  \and
  {\rm Guido Salvaneschi}\\
  University of St.\ Gallen
  \and
  {\rm Musard Balliu}\\
  KTH Royal Institute of Technology
}
\maketitle
\begingroup
\renewcommand\thefootnote{\fnsymbol{footnote}}%
\NoHyper\footnotetext[1]{These authors contributed equally to this work.}\endNoHyper
\endgroup

\begin{abstract}
Infrastructure as Code has become the standard for managing cloud infrastructure, yet its security implications have received limited systematic attention.
We present the first systematic security analysis of the Terraform ecosystem, grounded in its architecture, execution lifecycle, and trust boundaries.
We identify five threat classes spanning supply chain, input and control plane, runtime execution, core artifact, and state/backend compromise, and validate their feasibility through proof-of-concept exploits. Our analysis shows that security depends critically on how attacker-controlled inputs propagate to security-sensitive operations across Terraform modules. 

We therefore design and implement \ToolName, a configurable inter-module static analyzer for source-to-sink reachability.
 \rev{We evaluate \ToolName on 75 selected repositories maintained by Amazon, Google, and Microsoft. \ToolName identifies 162 candidate paths in 49 repositories, of which manual validation confirms 144 vulnerable flows in 47 repositories, yielding 88.9\% precision. Separately, at the time of writing, we have submitted 11 upstream vulnerability reports from \ToolName and complementary analysis, collectively covering 14 unique repositories, all of which were confirmed by maintainers.}
Applying \ToolName to \totalModules  Terraform programs from  \totalRepos repositories identifies thousands of candidate security flows across the analyzed threat subclasses. Finally, 12 detection policies find Terraform-native defense mechanisms in only 69k of 1.5M files (4.55\%), showing that explicit hardening is sparsely visible in real-world Terraform code.

\end{abstract}

\input{sections/introduction.tex}

\input{sections/executionmodel.tex}
\input{sections/design.tex}

\input{sections/threats.tex}

\input{sections/evaluation.tex}

\input{sections/related_work.tex}
\input{sections/conclusion.tex}
\section*{Acknowledgments}
\rev{We thank the anonymous reviewers for their feedback.
This work was partially supported by the Swedish Foundation for Strategic Research (SSF), the Swedish Research Council (VR), Digital Futures, and the Wallenberg AI, Autonomous Systems and Software Program (WASP) funded by the Knut and Alice Wallenberg Foundation.
It has also been co-funded by the Swiss National Science Foundation (SNSF, Grant No.\ 10001777), armasuisse Science and Technology, and the European Union's Horizon research and innovation programme (CAPE Project, Grant No.\ 101189899).
In addition, Matteo Biagiola is supported by Fondo Istituzionale per la Ricerca granted by Universit\`{a} della Svizzera italiana (USI), and Luca Di Grazia is funded by the Great Minds Fellowship of the University of St.\ Gallen.}

\bibliographystyle{plainurl}
\bibliography{bibliography}

\appendix

\input{sections/appendix.tex}

\end{document}

%% file: sections/macros.tex
\usepackage{amssymb}

\newcommand{\rev}[1]{%
  {\color{black}#1}%
}

\newcommand{\ToolName}{\textsc{TFlow}\xspace}

\newcommand{\tightpar}[1]{{\smallskip \noindent\textbf{#1}. }}

\newcommand{\eg}{e.g.,\xspace}

\def\printonlylargeenough#1#2{\unless\ifdim#2pt<#1pt\relax
	#2\printnumbertrue
	\else
	\printnumberfalse
	\fi}
\newif\ifprintnumber
\tikzset{piechart/.style={draw=none},}

\makeatletter
\renewcommand\paragraph{\@startsection{paragraph}{4}{0pt}%
  {0ex plus 0.1ex minus 0.1ex}%
  {-1em}%
  {\normalfont\normalsize\bfseries}}
\makeatother

\newcommand{\src}[1]{%
  \tcbox[on line,
    colback=teal!12, colframe=teal!12, colupper=teal!40!black,
    boxrule=0pt, arc=3pt, boxsep=0pt,
    left=1pt, right=3pt, top=1.5pt, bottom=1.5pt,
    fontupper=\scriptsize]{#1}}

\newcommand{\snk}[1]{%
  \tcbox[on line,
    colback=violet!10, colframe=violet!10, colupper=violet!60!black,
    boxrule=0pt, arc=3pt, boxsep=0pt,
    left=1pt, right=3pt, top=1.5pt, bottom=1.5pt,
    fontupper=\scriptsize]{#1}}

\newcolumntype{L}{>{\raggedright\arraybackslash}X}

\newcommand{\iac}{IaC\xspace}
\newcommand{\numThreatClasses}{five\xspace}

\newcommand{\totalConfigs}{1{,}516{,}588\xspace}
\newcommand{\totalRepos}{82{,}749\xspace}
\newcommand{\totalModules}{394{,}004\xspace}

\newcommand{\customPolicies}{26\xspace}

\newcommand{\rqThreeCoveragePct}{4.55\%\xspace}

\definecolor{CodeKeyword}{RGB}{0,0,160}
\definecolor{CodeString}{RGB}{163,21,21}
\definecolor{CodeType}{RGB}{43,145,175}
\definecolor{CodeLineNo}{RGB}{120,120,120}
\definecolor{CodeComment}{RGB}{0,128,0}

\definecolor{TerminalBg}{RGB}{28,28,28}
\definecolor{TerminalHeader}{RGB}{62,62,62}
\definecolor{TerminalText}{RGB}{235,235,235}
\definecolor{TerminalPrompt}{RGB}{95,220,120}
\definecolor{MacRed}{RGB}{255,95,86}
\definecolor{MacYellow}{RGB}{255,189,46}
\definecolor{MacGreen}{RGB}{39,201,63}

\definecolor{AttackRed}{RGB}{185,35,35}
\definecolor{SafeGreen}{RGB}{40,140,70}
\definecolor{StateYellow}{RGB}{255,248,220}
\definecolor{EphemeralBlue}{RGB}{228,242,255}
\definecolor{PayloadBg}{RGB}{255,242,242}

\newcommand{\codeopen}{\char`\{}
\newcommand{\codeclose}{\char`\}}
\newcommand{\circled}[1]{%
  \tikz[baseline=(c.base)]{
    \node[shape=circle, draw=black, line width=0.35pt,
          fill=white, inner sep=0.4pt, minimum size=1.6ex,
          font=\bfseries\tiny] (c) {#1};
  }%
}

\DeclareRobustCommand{\solidedge}{\tikz[baseline=-0.6ex]\draw[->,thick](0,0)--(0.45,0);}
\DeclareRobustCommand{\dashededge}{\tikz[baseline=-0.6ex]\draw[->,thick,dashed](0,0)--(0.45,0);}

%% file: snippets/listing_config.tex
\usepackage{xcolor}
\usepackage{listings}
\usepackage{tikz}
\usetikzlibrary{calc}
\colorlet{punct}{red!60!black}
\definecolor{background}{HTML}{EEEEEE}
\definecolor{delim}{RGB}{20,105,176}
\colorlet{numb}{magenta!60!black}
\definecolor{commentgreen}{RGB}{176,176,176}
\definecolor{rowcolor}{cmyk}{0,0.87,0.68,0.32}
\definecolor{rowcolor2}{cmyk}{0.20,0,0.37,0.34}
\definecolor{eminence}{RGB}{108,48,130}
\definecolor{weborange}{RGB}{255,165,0}
\definecolor{frenchplum}{RGB}{129,20,82}
\definecolor{darkgreen}{RGB}{10,92,10}
\definecolor{celadon}{RGB}{172,225,175}
\definecolor{jsonString}{HTML}{1560BD}
\definecolor{jsonKeyword}{HTML}{fc1e70}

\definecolor{ghblue}{RGB}{0,92,197}           %
\definecolor{ghstring}{RGB}{3,47,98}          %
\definecolor{ghgreen}{RGB}{34,134,58}         %
\definecolor{ghgray}{RGB}{106,115,125}        %
\definecolor{ghnumber}{RGB}{5,80,174}         %
\definecolor{ghbg}{RGB}{246,248,250}          %

\makeatletter
\newenvironment{btHighlight}[1][]
  {\begingroup\tikzset{bt@Highlight@par/.style={#1}}\begin{lrbox}{\@tempboxa}}
  {\end{lrbox}\bt@HL@box[bt@Highlight@par]{\@tempboxa}\endgroup}
\newcommand\btHL[1][]{%
  \begin{btHighlight}[#1]\bgroup\aftergroup\bt@HL@endenv%
}
\def\bt@HL@endenv{%
  \end{btHighlight}%
  \egroup
}
\newcommand{\bt@HL@box}[2][]{%
  \tikz[#1]{%
    \pgfpathrectangle{\pgfpoint{1pt}{0pt}}{\pgfpoint{\wd #2}{\ht #2}}%
    \pgfusepath{use as bounding box}%
    \node[anchor=base west, fill=orange!30, outer sep=0pt, inner xsep=1pt, 
          inner ysep=0pt, rounded corners=3pt, minimum height=\ht\strutbox+1pt, #1]
          {\raisebox{1pt}{\strut}\strut\usebox{#2}};
  }%
}
\makeatother
\lstdefinelanguage{YAML}{
    basicstyle=\ttfamily\footnotesize\color{black},
    numberstyle=\scriptsize\color{ghgray},
    tabsize=2,
    numbers=left,
    stepnumber=1,
    numbersep=8pt,
    showstringspaces=false,
    breaklines=true,
    xleftmargin=12pt,
    alsoletter={-},
    morekeywords=[1]{true,false,null,yes,no,off},
    morekeywords=[2]{name,runs,on,runs-on,run,jobs,steps,uses,env,needs,with,if,id,strategy,matrix,services,outputs,secrets,permissions,branches,paths,workflow_dispatch,push,pull_request,schedule,types,checks,contents,issues,packages,deployments,id-token,timeout-minutes,continue-on-error,working-directory,shell,defaults,concurrency,cancel-in-progress},
    keywordstyle=[1]\color{ghblue}\bfseries,
    keywordstyle=[2]\color{ghblue}\bfseries,
    identifierstyle=\color{black},
    sensitive=true,
    comment=[l]{\#},
    commentstyle=\color{ghgray}\itshape,
    morestring=[b]',
    morestring=[b]",
    stringstyle=\color{ghstring},
    literate=
     *{0}{{{\color{black}0}}}{1}
      {1}{{{\color{black}1}}}{1}
      {2}{{{\color{black}2}}}{1}
      {3}{{{\color{black}3}}}{1}
      {4}{{{\color{black}4}}}{1}
      {5}{{{\color{black}5}}}{1}
      {6}{{{\color{black}6}}}{1}
      {7}{{{\color{black}7}}}{1}
      {8}{{{\color{black}8}}}{1}
      {9}{{{\color{black}9}}}{1}
      {:}{{{\color{black}{:}}}}{1}
      {,}{{{\color{black}{,}}}}{1}
      {?}{{{\color{ghgreen}{?}}}}{1}
      {!}{{{\color{ghgreen}{!}}}}{1}
      {\{}{{{\color{ghblue}{\{}}}}{1}
      {\}}{{{\color{ghblue}{\}}}}}{1}
      {[}{{{\color{ghblue}{[}}}}{1}
      {]}{{{\color{ghblue}{]}}}}{1}
      {|}{{{\color{ghgreen}{|}}}}{1}
      {>}{{{\color{ghgreen}{>}}}}{1}
      {@}{{{\color{black}{@}}}}{1}
      {\ on:}{{{\color{ghblue}\bfseries\ on:}}}{4}
      {\ on\ }{{{\color{ghblue}\bfseries\ on\ }}}{4},
    moredelim=[is][\color{ghgreen}]{LISTHYPHEN}{LISTHYPHEN},
    moredelim=**[is][{\btHL[fill=weborange!40]}]{~}{~},
    moredelim=**[is][{\btHL[fill=celadon!40]}]{!}{!},
    moredelim=**[is][{\btHL[fill=frenchplum!40]}]{±}{±},
    keepspaces=true
}
\lstdefinelanguage{JavaScript}{
    basicstyle=\ttfamily\footnotesize,
    numberstyle=\scriptsize\color{gray},
    tabsize=2,
    numbers=left,
    stepnumber=1,
    numbersep=8pt,
    xleftmargin=12pt,
    showstringspaces=false,
    breaklines=true,
    keywords={typeof,new,true,false,catch,function,return,null,switch,var,let,const,if,in,while,do,else,case,break},
    keywordstyle=\color{blue}\bfseries,
    ndkeywords={class,export,boolean,throw,implements,import,this},
    ndkeywordstyle=\color{eminence}\bfseries,
    identifierstyle=\color{black},
    sensitive=true,
    comment=[l]{//},
    morecomment=[s]{/*}{*/},
    commentstyle=\color{commentgreen}\ttfamily,
    morestring=[b]',
    morestring=[b]",
    stringstyle=\color{frenchplum}\ttfamily,
    keepspaces=true
}
\lstdefinelanguage{JSON}{
    basicstyle=\fontsize{7.6}{8.5}\ttfamily,
    numberstyle=\scriptsize\color{gray},
    tabsize=2,
    numbers=left,
    stepnumber=1,
    numbersep=8pt,
    xleftmargin=12pt,
    showstringspaces=false,
    breaklines=true,
    string=[s]{"}{"},
    stringstyle=\color{jsonString},
    keywords={true,false,null},
    keywordstyle=\color{jsonKeyword}\bfseries,
    literate=
     *{0}{{{\color{numb}0}}}{1}
      {1}{{{\color{numb}1}}}{1}
      {2}{{{\color{numb}2}}}{1}
      {3}{{{\color{numb}3}}}{1}
      {4}{{{\color{numb}4}}}{1}
      {5}{{{\color{numb}5}}}{1}
      {6}{{{\color{numb}6}}}{1}
      {7}{{{\color{numb}7}}}{1}
      {8}{{{\color{numb}8}}}{1}
      {9}{{{\color{numb}9}}}{1}
      {:}{{{\color{punct}{:}}}}{1}
      {,}{{{\color{punct}{,}}}}{1}
      {\{}{{{\color{delim}{\{}}}}{1}
      {\}}{{{\color{delim}{\}}}}}{1}
      {[}{{{\color{delim}{[}}}}{1}
      {]}{{{\color{delim}{]}}}}{1},
    keepspaces=true
}
\lstdefinestyle{yaml}{
    language=YAML,
    basicstyle=\fontsize{7.6}{8}\ttfamily,
    breaklines=true
}

\lstdefinelanguage{HCL}{
  basicstyle=\ttfamily\footnotesize,
  numberstyle=\scriptsize\color{gray},
  tabsize=2,
  numbers=left,
  stepnumber=1,
  numbersep=8pt,
  xleftmargin=12pt,
  showstringspaces=false,
  breaklines=true,
  alsoletter={-},
  morekeywords={resource,data,provider,module,variable,output,locals,terraform,backend,required_providers,required_version,source,version,type,default,description,sensitive,nullable,validation,condition,error_message,for_each,count,depends_on,lifecycle,create_before_destroy,prevent_destroy,ignore_changes,provisioner,connection,dynamic,for,in,if,true,false,null},
  keywordstyle=\color{blue}\bfseries,
  identifierstyle=\color{black},
  sensitive=true,
  comment=[l]{\#},
  morecomment=[l]{//},
  morecomment=[s]{/*}{*/},
  commentstyle=\color{commentgreen}\ttfamily,
  morestring=[b]",
  morestring=[b]',
  stringstyle=\color{frenchplum}\ttfamily,
  keepspaces=true
}

\lstdefinestyle{hcl}{
  language=HCL,
  basicstyle=\fontsize{7.6}{8}\ttfamily,
  breaklines=true
}

\makeatletter
\newcommand{\lstlinelabel}[1]{%
  \begingroup
  \edef\@currentlabel{\thelstnumber}%
  \label{#1}%
  \endgroup
}
\makeatother

%% file: sections/introduction.tex
\section{Introduction}\label{sec:introduction}

Infrastructure as Code (\iac) has become a core mechanism for deploying and managing cloud infrastructure. Systems such as Terraform~\cite{terraform2025docs}, OpenTofu~\cite{opentofu2025docs}, and Pulumi~\cite{pulumi2025docs} encode infrastructure state in machine-readable configurations that can be versioned, reviewed, tested, and deployed through standard development workflows~\cite{dalla2020toward,begoug2025understanding}. Among these systems, Terraform is the most widely adopted~\cite{firefly2025stateofiac,Qiu2024Semantic}.

Despite Terraform's central role in cloud automation, its security implications have received limited systematic attention from the security community. Prior academic work has largely focused on IaC adoption and practices~\cite{Guerriero2019Adoption}, security smells such as hardcoded secrets and weak cryptography~\cite{rahman2019seven,Saavedra2022Glitch,opdebeeck2023control,war2025securitysmells},  and architectural threat modeling~\cite{tran2025terrara}. Existing scanners such as Checkov~\cite{checkov}, Terrascan~\cite{terrascan}, tfsec~\cite{tfsec}, and Snyk~\cite{snykSnykScan} primarily detect predefined misconfigurations and localized anti-patterns. Practitioner reports document individual risks involving untrusted modules and providers~\cite{snykGitFlopsDangers,gitlabTerraformSoftware,mediumErosionTrust}, code execution~\cite{snykGitFlopsDangers,pentestpartnersTerraformCloud}, and state poisoning ~\cite{plerionHackingTerraform, githubGitHubOffensive}, but do not provide a systematic account of how these threats arise from Terraform's execution model. In particular, the security implications of composing runtime inputs, modules, providers, provisioners, generated artifacts, and persistent state remain poorly understood.

In this paper, we present the first systematic security analysis of Terraform grounded in its execution lifecycle and trust boundaries. We derive five threat classes spanning supply-chain compromise, control-plane and input compromise, runtime execution compromise, core-artifact compromise, and state-backend compromise. For each class, we characterize the attacker's capabilities, affected assets, and concrete Terraform mechanisms, and validate feasibility through controlled proof-of-concept exploits. Seven subclasses are flow-dependent and can be characterized by attacker-controlled sources reaching security-sensitive sinks, while the remaining threats depend on structural compromise of dependencies, artifacts, state, or backends.  This analysis reveals a common security pattern in Terraform: constructs that are benign in isolation can become dangerous when composed across configuration and module boundaries.

This observation motivates \ToolName, a configurable inter-module static analyzer for Terraform source-to-sink reachability. \ToolName constructs a data-flow graph from HCL configurations, resolves local and installed remote modules into a unified graph, and tracks flows across module inputs and outputs. We first validate \ToolName against 106 ground-truth tests covering Terraform constructs and expressions, inter-module propagation, reachability, and negative flows. We then evaluate it on 75 repositories associated with Amazon, Google, and Microsoft. 
\rev{\ToolName identifies 162 candidate paths in 49 of these repositories. Manual inspection validates 144 as vulnerable flows across 47 repositories, yielding 88.9\%  precision. A vulnerable flow establishes a security-relevant source-to-sink path, while exploitability additionally depends on attacker capabilities, deployment context, and runtime conditions. Preparing upstream reports therefore requires additional investigation of exploitation conditions and practical security impact. We have so far submitted 11 upstream reports, covering 14 unique repositories. These reports draw on both \ToolName and complementary analysis, and represent the disclosures we have completed so far.} 
The remaining validated findings are being prepared for upstream reporting.

We next study how broadly the identified threat patterns occur in practice. Applying \ToolName to 394,004 Terraform programs comprising 1,516,588 files from 82,749 public repositories, we identify 553.5k candidate security paths across 47.5k repository-subclass pairs. These include 34.5k paths to direct execution sinks such as \lstinline|local_exec| and \lstinline|remote_exec|, as well as thousands of paths from runtime inputs and external data into configuration and output sinks. Because this analysis statically over-approximates data flows, these paths represent candidate security flows rather than confirmed vulnerabilities.

Finally, we examine the defenses available against the five threat classes. We define 12 HCL-level defensive mechanisms and implement corresponding Rego policies to measure their prevalence. Across 1,516,588 Terraform files, we detect 139,933 occurrences in 69,061 files (4.55\%). We find that adoption is uneven. Supply-chain protections are the most frequent, whereas runtime checks and ephemeral state boundaries are rare. This result shows that explicit HCL-level defensive mechanisms are sparsely distributed in real-world Terraform code.

In summary, the paper offers these contributions:
\begin{itemize}[leftmargin=*,nosep]
\item \textbf{Terraform threat analysis.} The first systematic security analysis of Terraform, deriving \numThreatClasses threat classes from its execution model and trust boundaries, and validating their feasibility with proof-of-concept exploits.

\item \textbf{\ToolName.} A configurable inter-module source-to-sink analyzer, validated by 106 ground-truth tests \rev{and evaluation on 75 repositories. 
\ToolName identifies 162 candidate paths in 49 repositories, of which 144 are vulnerable flows across 47 repositories (88.9\% precision). Five reports originating from \ToolName contribute to 11 upstream reports confirmed by maintainers.}

\item \textbf{Ecosystem measurement.} A large-scale study over \totalConfigs Terraform files quantifying candidate security flows across 7 flow-dependent subclasses, and prevalence measurement of 12 Terraform-native defense mechanisms. %
\end{itemize}
\smallskip
Implementation of \ToolName, evaluation results, and all related artifacts are available.~\footnote{\url{https://zenodo.org/records/25193902}}

%% file: sections/executionmodel.tex
\section{Background and Problem Setting}\label{sec:IaC}
Different \iac engines support different syntax and runtime architectures, yet their workflows share a common pattern: users specify a desired infrastructure state, the engine analyzes dependencies, compares that specification against the deployment state on record, and derives the operations needed to reconcile the two.
This section covers Terraform's configuration structure (\autoref{subsec:config-structure}), execution workflow (\autoref{subsec:workflow}), and a real vulnerability that illustrates our problem setting (\autoref{subsec:bug}).

\subsection{Terraform IaC Program Structure}\label{subsec:config-structure}

\begin{figure}[t]
  \centering
  \begin{subfigure}{\columnwidth}
    \centering
    \input{snippets/file-drop.tex}
    \caption{Terraform IaC configuration from an AWS repository.}
    \label{fig:vuln-iac-refs}
  \end{subfigure}
  \vspace{1ex}
  \begin{subfigure}{\columnwidth}
    \centering
    \input{tikz/dep_graph.tex}
    \caption{Dependency graph for \autoref{fig:vuln-iac-refs}. Arrows point to consumed values; solid edges \mbox{(\solidedge)} are implicit references, the dashed edge \mbox{(\dashededge)} is an explicit \lstinline|depends_on|.}
    \label{fig:dep-graph}
  \end{subfigure}
\end{figure}

A Terraform \emph{IaC program} is a collection of configuration files written in the HashiCorp Configuration Language (HCL)~\cite{terraformHCL2026} that together define the desired infrastructure state.
Every program contains at least one \emph{root module} (the entry point) and may include \emph{child modules} that encapsulate reusable logic.
A module is a directory of \verb|.tf| files composed of a small set of block types shown in \autoref{fig:vuln-iac-refs}.
The \emph{provider} block selects the target platform through externally supplied provider plugins; \emph{variable} blocks declare runtime inputs; \emph{locals} define intermediate computed values used within the configuration; \emph{data} blocks query external read-only information; \emph{resource} blocks declare the managed infrastructure objects; \emph{module} blocks invoke a child configuration; and \emph{output} blocks expose values to parent modules and external execution environments such as CI/CD pipelines.
\emph{Resource} and \emph{data} blocks are the primary units of execution.
Terraform expressions allow values produced by one block to propagate into others through attribute references and string interpolation.
These references establish data dependencies and influence execution ordering.

\autoref{fig:vuln-iac-refs} illustrates these blocks through an AWS Terraform program. It is a simplified and adapted excerpt of a public AWS open-source repository\footnote{\rev{\url{https://github.com/awslabs/security-hardened-amis-for-eks}; see \autoref{subsec:bug}.}} that sets up cloud infrastructure for building hardened machine images for Kubernetes clusters.
Terraform programs are usually organized across multiple files.
Here, the configuration spans \lstinline|provider.tf|, \lstinline|variables.tf|, \lstinline|main.tf|, and \lstinline|outputs.tf|, together provisioning a virtual private network (VPC), a storage resource (S3 bucket), and a build-time hook that clones a template repository.
The \emph{provider} block (\lstinline|provider.tf|, Line~1) targets AWS in a region supplied through a variable.
That variable is one of three, each declared in its own \emph{variable} block (\lstinline|variables.tf|), specifying the region, branch, and deployment name.
The \emph{locals} block (\lstinline|main.tf|, Line~1) computes intermediate values such as the template repository URL and the local template directory, reused across the program.
The \emph{data} block (\lstinline|main.tf|, Line~5) reads the current AWS account identity, applied as a tag on the bucket (\lstinline|main.tf|, Line~16).
Two \emph{resource} blocks define the core infrastructure: \lstinline|aws_s3_bucket| (\lstinline|main.tf|, Line~13) provisions the artifacts storage container, and \lstinline|null_resource| (\lstinline|main.tf|, Line~20) carries a \lstinline|local-exec| provisioner that clones the template repository.
The \emph{module} block (\lstinline|main.tf|, Line~7) invokes the \lstinline|terraform-aws-modules/vpc/aws| registry module to create the VPC, and the \emph{output} blocks (\lstinline|outputs.tf|, Lines~1 and~4) expose the local template directory and the VPC identifier.

References induce dependencies.
Terraform infers implicit dependencies from expressions that read values defined elsewhere, e.g., the bucket and the module consuming \lstinline|var.name|.
When no reference-based edge exists, \lstinline|depends_on| declares an explicit dependency (\lstinline|main.tf|, Line~18), enforcing ordering not visible in expressions.
Terraform compiles these implicit and explicit dependencies into a directed acyclic graph 
that
determines execution order (\autoref{fig:dep-graph}).
For example, the \lstinline|aws_s3_bucket| resource depends on the \lstinline|aws_caller_identity| data block via its \lstinline|tags| (\lstinline|main.tf|, Line~16), so the engine must execute the data block first.

\subsection{Terraform Execution Workflow}\label{subsec:workflow}
The high-level workflow is illustrated in \autoref{fig:iac-overview}.
An \emph{IaC program} written in HCL specifies the desired infrastructure state, which Terraform parses and evaluates through the \emph{IaC engine}.
The engine compares the desired state against the current deployment state recorded in the \emph{state file}, derives the required infrastructure changes, and issues corresponding operations through externally supplied \emph{provider plugins}.
Provider plugins translate Terraform resource definitions into platform-specific API calls targeting cloud services and external systems.
After execution completes, Terraform updates the state file to reflect the new infrastructure state.
A Terraform deployment contains five important stages: (1) \emph{init} configures the backend and resolves modules and providers; (2) \emph{plan} loads state, builds the dependency graph (\autoref{fig:dep-graph}), and computes the diff between desired and current state; (3) \emph{apply} executes the planned operations, traversing the graph in topological order while running independent nodes in parallel; (4) \emph{emit} exposes outputs and stores logs; and (5) \emph{persist} writes the updated state.
Each stage runs in a distinct trust context and consumes different external inputs, from provider plugins and registry modules at \emph{init} to backend credentials at \emph{persist}.
Each therefore exposes a distinct attack surface, which we organize into five threat classes (C1--C5), detailed in \autoref{sec:attacks}.

\input{tikz/workflow.tex}

\input{tikz/bug_demo.tex}

\subsection{A Real-World Terraform Vulnerability}\label{subsec:bug}
Terraform programs are executable artifacts that frequently process untrusted inputs and interact with privileged cloud resources. Consequently, security flaws in Terraform code can have direct operational impact, ranging from unauthorized resource modifications to arbitrary code execution.
\autoref{fig:vuln-iac-refs} is a simplified version of a real command-injection vulnerability that we discovered in an AWS repository.\footnote{We disclosed the vulnerability to AWS through HackerOne, and a patch was subsequently implemented. See also RQ1-10 in \autoref{tab:rq1c-reports}.}
The runtime variables, \lstinline|var.branch| and \lstinline|var.name|, are inserted into a shell command without sanitization.
When Terraform executes the code, an attacker who controls either variable can inject arbitrary commands.
\autoref{fig:bug-injection} illustrates the exploit in three steps.
\protect\circled{1}~The attacker supplies a malicious value for \lstinline|var.branch| through a runtime input channel such as a command-line flag or a CI/CD pipeline variable.
\protect\circled{2}~Terraform binds the value to \lstinline|var.branch| with no sanitization, and the \lstinline|null_resource.update| block (\lstinline|main.tf|, Line~20) interpolates it directly into the \lstinline|local-exec| provisioner command.
\protect\circled{3}~During deployment, the runner executes the concatenated command in a shell: the semicolon terminates the intended \lstinline|git clone -b main| invocation, and the runner executes \lstinline!wget evil.sh | sh!, causing the attacker-controlled script to run with the runner's privileges, including access to cloud credentials, secret managers, and the filesystem.

The root cause of this vulnerability is architectural rather than incidental. Because untrusted runtime input is directly propagated to an execution-capable sink, exploitation requires no compromise of the configuration repository, provider plugin, or backend. Control over a single runtime variable is enough to achieve arbitrary command execution.

%% file: snippets/file-drop.tex
\resizebox{\columnwidth}{!}{%
\begin{tikzpicture}[font=\scriptsize]
\node[draw, rounded corners=1.5pt, fill=white,
    minimum width=65mm, minimum height=62mm,
    anchor=north west, inner sep=0pt] (mainfile) at (0,0) {};
\node[fill=black!8, draw=none,
    minimum width=65mm, minimum height=3.2mm,
    anchor=north west, inner sep=0pt, rounded corners=1.5pt]
    (mainheader) at (mainfile.north west) {};
\node[anchor=west, font=\bfseries\tiny]
    at ([xshift=1.5mm]mainheader.west) {\texttt{main.tf}};
\path[draw=black!50, fill=black!15]
    ([xshift=-4.2mm]mainfile.north east) --
    (mainfile.north east) --
    ([yshift=-4.2mm]mainfile.north east) -- cycle;
\node[anchor=north west, align=left,
    font=\ttfamily\fontsize{5pt}{6pt}\selectfont,
    text width=65mm]
    at ([xshift=0mm,yshift=-2.1mm]mainfile.north west) {%
{\color{CodeLineNo}1}\quad \textcolor{CodeKeyword}{locals} \codeopen\\
{\color{CodeLineNo}2}\quad\quad repo = \textcolor{CodeString}{"github.com/awslabs/eks-amis.git"}\\
{\color{CodeLineNo}3}\quad\quad dir  = \textcolor{CodeString}{"\$\codeopen path.module\codeclose/tpl"}\\
{\color{CodeLineNo}4}\quad \codeclose\\
{\color{CodeLineNo}5}\quad \textcolor{CodeKeyword}{data} \textcolor{CodeString}{"aws\_caller\_identity"} \textcolor{CodeString}{"me"} \codeopen\codeclose\\
{\color{CodeLineNo}6}\quad \\
{\color{CodeLineNo}7}\quad \textcolor{CodeKeyword}{module} \textcolor{CodeString}{"vpc"} \codeopen\\
{\color{CodeLineNo}8}\quad\quad source  = \textcolor{CodeString}{"terraform-aws-modules/vpc/aws"}\\
{\color{CodeLineNo}9}\quad\quad version = \textcolor{CodeString}{"\textasciitilde> 5.0"}\\
{\color{CodeLineNo}10}\quad\quad name    = \textcolor{CodeString}{"\$\codeopen}\textcolor{AttackRed}{var.name}\textcolor{CodeString}{\codeclose-vpc"}\\
{\color{CodeLineNo}11}\quad\quad cidr    = \textcolor{CodeString}{"10.0.0.0/16"}\\
{\color{CodeLineNo}12}\quad \codeclose\\
{\color{CodeLineNo}13}\quad \textcolor{CodeKeyword}{resource} \textcolor{CodeString}{"aws\_s3\_bucket"} \textcolor{CodeString}{"art"} \codeopen\\
{\color{CodeLineNo}14}\quad\quad bucket = \textcolor{CodeString}{"\$\codeopen}\textcolor{AttackRed}{var.name}\textcolor{CodeString}{\codeclose-bucket"}\\
{\color{CodeLineNo}15}\quad\quad tags   = \codeopen\\
{\color{CodeLineNo}16}\quad\quad\quad account = data.aws\_caller\_identity.me.account\_id\\
{\color{CodeLineNo}17}\quad\quad \codeclose\\
{\color{CodeLineNo}18}\quad\quad depends\_on = [\textcolor{CodeKeyword}{module.vpc}]\\
{\color{CodeLineNo}19}\quad \codeclose\\
{\color{CodeLineNo}20}\quad \textcolor{CodeKeyword}{resource} \textcolor{CodeString}{"null\_resource"} \textcolor{CodeString}{"update"} \codeopen\\
{\color{CodeLineNo}21}\quad\quad triggers = \codeopen\\
{\color{CodeLineNo}22}\quad\quad\quad branch = \textcolor{AttackRed}{var.branch}\\
{\color{CodeLineNo}23}\quad\quad\quad name   = \textcolor{AttackRed}{var.name}\\
{\color{CodeLineNo}24}\quad\quad \codeclose\\
{\color{CodeLineNo}25}\quad\quad \textcolor{CodeKeyword}{provisioner} \textcolor{CodeString}{"local-exec"} \codeopen\\
{\color{CodeLineNo}26}\quad\quad\quad command = \textcolor{CodeString}{"git clone -b }\textcolor{AttackRed}{\$\codeopen var.branch\codeclose}\textcolor{CodeString}{ \$\codeopen local.repo\codeclose }\textcolor{AttackRed}{\$\codeopen var.name\codeclose}\textcolor{CodeString}{"}\\
{\color{CodeLineNo}27}\quad\quad \codeclose\\
{\color{CodeLineNo}28}\quad \codeclose
};
\node[draw, rounded corners=1.5pt, fill=white,
    minimum width=29.2mm, minimum height=10mm,
    anchor=north west, inner sep=0pt]
    (provfile) at ([xshift=-22mm,yshift=5mm]mainfile.north east) {};
\node[fill=black!8, draw=none,
    minimum width=29.2mm, minimum height=3.2mm,
    anchor=north west, inner sep=0pt, rounded corners=1.5pt]
    (provheader) at (provfile.north west) {};
\node[anchor=west, font=\bfseries\tiny]
    at ([xshift=1.5mm]provheader.west) {\texttt{provider.tf}};
\path[draw=black!50, fill=black!15]
    ([xshift=-4.2mm]provfile.north east) --
    (provfile.north east) --
    ([yshift=-4.2mm]provfile.north east) -- cycle;
\node[anchor=north west, align=left,
    font=\ttfamily\fontsize{5pt}{6pt}\selectfont,
    text width=29.2mm]
    at ([xshift=0mm,yshift=-2.1mm]provfile.north west) {%
{\color{CodeLineNo}1}\quad \textcolor{CodeKeyword}{provider} \textcolor{CodeString}{"aws"} \codeopen\\
{\color{CodeLineNo}2}\quad\quad region = var.aws\_region\\
{\color{CodeLineNo}3}\quad \codeclose
};
\node[draw, rounded corners=1.5pt, fill=white,
    minimum width=28.2mm, minimum height=24mm,
    anchor=north west, inner sep=0pt]
    (varfile) at ([yshift=-2mm, xshift=1mm]provfile.south west) {};
\node[fill=black!8, draw=none,
    minimum width=28.2mm, minimum height=3.2mm,
    anchor=north west, inner sep=0pt, rounded corners=1.5pt]
    (varheader) at (varfile.north west) {};
\node[anchor=west, font=\bfseries\tiny]
    at ([xshift=1.5mm]varheader.west) {\texttt{variables.tf}};
\path[draw=black!50, fill=black!15]
    ([xshift=-4.2mm]varfile.north east) --
    (varfile.north east) --
    ([yshift=-4.2mm]varfile.north east) -- cycle;
\node[anchor=north west, align=left,
    font=\ttfamily\fontsize{5pt}{6pt}\selectfont,
    text width=28.5mm]
    at ([xshift=0mm,yshift=-2.1mm]varfile.north west) {%
{\color{CodeLineNo}1}\quad \textcolor{CodeKeyword}{variable} \textcolor{CodeString}{"aws\_region"} \codeopen\\
{\color{CodeLineNo}2}\quad\quad type = string\\
{\color{CodeLineNo}3}\quad \codeclose\\
{\color{CodeLineNo}4}\quad \textcolor{CodeKeyword}{variable} \textcolor{AttackRed}{\textcolor{CodeString}{"branch"}} \codeopen\\
{\color{CodeLineNo}5}\quad\quad type    = string\\
{\color{CodeLineNo}6}\quad\quad default = \textcolor{CodeString}{"main"}\\
{\color{CodeLineNo}7}\quad \codeclose\\
{\color{CodeLineNo}8}\quad \textcolor{CodeKeyword}{variable} \textcolor{AttackRed}{\textcolor{CodeString}{"name"}} \codeopen\\
{\color{CodeLineNo}9}\quad\quad type = string\\
{\color{CodeLineNo}10}\quad \codeclose
};
\node[draw, rounded corners=1.5pt, fill=white,
    minimum width=29.5mm, minimum height=16mm,
    anchor=north west, inner sep=0pt]
    (outfile) at ([yshift=-7.3mm, xshift=-1.5mm]varfile.south west) {};
\node[fill=black!8, draw=none,
    minimum width=29.5mm, minimum height=3.2mm,
    anchor=north west, inner sep=0pt, rounded corners=1.5pt]
    (outheader) at (outfile.north west) {};
\node[anchor=west, font=\bfseries\tiny]
    at ([xshift=1.5mm]outheader.west) {\texttt{outputs.tf}};
\path[draw=black!50, fill=black!15]
    ([xshift=-4.2mm]outfile.north east) --
    (outfile.north east) --
    ([yshift=-4.2mm]outfile.north east) -- cycle;
\node[anchor=north west, align=left,
    font=\ttfamily\fontsize{5pt}{6pt}\selectfont,
    text width=29.5mm]
    at ([xshift=0mm,yshift=-2.1mm]outfile.north west) {%
{\color{CodeLineNo}1}\quad \textcolor{CodeKeyword}{output} \textcolor{CodeString}{"template\_dir"} \codeopen\\
{\color{CodeLineNo}2}\quad\quad value = local.dir\\
{\color{CodeLineNo}3}\quad \codeclose\\
{\color{CodeLineNo}4}\quad \textcolor{CodeKeyword}{output} \textcolor{CodeString}{"vpc\_id"} \codeopen\\
{\color{CodeLineNo}5}\quad\quad value = module.vpc.vpc\_id\\
{\color{CodeLineNo}6}\quad \codeclose\\
};
\end{tikzpicture}%
}

%% file: tikz/dep_graph.tex
\begin{tikzpicture}[
    font=\scriptsize\sffamily,
    base/.style={
        draw, rectangle, rounded corners=2pt,
        minimum width=1.4cm, minimum height=0.4cm,
        align=center, inner sep=1pt, outer sep=0pt,
        fill=gray!20
    },
    resource/.style={base},
    module/.style  ={base},
    data/.style    ={base},
    varNode/.style ={base},
    output/.style  ={base},
    provider/.style={base},
    arrow/.style={->, thick},
    dottedarrow/.style={->, thick, dashed},
    x=1.0cm, y=0.75cm
]
\node[provider] (prov)   at (-0.51, 4)   {provider.aws};
\node[varNode]  (region) at (1.9,  4)   {var.aws\_region};
\node[resource] (bucket) at (4.5,  4)   {aws\_s3\_bucket.art};
\node[data]     (data)   at (5.6,  3.3) {aws\_caller\_identity.me};
\node[output]   (outvpc) at (-0.5, 3) {output.vpc\_id};
\node[module]   (vpc)    at (1.9,  3) {module.vpc};
\node[varNode]  (name)   at (4,  2.6) {var.name};
\node[resource] (nullres)at (2.8,  1.8) {null\_resource.update};
\node[varNode]  (branch) at (6,  2.5) {var.branch};
\node[output]   (outtmpl)at (-0.14, 2) {output.template\_dir};
\node[varNode]  (locals) at (6,  1.8) {local.*};
\draw[arrow] (bucket.east) to[out=20, in=120] (data.20);
\draw[arrow] (bucket.200) to[out=280, in=120]  (name.160);
\draw[arrow] (outvpc)  -- (vpc);
\draw[arrow] (vpc)     -- (name);
\draw[arrow] (nullres) -- (name);
\draw[arrow] (nullres) -- (branch);
\draw[arrow] (nullres) -- (locals);
\draw[arrow] (outtmpl.south) to[out=350, in=190] (locals.south);
\draw[dottedarrow] (bucket.180) to[out=250,in=20] ([xshift=-0.3mm, yshift=-0.4mm]vpc.north east);
\draw[arrow] (prov)       -- (region);
\useasboundingbox (prov.north west) rectangle (data.east |- outtmpl.south);
\end{tikzpicture}

%% file: tikz/workflow.tex
\makeatletter
\pgfdeclareshape{document}{
	\inheritsavedanchors[from=rectangle]
	\inheritanchorborder[from=rectangle]
	\inheritanchor[from=rectangle]{center}
	\inheritanchor[from=rectangle]{north}
	\inheritanchor[from=rectangle]{south}
	\inheritanchor[from=rectangle]{west}
	\inheritanchor[from=rectangle]{east}
	\backgroundpath{
		\southwest \pgf@xa=\pgf@x \pgf@ya=\pgf@y
		\northeast \pgf@xb=\pgf@x \pgf@yb=\pgf@y
		\pgf@xc=\pgf@xb \advance\pgf@xc by-10pt
		\pgf@yc=\pgf@yb \advance\pgf@yc by-10pt

		\pgfpathmoveto{\pgfpoint{\pgf@xa}{\pgf@ya}}
		\pgfpathlineto{\pgfpoint{\pgf@xa}{\pgf@yb}}
		\pgfpathlineto{\pgfpoint{\pgf@xc}{\pgf@yb}}
		\pgfpathlineto{\pgfpoint{\pgf@xb}{\pgf@yc}}
		\pgfpathlineto{\pgfpoint{\pgf@xb}{\pgf@ya}}
		\pgfpathclose

		\pgfpathmoveto{\pgfpoint{\pgf@xc}{\pgf@yb}}
		\pgfpathlineto{\pgfpoint{\pgf@xc}{\pgf@yc}}
		\pgfpathlineto{\pgfpoint{\pgf@xb}{\pgf@yc}}
		\pgfpathlineto{\pgfpoint{\pgf@xc}{\pgf@yc}}
	}
}
\makeatother

\definecolor{threatone}{RGB}{230,245,255}
\definecolor{threattwo}{RGB}{235,250,235}
\definecolor{threatthree}{RGB}{255,245,225}
\definecolor{threatfour}{RGB}{245,235,255}
\definecolor{threatfive}{RGB}{255,235,235}

\begin{figure}[!t]
	\centering
	\begin{tikzpicture}[
			font=\footnotesize\sffamily,
			ellipseNode/.style={draw,shape=ellipse,inner sep=1pt},
			arrow/.style={->, thick},
			dottedarrow/.style={->, thick, dashed},
			group/.style={
				draw=black,
				dashed,
				inner sep=5pt,
				rounded corners,
				on background layer
			},
			box/.style={
				draw,
				rectangle,
				minimum width=1.8cm,
				minimum height=0.6cm,
				rounded corners,
				align=center,
				inner sep=2pt,
				outer sep=0pt,
				fill=gray!20
			},
			phase/.style={
				draw=black,
				fill=white,
				line join=round,
				rounded corners=1pt
			},
			phaselabel/.style={
				font=\footnotesize\sffamily,
				align=center,
				inner sep=0pt
			},
			threatphase/.style={
				draw=black!70,
				line join=round,
				rounded corners=1pt
			},
threatlabel/.style={
	font=\sffamily\fontsize{5.4}{5.6}\selectfont,
	align=center,
	inner sep=0pt
},
			phasearrow/.style={->, thick, draw=black!65},
			maparrow/.style={->, thick, dashed, draw=black!55},
			threat/.style={
				circle,
				draw=black,
				fill=gray!20,
				minimum size=3.7mm,
				inner sep=0pt,
				font=\tiny\bfseries\sffamily
			},
			doc/.style={
				draw,
				thick,
				align=center,
				color=black,
				shape=document,
				minimum width=1.8cm,
				minimum height=0.4cm,
				inner sep=2pt
			}
		]

		\node[box, anchor=west] (iacprogram) at (0cm,0cm) {IaC Program};

		\node[box] (engine)
			[right=0.5cm of iacprogram] {IaC Engine};

		\node[box] (provider)
			[right=0.5cm of engine] {Provider\\Plugins};

		\node[
			draw,
			cloud,
			aspect=2.6,
			cloud puffs=11,
			cloud puff arc=120,
			minimum width=1.5cm,
			minimum height=0.35cm,
			inner xsep=2pt,
			inner ysep=0pt,
			text height=1.2ex,
			text depth=.2ex
		] (cloud) [right=0.45cm of provider] {Cloud};

		\node[doc] (file)
			[below=0.12cm of cloud]
			{\hspace*{-2pt}State File\hspace*{2pt}};

		\draw[arrow] (iacprogram) -- (engine);
		\draw[arrow, <->] (engine) -- ++(0mm, -5.6mm) -- (file);

		\draw[arrow, bend left=8] (engine) to (provider);
		\draw[arrow, bend left=8] (provider) to (engine);

		\draw[arrow, bend left=8] (provider) to (cloud);
		\draw[arrow, bend left=8] (cloud) to (provider);

		\def\phaseh{0.43}
		\def\phasetip{0.18}
		\def\phasegap{0.1}

		\def\winit{2.1}
		\def\wplan{1.6}
		\def\wapply{1.6}
		\def\wemit{1.6}
		\def\wpersist{2}

		\begin{scope}[shift={([yshift=-1.10cm]iacprogram.south west)}]

			\pgfmathsetmacro{\xinit}{0}
			\pgfmathsetmacro{\xplan}{\xinit+\winit-\phasetip+\phasegap}
			\pgfmathsetmacro{\xapply}{\xplan+\wplan-\phasetip+\phasegap}
			\pgfmathsetmacro{\xemit}{\xapply+\wapply-\phasetip+\phasegap}
			\pgfmathsetmacro{\xpersist}{\xemit+\wemit-\phasetip+\phasegap}

			\path[phase]
				(\xinit,0)
				-- ({\xinit+\winit-\phasetip},0)
				-- ({\xinit+\winit},{0.5*\phaseh})
				-- ({\xinit+\winit-\phasetip},\phaseh)
				-- (\xinit,\phaseh)
				-- cycle;
			\node[phaselabel]
				at ({\xinit+0.5*\winit},{0.5*\phaseh}) {init};

			\path[phase]
				(\xplan,0)
				-- ({\xplan+\wplan-\phasetip},0)
				-- ({\xplan+\wplan},{0.5*\phaseh})
				-- ({\xplan+\wplan-\phasetip},\phaseh)
				-- (\xplan,\phaseh)
				-- ({\xplan+\phasetip},{0.5*\phaseh})
				-- cycle;
			\node[phaselabel]
				at ({\xplan+0.5*\wplan},{0.5*\phaseh}) {plan};

			\path[phase]
				(\xapply,0)
				-- ({\xapply+\wapply-\phasetip},0)
				-- ({\xapply+\wapply},{0.5*\phaseh})
				-- ({\xapply+\wapply-\phasetip},\phaseh)
				-- (\xapply,\phaseh)
				-- ({\xapply+\phasetip},{0.5*\phaseh})
				-- cycle;
			\node[phaselabel]
				at ({\xapply+0.5*\wapply},{0.5*\phaseh}) {apply};

			\path[phase]
				(\xemit,0)
				-- ({\xemit+\wemit-\phasetip},0)
				-- ({\xemit+\wemit},{0.5*\phaseh})
				-- ({\xemit+\wemit-\phasetip},\phaseh)
				-- (\xemit,\phaseh)
				-- ({\xemit+\phasetip},{0.5*\phaseh})
				-- cycle;
			\node[phaselabel]
				at ({\xemit+0.5*\wemit},{0.5*\phaseh}) {emit};

			\path[phase]
				(\xpersist,0)
				-- ({\xpersist+\wpersist-\phasetip},0)
				-- ({\xpersist+\wpersist},{0.5*\phaseh})
				-- ({\xpersist+\wpersist-\phasetip},\phaseh)
				-- (\xpersist,\phaseh)
				-- ({\xpersist+\phasetip},{0.5*\phaseh})
				-- cycle;
			\node[phaselabel]
				at ({\xpersist+0.5*\wpersist},{0.5*\phaseh}) {persist};

			\def\threaty{-0.62}
			\def\threath{0.52}
			\def\threattip{0.18}

			\path[threatphase, fill=threatone]
				(\xinit,\threaty)
				-- ({\xinit+\winit-\threattip},\threaty)
				-- ({\xinit+\winit},{\threaty+0.5*\threath})
				-- ({\xinit+\winit-\threattip},{\threaty+\threath})
				-- (\xinit,{\threaty+\threath})
				-- cycle;
\node[threatlabel]
	at ({\xinit+0.5*\winit},{\threaty+0.5*\threath})
	{\textbf{C1} {(\S~\ref{threats:1})}\\Supply-chain};

			\path[threatphase, fill=threattwo]
				(\xplan,\threaty)
				-- ({\xplan+\wplan-\threattip},\threaty)
				-- ({\xplan+\wplan},{\threaty+0.5*\threath})
				-- ({\xplan+\wplan-\threattip},{\threaty+\threath})
				-- (\xplan,{\threaty+\threath})
				-- ({\xplan+\threattip},{\threaty+0.5*\threath})
				-- cycle;
\node[threatlabel]
	at ({\xplan+0.5*\wplan},{\threaty+0.5*\threath})
	{\textbf{C2} {(\S~\ref{threats:2})}\\Control/Input};

			\path[threatphase, fill=threatthree]
				(\xapply,\threaty)
				-- ({\xapply+\wapply-\threattip},\threaty)
				-- ({\xapply+\wapply},{\threaty+0.5*\threath})
				-- ({\xapply+\wapply-\threattip},{\threaty+\threath})
				-- (\xapply,{\threaty+\threath})
				-- ({\xapply+\threattip},{\threaty+0.5*\threath})
				-- cycle;

\node[threatlabel]
	at ({\xapply+0.5*\wapply},{\threaty+0.5*\threath})
	{\textbf{C3} {(\S~\ref{threats:3})}\\Runtime};

			\path[threatphase, fill=threatfour]
				(\xemit,\threaty)
				-- ({\xemit+\wemit-\threattip},\threaty)
				-- ({\xemit+\wemit},{\threaty+0.5*\threath})
				-- ({\xemit+\wemit-\threattip},{\threaty+\threath})
				-- (\xemit,{\threaty+\threath})
				-- ({\xemit+\threattip},{\threaty+0.5*\threath})
				-- cycle;
\node[threatlabel]
	at ({\xemit+0.5*\wemit},{\threaty+0.5*\threath})
	{\textbf{C4} {(\S~\ref{threats:4})}\\Core Artifact};
			\path[threatphase, fill=threatfive]
				(\xpersist,\threaty)
				-- ({\xpersist+\wpersist-\threattip},\threaty)
				-- ({\xpersist+\wpersist},{\threaty+0.5*\threath})
				-- ({\xpersist+\wpersist-\threattip},{\threaty+\threath})
				-- (\xpersist,{\threaty+\threath})
				-- ({\xpersist+\threattip},{\threaty+0.5*\threath})
				-- cycle;
\node[threatlabel]
	at ({\xpersist+0.5*\wpersist},{\threaty+0.5*\threath})
	{\textbf{C5} {(\S~\ref{threats:5})}\\State/Backend};
			\coordinate (sep-init-plan-phase)
				at ({\xinit+\winit+0.5*\phasegap},{0.5*\phaseh});

			\coordinate (sep-emit-persist-phase)
				at ({\xemit+\wemit+0.5*\phasegap},{0.5*\phaseh});
		\end{scope}

		\draw[densely dotted, thick, draw=black!95]
			([xshift=-0.45mm, yshift=3mm]$(iacprogram.east)!0.5!(engine.west)$)
			-- ++ (0mm, -13.2mm)
			-- ++(1.5mm, -1.6mm)
			-- ++(-1.9mm, -2.1mm)
			-- ++(0mm, -1.2mm)
			-- ++(1.8mm, -2.4mm)
			-- ++(-1.95mm, -2.8mm);

		\draw[densely dotted, thick, draw=black!95]
			([xshift=-0.6mm, yshift=3mm]$(provider.east)!0.5!(cloud.west)$)
			-- ++(0mm, -13.2mm)
			-- ++(1.5mm, -1.65mm)
			-- ++(-1.9mm, -2.1mm)
			-- ++(0mm, -1.2mm)
			-- ++(1.8mm, -2.4mm)
			-- ++(-1.95mm, -2.8mm);

	\end{tikzpicture}

	\caption{IaC deployment phases and associated threat classes.}
	\label{fig:iac-overview}
\end{figure}
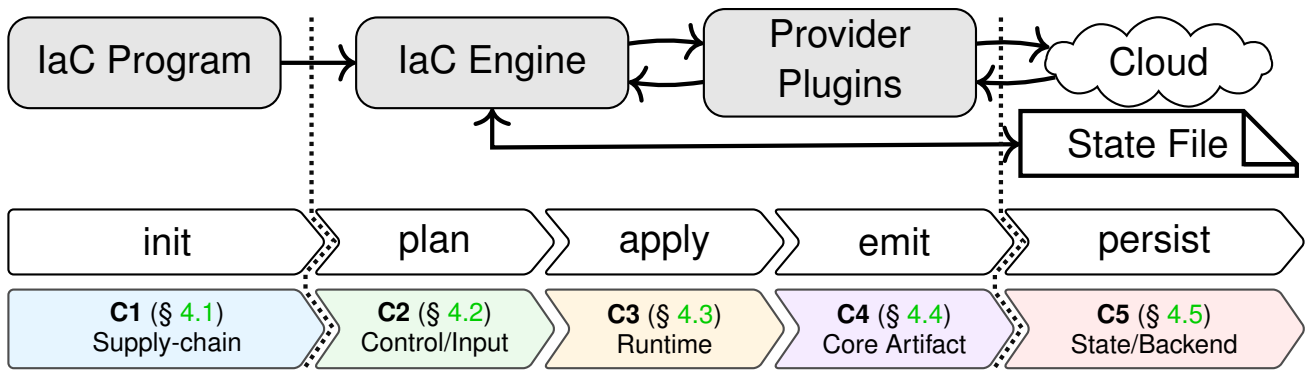

%% file: tikz/bug_demo.tex
\begin{figure}[t]
\centering
\resizebox{\columnwidth}{!}{%
\begin{tikzpicture}[
    font=\scriptsize,
    attack/.style={-{Latex[length=1.6mm]}, thick},
    stepnode/.style={
        shape=circle, draw=black, line width=0.35pt, fill=white, text=black,
        inner sep=0pt, minimum width=2.8mm, minimum height=2.8mm, font=\bfseries\tiny
    },
    payloadbox/.style={
        fill=PayloadBg, rounded corners=1.2pt, line width=0.35pt, align=left,
        inner sep=1.2pt, font=\ttfamily\fontsize{4.2pt}{5.2pt}\selectfont,
        minimum width=12mm, minimum height=2mm
    }
]
\pgfdeclarelayer{background}
\pgfsetlayers{background,main}
\node[devil, minimum size=2mm] (attacker) at (-0.8,0.2) {};
\node[draw, rounded corners=1.5pt, fill=white, minimum width=20mm, minimum height=10mm,
    anchor=west, inner sep=0pt] (variablesfile) at (2.4,0) {};
\node[fill=black!8, draw=none, minimum width=20mm, minimum height=2.8mm,
    anchor=north west, inner sep=0pt, rounded corners=1.5pt] (variablesheader) at (variablesfile.north west) {};
\node[anchor=west, font=\bfseries\tiny] at ([xshift=1.5mm]variablesheader.west) {\texttt{variables.tf}};
\path[draw=black!50, fill=black!15]
    ([xshift=-4.2mm]variablesfile.north east) -- (variablesfile.north east) --
    ([yshift=-4.2mm]variablesfile.north east) -- cycle;
\node[anchor=north west, align=left, font=\ttfamily\fontsize{4.2pt}{5.2pt}\selectfont, text width=20mm]
    at ([xshift=0mm,yshift=-1.9mm]variablesfile.north west) {%
{\color{CodeLineNo}4}\quad \textcolor{CodeKeyword}{variable} \textcolor{AttackRed}{\textcolor{CodeString}{"branch"}} \codeopen\\
{\color{CodeLineNo}5}\quad \quad type    = string\\
{\color{CodeLineNo}6}\quad \quad default = \textcolor{CodeString}{"main"}\\
{\color{CodeLineNo}7}\quad \codeclose
};
\node[payloadbox, anchor=south west, align=left, inner sep=0.6pt,
    font=\ttfamily\fontsize{4.2pt}{5.2pt}\selectfont,
    right=3mm of attacker]
    (payload) {branch="main;wget evil.sh|sh;\#"};
\begin{pgfonlayer}{background}
\node[draw, rounded corners=1.5pt, fill=white, minimum width=48mm, minimum height=19.2mm,
    anchor=north west, inner sep=0pt] (mainfile) at ([xshift=-36mm,yshift=4mm]variablesfile.south west) {};
\node[fill=black!8, draw=none, minimum width=48mm, minimum height=2.8mm,
    anchor=north west, inner sep=0pt, rounded corners=1.5pt] (mainheader) at (mainfile.north west) {};
\node[anchor=west, font=\bfseries\tiny] at ([xshift=1.5mm]mainheader.west) {\texttt{main.tf}};
\path[draw=black!50, fill=black!15]
    ([xshift=-4.2mm]mainfile.north east) -- (mainfile.north east) --
    ([yshift=-4.2mm]mainfile.north east) -- cycle;
\node[anchor=north west, align=left, font=\ttfamily\fontsize{4.2pt}{5.2pt}\selectfont, text width=48mm]
    at ([xshift=0mm,yshift=-1.9mm]mainfile.north west) {%
{\color{CodeLineNo}20}\quad \textcolor{CodeKeyword}{resource} \textcolor{CodeString}{"null\_resource"} \textcolor{CodeString}{"update"} \codeopen\\
{\color{CodeLineNo}21}\quad \quad triggers = \codeopen\\
{\color{CodeLineNo}22}\quad \quad\quad branch = \textcolor{AttackRed}{var.branch}\\
{\color{CodeLineNo}23}\quad \quad\quad name   = \textcolor{AttackRed}{var.name}\\
{\color{CodeLineNo}24}\quad \quad \codeclose\\
{\color{CodeLineNo}25}\quad \quad \textcolor{CodeKeyword}{provisioner} \textcolor{CodeString}{"local-exec"} \codeopen\\
{\color{CodeLineNo}26}\quad \quad command = \textcolor{CodeString}{"git clone -b }\textcolor{AttackRed}{\$\codeopen var.branch\codeclose}\textcolor{CodeString}{ repo }\textcolor{AttackRed}{\$\codeopen var.name\codeclose}\textcolor{CodeString}{"}\\
{\color{CodeLineNo}27}\quad \quad \codeclose\\
{\color{CodeLineNo}28}\quad \codeclose
};
\end{pgfonlayer}
\node[draw=black!70, rounded corners=1.5pt, fill=TerminalBg, minimum width=20mm, minimum height=9mm,
    anchor=north west, inner sep=0pt] (shell) at ([yshift=-0.3mm]variablesfile.south west) {};
\node[fill=TerminalHeader, rounded corners=1.5pt, minimum width=20mm, minimum height=3mm,
    anchor=north west, inner sep=0pt] (shellheader) at (shell.north west) {};
\fill[MacRed]    ([xshift=1.5mm,yshift=-1.5mm]shell.north west) circle (0.45mm);
\fill[MacYellow] ([xshift=3.0mm,yshift=-1.5mm]shell.north west) circle (0.45mm);
\fill[MacGreen]  ([xshift=4.5mm,yshift=-1.5mm]shell.north west) circle (0.45mm);
\node[anchor=west, text=white, font=\bfseries\tiny] at ([xshift=6.2mm,yshift=-1.5mm]shell.north west) {\faTerminal\ shell};
\node[anchor=north west, align=left, font=\ttfamily\fontsize{4.2pt}{5.2pt}\selectfont,
    text=TerminalText, text width=17mm] at ([xshift=1.2mm,yshift=-4.0mm]shell.north west) {%
\textcolor{TerminalPrompt}{\$} git clone -b main;\\
\textcolor{TerminalPrompt}{\$} wget evil.sh|sh;\\
};
\draw[thick] (attacker.east) to[out=0, in=180, looseness=1] (payload.west);
\draw[attack] (payload.south) to[out=270, in=180, looseness=0.2] coordinate[pos=0.6] (s1) ++(17mm, 0.1mm);
\node[stepnode, below=0.2mm of s1] {1};
\draw[attack] ([yshift=5mm, xshift=-7.8mm]variablesfile.south) to[bend right=18] coordinate[pos=0.55] (s2) ++(-10mm,-15mm);
\node[stepnode, left=0.3mm of s2] {2};
\draw[attack] ([yshift=3.5mm, xshift=-13mm]mainfile.south) to[bend right=10, in=270, looseness=0.4] coordinate[pos=0.1] (s3) ++(43mm,2mm);
\node[stepnode, below=0.2mm of s3] {3};
\end{tikzpicture}%
}
\caption{Command-injection exploit of \autoref{fig:vuln-iac-refs} (RQ1-10 from \autoref{tab:rq1c-reports}).}
\label{fig:bug-injection}
\end{figure}
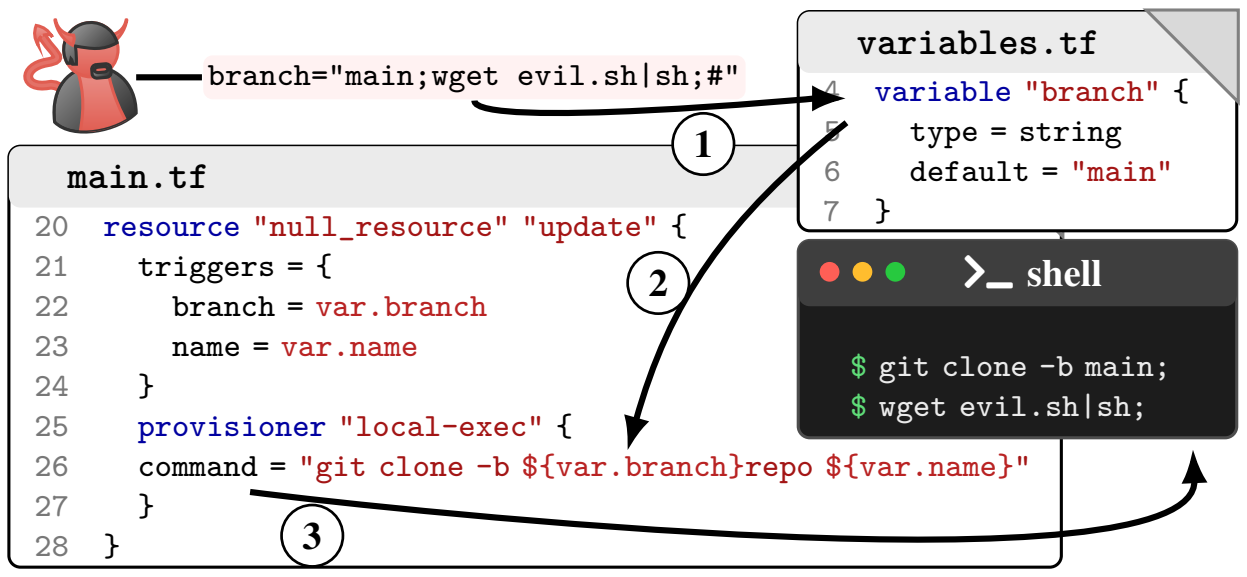

%% file: sections/design.tex
\section{Terraform Execution and Trust Boundaries}\label{sec:security-elements}
\begin{figure*}[t]
  \centering
  \input{tikz/execution_model.tex}
  \caption{Terraform execution and trust boundary model.}
  \label{fig:execution-model}
\end{figure*}
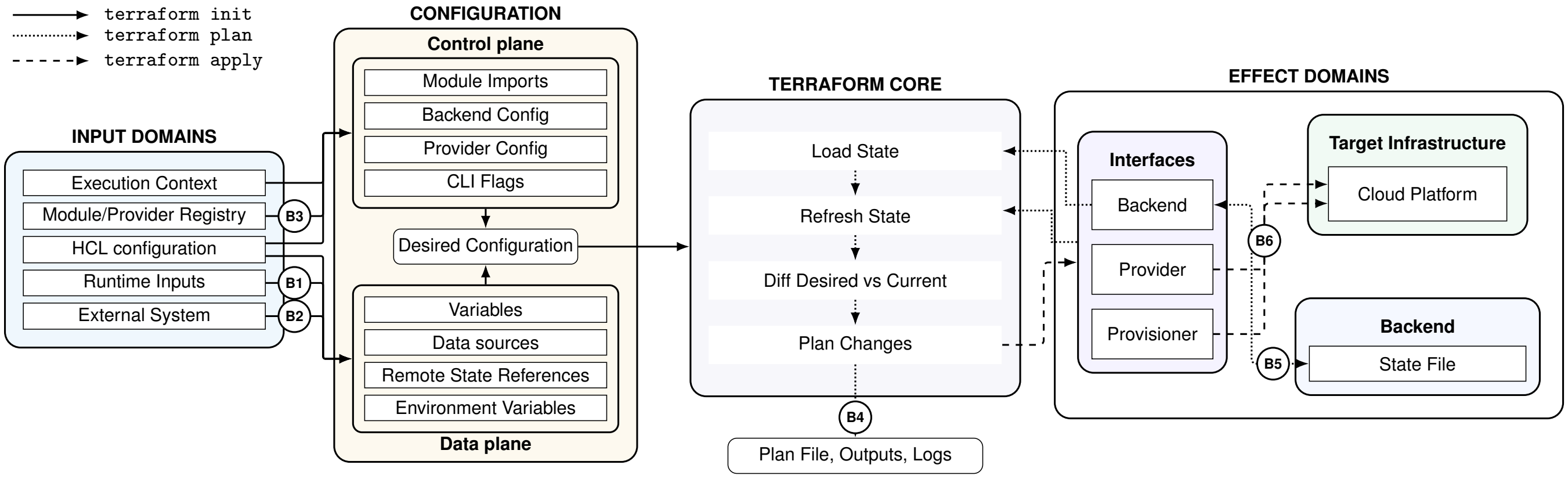

To ground our security analysis, we model the components that participate in a Terraform execution and the trust boundaries between them.
\rev{We define a \emph{trust boundary} as a point at which code, data, or operations pass between components or domains subject to different trust assumptions or privileges.} 
\autoref{fig:execution-model} summarizes this model.
\rev{We identify six trust boundaries (B1--B6), which we describe throughout this section.}
We organize the components into four categories: \emph{Input domains}, which supply code and data to a Terraform run; \emph{Configuration}, which defines and parameterizes the run through the control and data planes; \emph{Terraform Core}, which plans and orchestrates execution; and \emph{Effect domains}, where the consequences of the run materialize, including external interfaces, target infrastructure, and backend. 
\rev{In \autoref{sec:attacks}, we leverage the trust boundaries to conduct a systematic threat analysis, specifying the trust assumptions and attacker capabilities associated with each threat class.}

Our methodology follows an iterative process that combines a review of the official Terraform documentation~\cite{terraform2025docs}, analysis of academic and industry articles~\cite{gitlabTerraformSoftware,plerionHackingTerraform,Spielmann2026Metamorphic}, datasets~\cite{buhler2025terrads}, and our own domain expertise. %
The three workflow phases shown in \autoref{fig:execution-model} are the user-invoked CLI commands that drive the five stages of \autoref{subsec:workflow}: \lstinline|init| and \lstinline|plan| correspond to the identically named stages, while \lstinline|apply| subsumes the apply, emit, and persist stages.

\subsection{Input Domains}\label{subsec:input-domains}
\emph{Input domains} are the external control points that determine who executes a Terraform configuration, which configuration is executed, and how it is parameterized. We identify five such domains.

\tightpar{Execution context}%
The execution context is the environment in which Terraform runs,
typically a CI/CD runner or an operator workstation.
It includes the credentials and environment variables available to the Terraform process.
Because Terraform inherits the runner's identity and filesystem, the execution context determines which cloud APIs, backends, and host-level resources the run can access.

\tightpar{Module/Provider registry}%
\rev{The registry provides reusable Terraform modules and provider plugins that configurations can include as dependencies.} Registries can be public or private and hosted by HashiCorp or by  third parties~\cite{terraformRegistryModules2026}.
Modules are imported into a configuration via the \lstinline|source| attribute of a \lstinline|module| block, making the registry a direct source of code loaded at runtime.

\tightpar{HCL configuration}%
HCL configuration is the primary user-controlled artifact, as illustrated in \autoref{fig:vuln-iac-refs}.
It consists of HCL \lstinline|.tf| files, described in Section~\ref{subsec:config-structure}, and optional local \lstinline|.tfvars| files that assign values to variables.

\tightpar{Runtime inputs}%
Runtime inputs provide the concrete values required to instantiate a configuration whose structure is fixed by the HCL.
They include CLI flags, runtime \lstinline|.tfvars| files, and secrets injected by CI/CD secret managers.
Runtime inputs can affect not only resource attributes but also the shape of the dependency graph itself; for example, variables used in a \lstinline|count| or \lstinline|for_each| expression affect the number of nodes Terraform schedules~\cite{terraformCount2026}.
\rev{Runtime inputs cross a trust boundary
(B1 in \autoref{fig:execution-model}) when supplied
by less-privileged users or external contributors.}

\tightpar{External systems}%
External systems are services that Terraform  queries at runtime to obtain values used during planning or execution.
\rev{Data returned by these systems crosses a trust boundary (B2 in \autoref{fig:execution-model}) when Terraform consumes it during planning or execution.} Examples include HTTP endpoints, external commands, and remote-state objects.

\subsection{Configuration}\label{subsec:configuration}
The \emph{configuration} captures the information required to derive the actions of a Terraform run. It is jointly defined by the \emph{control plane}, which specifies the execution structure, and the \emph{data plane}, which provides runtime values.
Together, they determine the \emph{desired configuration} that Terraform Core evaluates during planning.

\subsubsection{Control plane}\label{subsec:control-plan}
The \emph{control plane} defines the structural elements that Terraform Core uses to orchestrate execution.
These elements are fixed during \lstinline|terraform init| and, unlike data plane values, typically remain unchanged across runs.

\tightpar{Module imports}%
\rev{\lstinline|terraform init| resolves the \lstinline|module| blocks declared in the HCL file and downloads the referenced modules. Imported module code crosses a trust boundary (B3 in \autoref{fig:execution-model}) when it is incorporated into the caller's configuration, as it can use provider configurations and invoke provisioners within the caller's execution context.}

\tightpar{Backend configuration}%
The backend configuration specifies where Terraform stores and retrieves its state, such as
the local filesystem, an AWS S3 bucket, Azure Blob Storage, an HTTP endpoint, or Terraform Cloud.
For remote backends, it also defines the credentials used for state access.

\tightpar{Provider configuration}%
The \lstinline|required_providers| block determines which provider plugins Terraform loads and specifies their version constraints, while \lstinline|provider| blocks configure individual provider instances. Since provider plugins execute within the Terraform runner, they can access system resources.

\tightpar{CLI flags}%
CLI flags can customize initialization and planning behavior.
For example, the \lstinline|-backend-config| flag supplies backend settings, fixing the location of the state file.
Such flags affect how state and execution are configured.

\subsubsection{Data plane}\label{subsec:data-plan}
The \emph{data plane} supplies the runtime values that Terraform evaluates while building a plan.
These values are referenced by the HCL configuration and are expected to vary across runs.
Unlike control plane elements, data plane values are expected to change between runs and often come from systems outside Terraform's control.

\tightpar{Variables}
Variable blocks, resolved from \lstinline|.tfvars| files, CLI options such as \lstinline|-var|, or environment variables such as \lstinline|TF_VAR_*|, provide parameterized inputs to resource attributes.

\tightpar{Data sources}
Data sources retrieve information from existing infrastructure or external systems without creating or modifying resources.
Terraform provides data sources for cloud APIs, HTTP endpoints, and external commands, while users may define custom  sources through providers.

\tightpar{Remote state references}
Remote state references are specialized data sources that consume outputs from another Terraform state stored in a remote backend, creating trust dependencies between 
Terraform configurations.

\tightpar{Environment variables}
Environment variables are external inputs inherited from the execution environment rather than explicitly declared in the HCL configuration. 
They commonly carry provider credentials, logging settings, and feature flags, allowing authentication and runtime behavior to be modified without any corresponding change to the configuration files.

\subsection{Terraform Core}\label{subsec:terraform-core}
After initialization, Terraform Core plans the actions required to reconcile the \emph{desired configuration} with the current deployment state.
This process has four steps.
First, Terraform Core \emph{loads} the current state from the configured backend.
Second, it \emph{refreshes} that state by querying the target platform for the actual attributes of each tracked resource.
Third, it \emph{diffs} the refreshed state with the desired configuration, while expanding module calls and building the  graph described in \autoref{subsec:workflow}.
Finally, it \emph{plans} the create, update, and delete operations needed to eliminate the differences, and serializes the result into a \emph{plan file}.
\rev{Plan files, outputs, and logs cross a trust boundary (B4 in \autoref{fig:execution-model}) when stored, shared, or exposed to lower-privileged consumers.}

During \lstinline|apply|, Terraform traverses the dependency graph and dispatches operations to provider plugins and provisioners through the interface layer.
As resources are created or modified, the state is updated with the attributes returned by providers.
\rev{Because Terraform Core mediates both planning and execution, its decisions depend on the code, data, and artifacts it consumes. Malicious plugins, tampered state, or poisoned plan files can therefore affect execution even when Terraform Core itself remains uncompromised.}

\subsection{Effect Domains}\label{subsec:effect-domains}
The \emph{effect domains} are the elements where the effects of a Terraform run materialize: the interfaces, the target infrastructure, and the backend.

\subsubsection{Interfaces}\label{subsec:interfaces}
Interfaces are the communication mechanisms for Terraform Core to reach external systems.

\tightpar{Backend}%
The backend interface enables Terraform Core to read, write, and, when supported, lock state in the configured storage system throughout an operation.
It is invoked twice per run: once to load state before planning and once to persist state after apply.
\rev{State exchanged between Terraform Core and the backend crosses a trust boundary (B5 in \autoref{fig:execution-model}), as subsequent executions rely on the state retrieved from the backend.}
Supported backends include the local filesystem, object stores, HTTP endpoints, and Terraform Cloud.

\tightpar{Provider}%
Providers are plugin binaries that translate resource declarations into structured API calls to a target platform.
A single execution may load multiple providers (e.g., \lstinline|aws|, \lstinline|kubernetes|), each operating with its own authentication context.
\rev{Provider binaries cross a trust boundary (B3 in \autoref{fig:execution-model}) when they are loaded from external dependencies into the Terraform execution environment, where they execute with the runner's OS privileges.}

\tightpar{Provisioner}%
Provisioners such as \lstinline|local-exec| and \lstinline|remote-exec| run imperative shell commands on the runner or on a remote host during resource creation.
Unlike providers, which issue structured API calls, provisioners execute arbitrary commands and extend Terraform's impact boundary to any reachable host.

\subsubsection{Target Infrastructure}\label{subsec:targets}
The \emph{targets} are the systems on which Terraform's plan is ultimately realized; they define the impact boundary of an execution.
The \textbf{cloud platform} is the primary target of provider API calls.
A successful \lstinline|apply| creates, modifies, or deletes real infrastructure resources such as virtual machines, storage buckets, and network rules on the platform.
\rev{Operations dispatched through providers and provisioners cross a trust boundary (B6 in \autoref{fig:execution-model}) when they reach external target systems under their respective authentication contexts.}
\subsubsection{Backend}\label{subsec:backend}
The backend is the persistent storage system that maintains Terraform's state across runs.
It can be the local filesystem, an object store such as S3 or Azure Blob, an HTTP endpoint, or Terraform Cloud, and is accessed via the backend interface described above.
The \textbf{state file}, stored through the backend interface, records the mapping between configuration addresses and the concrete resources created on the platform.
It serves as the basis for subsequent runs and thus carries forward the trust assumptions of prior executions. A tampered or leaked state file can corrupt future runs or expose sensitive attribute values written by providers.

%% file: tikz/execution_model.tex
\definecolor{inputbg}  {RGB}{239,247,253}
\definecolor{controlbg}{RGB}{253,249,239}
\definecolor{corebg}   {RGB}{247,247,251}
\definecolor{ifacebg}  {RGB}{245,243,255}
\definecolor{targetbg} {RGB}{241,250,244}
\definecolor{statebg}  {RGB}{245,248,255}
\definecolor{boxfill}  {RGB}{255,255,255}

\definecolor{c1col}{RGB}{37,99,168}    %
\definecolor{c2col}{RGB}{197,137,28}   %
\definecolor{c3col}{RGB}{200,69,60}    %
\definecolor{c4col}{RGB}{126,87,194}   %
\definecolor{c5col}{RGB}{60,140,88}    %

\tikzset{
  region/.style    = {rounded corners=7pt, draw, thick, inner sep=8pt},
  inputreg/.style  = {region, fill=inputbg},
  ctrlreg/.style   = {region, fill=controlbg},
  corereg/.style   = {region, fill=corebg},
  ifacereg/.style  = {region, fill=ifacebg},
  tgtreg/.style    = {region, fill=targetbg},
  statereg/.style  = {region, fill=statebg},
  item/.style      = {draw, fill=boxfill, minimum width=3.8cm, minimum height=0.4cm,
                      font=\sffamily\small, align=center, inner sep=2pt},
  subbox/.style    = {draw=black, thick, rounded corners=4pt, fill=none, inner sep=5pt},
  corebox/.style   = {draw, fill=boxfill, minimum width=1.9cm, minimum height=0.78cm,
                      font=\sffamily\small, align=center, inner sep=3pt},
  tgtbox/.style    = {draw, fill=boxfill, minimum width=2.8cm, minimum height=0.85cm,
                      font=\sffamily\small, align=center, inner sep=3pt},
  statebox/.style  = {draw, fill=boxfill, minimum width=3.4cm, minimum height=0.55cm,
                      font=\sffamily\small, align=center, inner sep=3pt},
  stepbox/.style   = {fill=boxfill, minimum width=4.6cm, minimum height=0.60cm,
                      font=\sffamily\small, align=center, inner sep=3pt},
  planfile/.style  = {draw, fill=boxfill, rounded corners=4pt,
                      minimum width=4.0cm, minimum height=0.55cm,
                      font=\sffamily\small, align=center, inner sep=4pt},
  desiredbox/.style= {draw, fill=boxfill, minimum width=2.6cm, minimum height=0.55cm,
                      font=\sffamily\small, align=center, inner sep=2pt,
                      rounded corners=3pt},
  initarr/.style   = {-{Latex[length=2mm]}, thick, rounded corners=1pt},
  planarr/.style   = {-{Latex[length=2mm]}, thick, densely dotted},
  depl/.style      = {-{Latex[length=2mm]}, thick, dashed, rounded corners=2pt},
  bcross/.style    = {circle, draw=black, thick, fill=white, inner sep=0.5pt,
                      minimum size=0.5cm, font=\sffamily\scriptsize\bfseries},
  stateio/.style   = {{Latex[length=2mm]}-{Latex[length=2mm]}, thick, densely dotted,
                      rounded corners=2pt}
}

\resizebox{\textwidth}{!}{%
\begin{tikzpicture}[node distance=0.10cm and 0.50cm, every node/.style={font=\sffamily}]

\node[item] (modimp) {Module Imports};
\node[item, below=of modimp] (bckcfg) {Backend Config};
\node[item, below=of bckcfg] (provcfg) {Provider Config};
\node[item, below=of provcfg] (cliflag) {CLI Flags};
\node[subbox, fit=(modimp)(bckcfg)(provcfg)(cliflag)] (upperbox) {};

\node[desiredbox, below=0.5cm of cliflag] (desiredcfg) {Desired Configuration};

\node[item, below=0.5cm of desiredcfg] (vars) {Variables};
\node[item, below=of vars] (datasrc) {Data sources};
\node[item, below=of datasrc] (remst) {Remote State References};
\node[item, below=of remst] (envvar) {Environment Variables};
\node[subbox, fit=(vars)(datasrc)(remst)(envvar)] (lowerbox) {};

\begin{scope}[on background layer]
  \node[ctrlreg,
        fit=(upperbox)(desiredcfg)(lowerbox),
        inner ysep=0.45cm,
        label={[font={\sffamily\small\bfseries}]above:CONFIGURATION}] (ctrlplan) {};
\end{scope}

\node[font={\sffamily\small\bfseries}, anchor=north]
  (upperboxtitle) at ($(ctrlplan.north)+(0,-0.02cm)$) {Control plane};

\node[font={\sffamily\small\bfseries}, anchor=south]
  (lowerboxtitle) at ($(ctrlplan.south)+(0,0.02cm)$) {Data plane};

\node[item, left=2.0cm of desiredcfg, yshift=1.0cm] (execctx) {Execution Context};
\node[item, below=of execctx] (modreg) {\rev{Module/Provider Registry}};
\node[item, below=of modreg] (hclcfg) {HCL configuration};
\node[item, below=of hclcfg] (rtinput) {Runtime Inputs};
\node[item, below=of rtinput] (sysext) {External System};

\begin{scope}[on background layer]
  \node[inputreg,
        fit=(execctx)(modreg)(hclcfg)(rtinput)(sysext),
        label={[font={\sffamily\small\bfseries}]above:INPUT DOMAINS}] (inputdom) {};
\end{scope}

\node[stepbox, anchor=west] (step1)
  at ($(upperbox.east |- desiredcfg.east)+(1.4cm,1.5cm)$)
  {Load State};

\node[stepbox, below=0.40cm of step1] (step2) {Refresh State};
\node[stepbox, below=0.40cm of step2] (step3) {Diff Desired vs Current};
\node[stepbox, below=0.40cm of step3] (planned) {Plan Changes};

\node[corebox, right=1.4cm of step2, yshift=0.17cm] (backend) {Backend};
\node[corebox, below=0.22cm of backend] (provider) {Provider};
\node[corebox, below=0.22cm of provider] (provisioner) {Provisioner};

\node[font={\sffamily\small\bfseries}, align=center, above=0.08cm of backend]
  (cmpboxtitle) {Interfaces};

\begin{scope}[on background layer]
  \node[ifacereg,
        fit=(cmpboxtitle)(backend)(provider)(provisioner),
        inner sep=6pt] (cmpbox) {};
\end{scope}

\begin{scope}[on background layer]
  \node[corereg,
        fit=(step1)(step2)(step3)(planned),
        inner ysep=0.5cm,
        label={[font={\sffamily\small\bfseries}]above:TERRAFORM CORE}] (tfcore) {};
\end{scope}

\node[planfile, below=1.15cm of planned] (planfile) {Plan File\rev{, Outputs, Logs}};

\node[tgtbox, right=1.8cm of provider, yshift=1.185cm] (cloudplat)
  {Cloud Platform};

\node[font={\sffamily\small\bfseries}, above=0.08cm of cloudplat]
  (targettitle) {Target Infrastructure};

\node[statebox, below=1.95cm of cloudplat] (tfstate)
  {State File};

\node[font={\sffamily\small\bfseries}, above=0.08cm of tfstate]
  (backendtitle) {Backend};

\begin{scope}[on background layer]
  \node[tgtreg,
        fit=(targettitle)(cloudplat),
        inner sep=6pt] (targetinfra) {};

  \node[statereg,
        fit=(backendtitle)(tfstate),
        inner sep=6pt] (backendstore) {};
\end{scope}

\begin{scope}[on background layer]
  \node[region, fill=none,
        fit=(cmpbox)(targetinfra)(backendstore),
        inner sep=10pt,
        label={[font={\sffamily\small\bfseries}]above:EFFECT DOMAINS}] (effectdom) {};
\end{scope}

\node[font=\sffamily\small, anchor=south west] (leg1)
  at (inputdom.west |- ctrlplan.north)
  {\tikz[baseline=-0.5ex]\draw[initarr](0,0)--(1.2cm,0);
   \enspace \texttt{terraform init}};

\node[font=\sffamily\small, below=0.14cm of leg1.south west, anchor=west] (leg2)
  {\tikz[baseline=-0.5ex]\draw[planarr](0,0)--(1.2cm,0);
   \enspace \texttt{terraform plan}};

\node[font=\sffamily\small, below=0.14cm of leg2.south west, anchor=west] (leg3)
  {\tikz[baseline=-0.5ex]\draw[depl](0,0)--(1.2cm,0);
   \enspace \texttt{terraform apply}};

\draw[initarr] (execctx.east) -- ++(0.9,0) |- (upperbox.west);
\draw[initarr] (modreg.east) -- ++(0.9,0) |- (upperbox.west);
\node[bcross] at ($(modreg.east)+(0.45,0)$) {B3};
\draw[initarr] ($(hclcfg.east)+(0,+0.1)$) -- ++(0.9,0) |- (upperbox.west);
\draw[initarr] ($(hclcfg.east)+(0,-0.1)$) -- ++(0.9,0) |- (lowerbox.west);
\draw[initarr] (rtinput.east) -- ++(0.9,0) |- (lowerbox.west);
\node[bcross] at ($(rtinput.east)+(0.45,0)$) {B1};
\draw[initarr] (sysext.east) -- ++(0.9,0) |- (lowerbox.west);
\node[bcross] at ($(sysext.east)+(0.45,0)$) {B2};

\draw[initarr] (upperbox.south) -- (desiredcfg.north);
\draw[initarr] (lowerbox.north) -- (desiredcfg.south);

\draw[initarr] (desiredcfg.east) -- (tfcore.west |- desiredcfg.east);

\draw[planarr] (backend.west) -- ++(-0.4cm,0)
  |- (step1.east);

\draw[stateio] (backend.east) -- ++(0.6cm,0)
  |- (tfstate.west);
\path (backend.east) ++(0.6cm,0) coordinate (stvx);
\node[bcross] at ($(stvx |- tfstate.west)!0.5!(backendstore.west |- tfstate.west)$) {B5};

\draw[planarr] (step1.south) -- (step2.north);
\draw[planarr] (step2.south) -- (step3.north);
\draw[planarr] (step3.south) -- (planned.north);

\draw[planarr] ($(cmpbox.west)+(0,0.16cm)$) -- ++(-0.4cm,0)
  |- ($(step2.east)+(0,0.08cm)$);

\draw[planarr] (planned.south) -- (planfile.north);
\node[bcross] at ($(planfile.north)+(0,0.32cm)$) {B4};

\draw[depl] (provider.east) -- ++(0.8,0)
  |- ($(cloudplat.west)+(0,0.15cm)$);

\draw[depl] (provisioner.east) -- ++(0.8,0)
  |- ($(cloudplat.west)+(0,-0.15cm)$);
\node[bcross] at ($(provider.east)+(0.8,0.45)$) {B6};

\draw[depl] (planned.east) -- ++(0.65cm,0)
  |- ($(cmpbox.west)+(0,-0.16cm)$);

\end{tikzpicture}%
}

%% file: sections/threats.tex
\section{Terraform Threat Analysis}\label{sec:attacks}
We derive the threat classes from the execution and trust-boundary model of \autoref{fig:execution-model} using a four-step methodology. First, we review Terraform documentation~\cite{hashicorpTerraformSecurity,terraformfundamentalsecurity} and prior academic and practitioner reports~\cite{mediumErosionTrust,snykGitFlopsDangers,pentestpartnersTerraformCloud,plerionHackingTerraform} to establish the expected behavior and known security assumptions of each execution component. Second, for each stage of a Terraform run in \autoref{fig:iac-overview}, we enumerate the participating components, security-sensitive assets, and code, data, or artifacts that cross a trust boundary. Third, we identify cases in which an attacker can control or compromise one of these elements and trace how that influence can reach a security-sensitive operation or asset through a concrete Terraform mechanism. Finally, we group threats that share the same entry point, mechanism, and security impact into subclasses, and organize subclasses according to where attacker influence enters or materializes in the Terraform lifecycle.

For each threat, we record the attacker capability, entry point, affected asset, Terraform mechanism, execution phase, and security impact, resulting in five threat classes: \emph{Supply-chain compromise} (\autoref{threats:1}) during initialization;
\emph{control-plane and input compromise} (\autoref{threats:2}) during
planning;
\emph{runtime execution compromise} (\autoref{threats:3}) during planning
or apply;
\emph{core-artifact compromise} (\autoref{threats:4}) through generated
outputs, logs, or plans; and
\emph{state and backend compromise} (\autoref{threats:5}) through
persistent state.

\rev{\tightpar{Attacker Model} We assume that the victim executes Terraform with legitimate access to its configured infrastructure, and that Terraform Core, the root HCL configuration, and the execution environment are trusted. %
We consider two attacker profiles, distinguished by whether the attacker has an account in the victim's Terraform deployment.
We instantiate the attacker capabilities in two settings in which Terraform typically runs on behalf of a team. The first considers managed platforms such as Terraform Enterprise (TFE) which execute runs in workspaces and grant fine-grained permissions over runs, variables, and state~\cite{terraformEnterpriseWorkspacePermissions2026}. The second considers CI/CD pipelines in which a runner executes Terraform with deployment credentials on inputs derived from repository events such as pull requests. %

An \emph{external attacker} has no account in the victim's deployment and influences it through external channels. Examples include a contributor whose pull-request data reaches the pipeline, a publisher or maintainer of an imported module or provider, an operator of an external data source, or a compromise of a storage backend.
A \emph{restricted insider} has an account whose permissions fall below those needed to change infrastructure directly.  Examples include workspace permissions without \emph{Apply runs} in TFE and roles that can set pipeline variables or read logs but not approve deployments in CI/CDs.
In both cases, the attacker does not initially possess privileges equivalent to those obtained through exploitation, and need not initiate a Terraform run. It suffices that a privileged run consumes the attacker-controlled input. We consider each capability independently, without requiring the compromise of other components. \autoref{tab:threat-attacker-model} summarizes the attacker capabilities, the subclasses they enable, and the conditions under which they are exploitable.}

\begin{table}[!t]
  \centering
  \scriptsize
  \caption{\rev{Attacker capabilities, the trust boundary they cross, the subclasses they enable, and the conditions under which they are exploitable.}}
  \label{tab:threat-attacker-model}
  \setlength{\tabcolsep}{2.5pt}
  \renewcommand{\arraystretch}{1.05}
  \begin{tabularx}{\columnwidth}{@{}
    >{\raggedright\arraybackslash\leavevmode}p{2.1cm}
    >{\centering\arraybackslash\leavevmode}p{0.35cm}
    >{\raggedright\arraybackslash\leavevmode}p{1.15cm}
    >{\raggedright\arraybackslash\leavevmode}X@{}}
    \toprule
    \rev{\textbf{Capability}} &
    \rev{\textbf{B.}} &
    \rev{\textbf{Enables}} &
    \rev{\textbf{Remotely exploitable when}} \\
    \midrule
    \rev{Publish or alter an imported module or provider} & \rev{B3} &
    \rev{C1.1, C1.2} &
    \rev{Provider is unpinned or not verified} \\
    \midrule
    \rev{Set runtime inputs} & \rev{B1} &
    \rev{C2.1, C2.2, C3.1, C3.3} &
    \rev{TFE: \emph{Read and write variables}; CI: untrusted data (\eg PR fields, branch names) mapped into \texttt{TF\_VAR\_*}} \\
    \midrule
    \rev{Control external data or upstream state outputs} & \rev{B2} &
    \rev{C2.3, C3.2} &
    \rev{TFE: \emph{Read and write state} on a consumed upstream workspace; otherwise, a remote data source with weaker access control than the runner} \\
    \midrule
    \rev{Read outputs, logs, or run data} & \rev{B4} &
    \rev{C4.1} &
    \rev{TFE: \emph{Read runs}, \emph{Read outputs only}; CI: logs publicly accessible} \\
    \midrule
    \rev{Read/write a stored plan} & \rev{B4} &
    \rev{C4.2} &
    \rev{Plan is kept in shared storage; Write access is granted to the plan} \\
    \midrule
    \rev{Read state} & \rev{B5} &
    \rev{C5.1} &
    \rev{TFE: \emph{Read state}; otherwise, a permissive backend ACL} \\
    \midrule
    \rev{Write state} & \rev{B5} &
    \rev{C5.2} &
    \rev{TFE: \emph{Read and write state}; otherwise, backend write access granted independently of apply rights} \\
    \midrule
    \rev{Control the backend or its channel} & \rev{B5} &
    \rev{C5.3} &
    \rev{Backend is compromised, or state transport is unauthenticated or unencrypted} \\
    \bottomrule
  \end{tabularx}
  \par\vspace{2pt}
  \begin{minipage}{0.98\columnwidth}
    \scriptsize
    \rev{B.: trust boundary in \autoref{fig:execution-model}. TFE: Terraform Enterprise (workspace permission)~\cite{terraformEnterpriseWorkspacePermissions2026}; CI: continuous integration system; ACL: access control list.}
  \end{minipage}
\end{table}

\subsection{Class 1: Supply-Chain Compromise}
\label{threats:1}
\tightpar{\textit{Threat model}}
\rev{This class considers an external attacker who publishes or compromises an imported module or provider artifact, \eg through malicious publication or maintainer compromise. These artifacts cross B3 in \autoref{fig:execution-model} when introduced into the victim's execution environment. The victim's root configuration remains benign, and the attacker does not require prior access to the runner or  infrastructure credentials.}

\tightpar{\textit{Security impact and \rev{exploitability}}}
A malicious module operates in the caller's Terraform context: it can issue operations through caller-provided provider configurations, influence outputs and state, and use provisioners to execute code with the runner's privileges.
A malicious provider has direct native-code execution as a process on the Terraform runner and can access system resources under the runner's OS identity.
A supply-chain compromise can lead to arbitrary execution, secret exposure, state manipulation, or unintended resource operations. 
\rev{C1.1 and C1.2 are remotely exploitable whenever the victim imports a malicious module or provider. For providers, this requires that the victim does not pin the provider version or verify its checksum.}
\subsubsection*{C1.1: Module Supply Chain}
A compromised module introduces malicious HCL constructs \eg provisioners and external data sources that execute during the caller's \lstinline|plan| or \lstinline|apply|.
Because the module runs in the caller's context, it consumes passed variables, provider credentials, and resource outputs passed into it, enabling command execution on the runner, secret exfiltration through outputs or logs, and persistent side effects via state.
In practice, delivery occurs through \emph{module source substitution} (typosquatting, registry compromise) or by poisoning a pinned version in a dependency chain.

\subsubsection*{C1.2: Provider Supply Chain}
In a provider supply-chain attack, the attacker controls a native process that translates provider configuration and resource attributes into API calls. 
A malicious provider can observe values supplied through its schemas, intercept secrets passed to it, and alter requests issued to the target platform.
\rev{Once admitted into the execution environment through B3, a malicious provider can tamper with state refreshes and plan results, causing long-lived drift between the configuration and the real infrastructure.
}

\subsection{Class 2: Control-Plane and Input Compromise}
\label{threats:2}
\tightpar{\textit{Threat model}}
\rev{This class considers an external attacker or a restricted insider who controls runtime inputs or external data that cross B1 or B2 in \autoref{fig:execution-model} and shape the plan. The attacker cannot modify the root HCL code or its dependencies and cannot perform equivalent infrastructure operations.}

\tightpar{\textit{Security impact and \rev{exploitability}}}
Attacker-controlled data-plane inputs can change which resources Terraform plans, and where those changes are applied, without modifying the configuration files.
Such values may redirect resource operations, alter provider- or backend-relevant parameters, select unintended execution targets, or reach execution sinks that run under the victim's provider identity.

Unlike Class~1, where a malicious imported artifact is itself the finding, Class~2 threats are value-dependent, meaning the configuration may be benign, but a specific runtime value activates the threat when it flows from an untrusted data plane source into a control plane sink. 
Detecting these threats therefore requires tracking value propagation from attacker-controlled inputs to security-relevant Terraform constructs. 
\rev{Exploiting C2.1 and C2.2 requires control over runtime inputs, whereas C2.3 requires control over an external data source or upstream state. \autoref{tab:threat-attacker-model} illustrates how these capabilities are obtained based on the attacker profile.}

\tightpar{\textit{Case Study: Missing Input Validation}}%
This case study corresponds to report RQ1-01 in \autoref{tab:rq1c-reports} in our evaluation.
Figure~\ref{fig:azuresandbox-vwan-validation} illustrates a missing cross-variable validation.
In \protect\circled{1}, an attacker who can control the runtime inputs supplies \lstinline|vwan = true| together with \lstinline|vnet_app = false|.
In \protect\circled{2}, the \lstinline|module "vwan"| block in \lstinline|main.tf| is instantiated (its own \lstinline|count| evaluates to \lstinline|1|) and unconditionally dereferences \lstinline|module.vnet_app[0]|.
When \lstinline|vnet_app = false|, the \lstinline|vnet_app| module has \lstinline|count = 0|.
The indexed reference therefore resolves to an empty tuple, and Terraform aborts with an error rather than identifying the violated variable constraint.
The upstream fix adds a validation block to the \lstinline|vwan| variable, which checks that if \lstinline|vwan| is true, then \lstinline|vnet_app| must also be true before any resource is evaluated.
\input{tikz/microsoft_case_study_validation.tex}

\subsubsection*{C2.1: Configuration Manipulation}\label{threats:2.1}
This subclass captures cases where attacker-controlled data plane inputs enter the configuration without sufficient validation or constraint at plan time.
The issue is not tied to a particular sink, but to the loss of data-flow integrity, meaning untrusted values are interpreted as configuration data and used to shape Terraform's behavior.
Such values may influence resource arguments, module parameters, or other constructs that affect what Terraform plans.

\subsubsection*{C2.2: Execution-Domain Redirection}\label{threats:2.2}
Beyond shaping the plan's content, an attacker can target where it executes by influencing backend and provider configurations, which determine state storage, credentials, and infrastructure endpoints.
This subclass captures cases where attacker-controlled data plane inputs flow into these boundary-defining constructs, causing Terraform to evaluate or apply a benign configuration in an unintended domain such as cloud or state storage.
Such values can redirect Terraform to attacker-controlled state, accounts, regions, or service endpoints.
Unlike generic configuration injection, the key risk is an endpoint integrity violation: untrusted data does not merely shape the plan, but changes \emph{where} and \emph{under whose authority} Terraform operates.

\subsubsection*{C2.3: External Data Poisoning}\label{threats:2.3}
Variables are not the only way for untrusted data to enter the configuration: Terraform also retrieves values from remote state and external data sources.
This subclass captures cases where attacker-controlled external data is trusted without validation, poisoning the assumptions on which Terraform computes the plan.
Unlike C2.2, which changes \emph{where} Terraform operates, this subclass affects the \emph{integrity} of configuration by using external data in the plan rather than internal inputs in C2.1
Manipulated outputs or external inputs may supply network identifiers, access constraints, or deployment parameters, causing Terraform to produce a valid plan from false assumptions.

\subsection{Class 3: Runtime Execution Compromise}\label{threats:3}
\tightpar{\textit{Threat model}}
\rev{This class considers the same attackers and inputs as Class~2 (B1 and B2 in \autoref{fig:execution-model}), but the attacker-controlled values reach security-sensitive constructs, such as provisioners, external data sources, or templates. Unlike Classes~1 and~2, this class concerns benign configurations in which these constructs cause direct or indirect execution, or other unauthorized side effects during \lstinline|plan| or \lstinline|apply|.}

\tightpar{\textit{Security impact and \rev{exploitability}}}
This class compromises Terraform's execution environment rather than only its planned configuration.
When untrusted inputs reach execution-relevant sinks, they may cause command execution, filesystem access, or other side effects on the runner, provisioned infrastructure, or reachable systems during \lstinline|plan| or \lstinline|apply|.
Unlike Class~2, the impact is not a manipulated plan but attacker-driven execution.
Detecting it requires tracing flows across modules and other intermediate configuration constructs.
\rev{Exploiting C3.1 and C3.3 primarily requires the attacker (external or insider) to control runtime inputs, whereas C3.2 requires control over an external data source. The conditions under which these capabilities are exploitable are illustrated in~\autoref{tab:threat-attacker-model}.}

\tightpar{\textit{Case Study: Command-injection exploit}}
This case study corresponds to Figure~\ref{fig:bug-injection} already discussed in \autoref{subsec:bug}.

\subsubsection{C3.1: Direct Execution Sinks}
Direct execution constructs such as \lstinline|local-exec| and \lstinline|remote-exec| mark the clearest shift from declarative configuration to imperative execution.
When attacker-controlled data plane input reaches into command strings, script parameters, or execution environments without validation, it can alter the command structure, inject commands, or redirect execution flow, with direct side effects on the runner and on its connected resources defined at top-level blocks as explained in~\autoref{subsec:bug}.
The impact occurs at \lstinline|apply| time, making it more difficult to detect. 

\subsubsection{C3.2: Indirect Execution Sinks}
Indirect execution constructs 
can turn attacker-controlled data plane inputs into executable payloads or persistent side effects.
Examples include external data sources, file-writing resources, \lstinline|templatefile| outputs used as cloud-init scripts, or passed to external custom data sources.
Injection and execution may be separated across phases or machines: a script written to a file may later be executed by a provisioner or consumed by another configuration, hiding the eventual effect from local review~\cite{pentestpartnersTerraformCloud}.

\subsubsection{C3.3: Dependency-Graph Manipulation}
Unlike the previous subclasses, this subclass concerns whether and how often an existing effect is realized. 
Attacker-controlled values used in \lstinline|count| or \lstinline|for_each| can create or suppress resource instances, while trigger values can cause replacement and re-execution.
The attacker therefore changes whether an existing sink executes, rather than necessarily changing its execution order.
The attacker does not add a new sink, instead they only change the execution order so an existing sink runs when more sensitive values are available.

\subsection{Class 4: Core-Artifact Compromise}\label{threats:4}
\tightpar{\textit{Threat model}}
\rev{This class considers a restricted insider with read or write access to Terraform-generated artifacts, including outputs, logs, and stored plans, or an external attacker when these artifacts are publicly visible, \eg in CI/CD logs. For stored plans, this attack surface corresponds to B4 in \autoref{fig:execution-model}, particularly when plans are transferred between planning and deployment phases.}
 
\tightpar{\textit{Security impact and \rev{exploitability}}}
This class compromises the confidentiality or integrity of Terraform-generated artifacts and can affect downstream steps within the automation pipeline.
Because outputs and logs are often stored in CI/CD systems, leaked data can persist and be used by attackers for further exploitation~\cite{pentestpartnersTerraformCloud}. 
\rev{C4.1 exploitability assumes an attacker (insider or external) with read access to outputs through TFE workspace permissions or CI/CD logs. C4.2 exploitability assumes an attacker with read/write access to the stored plan artifacts~\cite{atlantisGHSA5vwh} under the conditions in~\autoref{tab:threat-attacker-model}.}

\tightpar{\textit{Case Study: Missing Sensitive Output Marker}}%
This case study corresponds to report RQ1-04 in \autoref{tab:rq1c-reports}.
Figure~\ref{fig:sensitive-output-leak} illustrates the reported output-disclosure pattern, in which IPsec tunnel shared secrets are forwarded through a Terraform output and may be exposed through Terraform artifacts.
In \protect\circled{1}, the secret can come either from caller-provided tunnel configuration or from a generated fallback value.
The output block selects one of these values and publishes it as part of the shared-secret output.
In \protect\circled{2}, if the output is not explicitly marked as sensitive, Terraform treats the value as ordinary output data.
The secret may therefore appear in the plan/apply diff, in the final output section, and in CI/CD logs, and, in \protect\circled{3}, may be read by an attacker.
The upstream fix marks the output as sensitive, preventing accidental disclosure in user-facing Terraform output.
This complements ephemeral values, needed when sensitive data should not be persisted in state. 
\input{tikz/case_study_sensitive_output.tex}

\subsubsection*{C4.1: Secret Leakage} 
\lstinline|Outputs| construct is an explicit data carrier from Core to the outside world. 
Every module in the dependency graph can produce outputs and write values from data plane sources into the CLI and also plan files, including secrets and sensitive metadata.
They are useful for integration but also create a disclosure surface when a sensitive value flows into an output without protection.

\subsubsection*{C4.2: Plan Tampering}
A Terraform plan file (\lstinline|.tfplan|) serializes the actions Terraform intends to apply, including the concrete values passed to every block in Terraform.
In review-then-deploy pipelines, plans are often produced by one CI job, stored as build artifacts, and applied to the cloud. 
This makes them sensitive for two reasons: First, plans contain plaintext sensitive values even when Terraform redacts them from the textual diff, so read access can leak secrets without backend access.
Second, applying a saved plan executes that artifact rather than recomputing intent; if an attacker tampers with the plan before deployment, they may alter infrastructure changes or provisioner commands.
Plan files are therefore high-value artifacts whenever they traverse lower-trust storage or pipeline stages.

\subsection{Class 5: State and Backend Compromise}\label{threats:5}
\tightpar{\textit{Threat model}}
\rev{This class considers a restricted insider who can read or modify the Terraform state, or an external attacker who compromises the backend service or its communication channel, affecting B5 in \autoref{fig:execution-model}. These capabilities may arise from permissive storage policies, restricted workspace permissions, or compromised backend credentials~\cite{plerionHackingTerraform}.}

\tightpar{\textit{Security impact and \rev{exploitability}}}
Terraform state is security-critical because it records resource bindings, provider metadata, outputs, and sensitive values.
If the state file or its backend is compromised, an attacker may disclose secrets, corrupt resource mappings, replay stale or attacker-chosen state, or redirect future operations.
Because Terraform reuses state across runs, the impact can persist even when the \iac program itself is unchanged.
\rev{Exploitability for C5.1 requires read access to the state file, either through TFE workspace permissions or permissive backend ACLs. C5.2 requires write access to the state file~\cite{cve202513432}, or backend write access. C5.3 requires backend compromise or unauthenticated transport~\cite{cve201919316} through the conditions illustrated in~\autoref{tab:threat-attacker-model}.}

\tightpar{\textit{Case Study: Missing Ephemeral State Boundary}}%
This case study corresponds to report RQ1-06 in \autoref{tab:rq1c-reports}.
Figure~\ref{fig:ephemeral-google-client-config} illustrates the reported state-persistence issue, in which a Google access token is retrieved during Terraform execution and then persisted into Terraform state.
In \protect\circled{1}, a Terraform variable from \lstinline|variables.tf| influences the provider configuration in \lstinline|secops-providers.tf|.
The configuration retrieves a Google access token through the \lstinline|google_client_config| data source and passes the credential into a provider authentication block.
Because the value originates from a regular data source rather than from an ephemeral resource, Terraform treats the token as part of the persistent execution state.
In \protect\circled{2}, the token propagates into Terraform's internal state representation and is therefore serialized into the state file.
In \protect\circled{3}, the state file becomes a persistent plaintext artifact stored either locally or in a remote backend.
In \protect\circled{4}, an attacker who gains read access to the state file can recover the credential and reuse it to authenticate against Google Cloud APIs.
The upstream fix replaces the persistent data source with Terraform's newer \lstinline|ephemeral| mechanism.
Ephemeral values exist only during execution and are excluded from Terraform state and plan artifacts, preventing the access token from being persisted and establishing an explicit ephemeral trust boundary.
\input{tikz/google_case_study_ephemeral.tex}

\subsubsection*{C5.1: State Secrecy Violations}
State secrecy violations occur when an attacker gains read access to the contents of Terraform state.
The key issue is that state is not merely bookkeeping metadata: it may contain resource identifiers, configuration-derived values, provider-returned attributes, and secrets that Terraform must preserve to manage infrastructure correctly.
Unauthorized read access can therefore reveal cloud credentials, tokens, private keys, connection material, or deployment-sensitive topology, even when the configuration itself appears benign.
The subclass targets confidentiality rather than execution correctness; a single read may already suffice to leak high-value secrets, and the attacker can chain this disclosure into a broader compromise, for example, an RSA private key extracted from state can be used directly to authenticate against external systems.

\subsubsection*{C5.2: State Integrity Violations}
State integrity violations arise when an attacker can modify Terraform state so that it no longer faithfully represents the managed infrastructure.
Terraform treats the state as the authoritative mapping between configuration addresses and real-world resources, so tampering with resource bindings, instance identifiers, stored attributes, or provider metadata makes Terraform compute a valid-looking plan over a corrupted view of the deployment.
The impact is the corruption of subsequent executions: Terraform may update the wrong resource, recreate existing objects, fail to detect attacker-induced drift, or preserve malicious changes as the expected state.
Since the manipulated state is reused across runs or passed to a \lstinline|resource| block later, the attack persists even when the \iac program itself remains unchanged, redirecting infrastructure operations without any visible configuration change.

\subsubsection*{C5.3: Backend Trust Violations}
Backend trust violations occur when the channel used to access Terraform state is subverted: the state object may remain intact, but the backend that serves it is no longer trustworthy.
Terraform may be redirected to an attacker-controlled store, authenticate with unintended credentials, or write state to an additional exfiltration endpoint.
Because Terraform treats the backend response as the current state, a compromised backend can fabricate an infrastructure view, capture state writes, or serve stale snapshots that enable replay attacks.
Unlike state-secrecy and state-integrity violations, which target the contents of the state, this subclass targets the trust relationship between Terraform Core and the storage layer; once the backend is configured, this relationship is rarely revalidated, so such compromises persist across runs without visible changes to the configuration.

\section{\ToolName}
\label{sec:implementation}
\noindent
We implement \ToolName, a static analysis tool for detecting security flows in Terraform programs. Given a project and  source-sink specifications derived from flow-dependent threat subclasses of \autoref{sec:attacks},  \ToolName constructs a typed, directed propagation graph from the project's HCL files and then evaluates source-to-sink reachability over that graph.  \ToolName is implemented in Python ($\sim$2,300 LoC), using an HCL2 parser. Appendix~\ref{subsec:internals} provides the implementation details.

Nodes represent HCL constructs such as variables, locals, resources, data sources, outputs, provider configurations, provisioners, and selected expression constructs. \ToolName extracts references from HCL expressions and adds edges from referenced values to their consumers, following the direction of value propagation. Since \ToolName does not evaluate provider-specific semantics or runtime conditions, the graph conservatively retains paths that may be infeasible in an execution.

\ToolName connects modules into a graph across a project. Local modules are resolved recursively, while remote modules already installed by Terraform are located through the module manifest. Module call arguments are connected to the associated child module variables, and child outputs are connected back to references in the caller. This allows reachability to span multiple levels of module composition rather than analyzing modules in isolation.

For each supported subclass, \ToolName selects sources and sinks by node kind and qualified identifier, and performs forward reachability from every matching source. The analysis covers subclasses C2.1--C2.3, C3.1--C3.3, and C4.1 (\autoref{sec:attacks}). Classes~1 and 5 are structural threats whose feasibility primarily depends on compromised dependencies or state/backend access, while C4.2 is outside \ToolName{}'s reachability analysis. A reported path establishes potential propagation in \ToolName’s static abstraction, not exploitability. An exploitation additionally depends on attacker control of sources, runtime conditions, and sink semantics. Section  \ref{sec:evaluation} evaluates both path correctness and practical security relevance.

%% file: tikz/microsoft_case_study_validation.tex
\providecommand{\codeopen}{\char`\{}
\providecommand{\codeclose}{\char`\}}
\begin{figure}[t]
\centering
\resizebox{\columnwidth}{!}{%
\begin{tikzpicture}[
    font=\scriptsize,
    attack/.style={-{Latex[length=1.6mm]}, thick},
    stepnode/.style={
        shape=circle, draw=black, line width=0.35pt, fill=white, text=black,
        inner sep=0pt, minimum width=2.8mm, minimum height=2.8mm, font=\bfseries\tiny
    },
    payloadbox/.style={
        fill=PayloadBg, rounded corners=1.2pt, line width=0.35pt, align=left,
        inner sep=1.2pt, font=\ttfamily\fontsize{5pt}{6pt}\selectfont,
        minimum width=12mm, minimum height=2mm
    }
]
\node[
    draw,
    rounded corners=1.5pt,
    minimum width=48mm,
    minimum height=34.5mm,
    anchor=north west,
    fill=white,
    inner sep=0pt
] (mainfile) at (0,2) {};
\node[
    fill=black!8,
    minimum width=48mm,
    minimum height=3mm,
    anchor=north west,
    inner sep=0pt,
    rounded corners=1.5pt
] at (mainfile.north west) {};
\path[draw=black!50, fill=black!15]
    ([xshift=-4.2mm]mainfile.north east) --
    (mainfile.north east) --
    ([yshift=-4.2mm]mainfile.north east) --
    cycle;
\node[anchor=west, font=\bfseries\tiny]
    at ([xshift=1.4mm, yshift=-1.5mm]mainfile.north west) {\texttt{main.tf}};
\node[
    anchor=north west,
    align=left,
    font=\ttfamily\fontsize{5pt}{6pt}\selectfont,
    text width=48mm
] at ([xshift=0mm,yshift=-2mm]mainfile.north west) {%
{\color{CodeLineNo}43}\quad
\textcolor{CodeComment}{\# ...}\\
{\color{CodeLineNo}44}\quad
\textcolor{CodeKeyword}{module} \textcolor{CodeString}{"vnet\_app"} \codeopen\\
{\color{CodeLineNo}45}\quad
\quad source = \textcolor{CodeString}{"./modules/vnet-app"}\\
{\color{CodeLineNo}46}\quad
\quad count  = var.vnet\_app ? 1 : 0\\
{\color{CodeLineNo}47}\quad
\codeclose\\
{\color{CodeLineNo}48}\quad\\
{\color{CodeLineNo}49}\quad
\textcolor{CodeKeyword}{module} \textcolor{CodeString}{"vwan"} \codeopen\\
{\color{CodeLineNo}50}\quad
\quad source = \textcolor{CodeString}{"./modules/vwan"}\\
{\color{CodeLineNo}51}\quad
\quad count  = var.vwan ? 1 : 0\\
{\color{CodeLineNo}52}\quad
\quad virtual\_networks = \codeopen\\
{\color{CodeLineNo}53}\quad
\quad\quad virtual\_network\_app =\\
{\color{CodeLineNo}54}\quad
\quad\quad\quad \textcolor{AttackRed}{module.vnet\_app[0]}.resource\_ids[\textcolor{CodeString}{"..."}]\\
{\color{CodeLineNo}55}\quad
\quad \codeclose\\
{\color{CodeLineNo}56}\quad
\codeclose\\
{\color{CodeLineNo}57}\quad
\textcolor{CodeComment}{\# ...}
};
\node[
    draw,
    rounded corners=1.5pt,
    minimum width=26mm,
    minimum height=16mm,
    anchor=north west,
    fill=white,
    inner sep=0pt
] (variablesfile) at (35mm,23mm) {};
\node[
    fill=black!8,
    minimum width=26mm,
    minimum height=3mm,
    anchor=north west,
    inner sep=0pt,
    rounded corners=1.5pt
] at (variablesfile.north west) {};
\path[draw=black!50, fill=black!15]
    ([xshift=-4.2mm]variablesfile.north east) --
    (variablesfile.north east) --
    ([yshift=-4.2mm]variablesfile.north east) --
    cycle;
\node[
    anchor=west,
    font=\bfseries\tiny
] at ([xshift=1.4mm,yshift=-1.5mm]variablesfile.north west)
    {\texttt{variables.tf}};
\node[
    anchor=north west,
    align=left,
    font=\ttfamily\fontsize{5pt}{6pt}\selectfont,
    text width=26mm
] at ([xshift=0mm,yshift=-2mm]variablesfile.north west) {%
{\color{CodeLineNo}01}\quad
\textcolor{CodeKeyword}{variable} \textcolor{CodeString}{"vnet\_app"} \codeopen\\
{\color{CodeLineNo}02}\quad
\quad type = \textcolor{CodeType}{bool}\\
{\color{CodeLineNo}03}\quad
\codeclose\\
{\color{CodeLineNo}04}\quad
\textcolor{CodeKeyword}{variable} \textcolor{CodeString}{"vwan"} \codeopen\\
{\color{CodeLineNo}05}\quad
\quad type = \textcolor{CodeType}{bool}\\
{\color{CodeLineNo}06}\quad
\codeclose
};
\node[alice, minimum size=4mm] (operator) at (0.4,2.3) {};
\node[payloadbox, anchor=west, inner sep=0.6pt,
    font=\ttfamily\fontsize{5pt}{6pt}\selectfont]
    (payload) at ([xshift=3mm]operator.east)
    {vwan=true, vnet\_app=false};
\draw[thick] (operator.east) to[out=0, in=180, looseness=1] (payload.west);
\draw[attack]
    ([xshift=0mm]payload.east)
    to[bend right=10, in=230, looseness=1.5]
    coordinate[pos=0.55] (s1)
    ([xshift=-13mm,yshift=-6mm]variablesfile.north);
\node[stepnode,left=0.5mm of s1] {1};
\draw[attack]
    ([xshift=-8.2mm,yshift=-4mm]variablesfile.north)
    to[bend left=15]
    coordinate[pos=0.4] (s2)
    ([xshift=7.8mm,yshift=-10.5mm]mainfile.north);
\node[stepnode,left=0.5mm of s2] {2};

\draw[attack]
    ([xshift=-8.2mm,yshift=-10.2mm]variablesfile.north)
    to[bend left=15]
    coordinate[pos=0.55] (s3)
    ([xshift=3.5mm,yshift=-21mm]mainfile.north);
\node[stepnode,left=0.5mm of s3] {2};

\draw[attack]
    ([xshift=-20.2mm,yshift=-6mm]mainfile.north)
    to[bend right=20]
    coordinate[pos=0.75] (s4)
    ([xshift=-15mm,yshift=-27mm]mainfile.north);
\node[stepnode,left=0.5mm of s4] {3};

\end{tikzpicture}%
}
\caption{Missing input validation (RQ1-01), \autoref{tab:rq1c-reports}.}
\label{fig:azuresandbox-vwan-validation}
\end{figure}
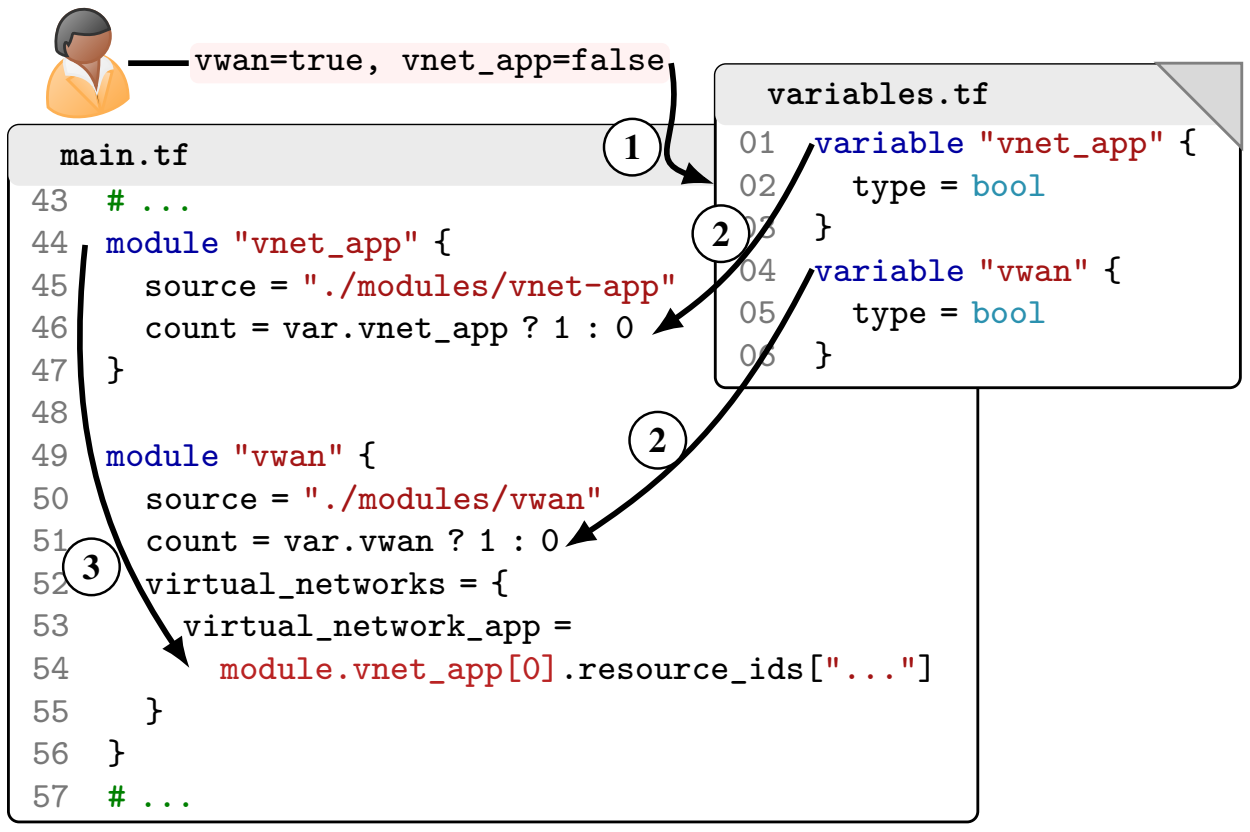

%% file: tikz/case_study_sensitive_output.tex
\begin{figure}[t]
\centering
\resizebox{0.98\columnwidth}{!}{%
\begin{tikzpicture}[
    font=\scriptsize,
    leakflow/.style={-{Latex[length=1.6mm]}, thick},
    stepnode/.style={
        shape=circle,
        draw=black,
        line width=0.35pt,
        fill=white,
        text=black,
        inner sep=0pt,
        minimum width=2.8mm,
        minimum height=2.8mm,
        font=\bfseries\tiny
    },
    leakbox/.style={
        draw=AttackRed,
        fill=PayloadBg,
        rounded corners=1.2pt,
        line width=0.35pt,
        align=left,
        inner sep=1.2pt,
        font=\ttfamily\fontsize{4pt}{5pt}\selectfont
    }
]

\node[
    draw,
    rounded corners=1.5pt,
    fill=white,
    minimum width=35mm,
    minimum height=20.5mm,
    anchor=north west,
    inner sep=0pt
] (outputfile) at (0,0) {};

\node[
    fill=black!8,
    draw=none,
    minimum width=35mm,
    minimum height=2.8mm,
    anchor=north west,
    inner sep=0pt,
    rounded corners=1.5pt
] (outputheader) at (outputfile.north west) {};

\node[
    anchor=west,
    font=\bfseries\tiny
] at ([xshift=1.5mm]outputheader.west) {\texttt{outputs.tf}};

\path[draw=black!50, fill=black!15]
    ([xshift=-4.2mm]outputfile.north east) --
    (outputfile.north east) --
    ([yshift=-4.2mm]outputfile.north east) --
    cycle;

\node[
    anchor=north west,
    align=left,
    font=\ttfamily\fontsize{4pt}{5pt}\selectfont,
    text width=35mm
] at ([xshift=0mm,yshift=-1.9mm]outputfile.north west) {%
{\color{CodeLineNo}69}\quad
\textcolor{CodeComment}{\# ...}\\
{\color{CodeLineNo}70}\quad
\textcolor{CodeKeyword}{output} \textcolor{CodeString}{"shared\_secrets"} \codeopen\\
{\color{CodeLineNo}71}\quad
\quad description =\\
{\color{CodeLineNo}72}\quad
\quad\quad \textcolor{CodeString}{"IPSEC tunnels secrets."}\\
{\color{CodeLineNo}73}\quad
\quad value = \codeopen\\
{\color{CodeLineNo}74}\quad
\quad\quad for k, v in \textcolor{AttackRed}{var.tunnels}\\
{\color{CodeLineNo}75}\quad
\quad\quad : k => coalesce(\\
{\color{CodeLineNo}76}\quad
\quad\quad\quad \textcolor{AttackRed}{v.shared\_secret, local.secret)},\\
{\color{CodeLineNo}77}\quad
\quad \codeclose \codeclose\\
{\color{CodeLineNo}78}\quad
\textcolor{CodeComment}{\# ...}
};

\node[
    draw,
    rounded corners=1.5pt,
    fill=white,
    minimum width=21mm,
    minimum height=17mm,
    anchor=north west,
    inner sep=0pt
] (variablesfile) at ([xshift=-7mm, yshift=2mm]outputfile.north east) {};

\node[
    fill=black!8,
    draw=none,
    minimum width=21mm,
    minimum height=2.8mm,
    anchor=north west,
    inner sep=0pt,
    rounded corners=1.5pt
] (variablesheader) at (variablesfile.north west) {};

\node[
    anchor=west,
    font=\bfseries\tiny
] at ([xshift=1.5mm]variablesheader.west) {\texttt{variables.tf}};

\path[draw=black!50, fill=black!15]
    ([xshift=-4.2mm]variablesfile.north east) --
    (variablesfile.north east) --
    ([yshift=-4.2mm]variablesfile.north east) --
    cycle;

\node[
    anchor=north west,
    align=left,
    font=\ttfamily\fontsize{4pt}{5pt}\selectfont,
    text width=22mm
] at ([xshift=0mm,yshift=-1.9mm]variablesfile.north west) {%
{\color{CodeLineNo}59}\quad
\textcolor{CodeComment}{\# ...}\\
{\color{CodeLineNo}60}\quad
\textcolor{CodeKeyword}{variable} \textcolor{CodeString}{"tunnels"} \codeopen\\
{\color{CodeLineNo}61}\quad
\quad type = map(object(\codeopen\\
{\color{CodeLineNo}62}\quad
\quad\quad shared\_secret =\\
{\color{CodeLineNo}63}\quad
\quad\quad\quad \textcolor{AttackRed}{optional(string)}\\
{\color{CodeLineNo}64}\quad
\quad \codeclose))\\
{\color{CodeLineNo}65}\quad
\codeclose\\
{\color{CodeLineNo}66}\quad
\textcolor{CodeComment}{\# ...}
};

\node[
    draw,
    rounded corners=1.5pt,
    fill=white,
    minimum width=31mm,
    minimum height=17mm,
    anchor=north west,
    inner sep=0pt
] (mainfile) at ([yshift=-21mm]outputfile.north west) {};

\node[
    fill=black!8,
    draw=none,
    minimum width=31mm,
    minimum height=2.8mm,
    anchor=north west,
    inner sep=0pt,
    rounded corners=1.5pt
] (mainheader) at (mainfile.north west) {};

\node[
    anchor=west,
    font=\bfseries\tiny
] at ([xshift=1.5mm]mainheader.west) {\texttt{main.tf}};

\path[draw=black!50, fill=black!15]
    ([xshift=-4.2mm]mainfile.north east) --
    (mainfile.north east) --
    ([yshift=-4.2mm]mainfile.north east) --
    cycle;

\node[
    anchor=north west,
    align=left,
    font=\ttfamily\fontsize{4pt}{5pt}\selectfont,
    text width=31mm
] at ([xshift=0mm,yshift=-1.9mm]mainfile.north west) {%
{\color{CodeLineNo}19}\quad
\textcolor{CodeComment}{\# ...}\\
{\color{CodeLineNo}20}\quad
\textcolor{CodeKeyword}{locals} \codeopen\\
{\color{CodeLineNo}21}\quad
\quad secret = \textcolor{AttackRed}{random\_id.secret.b64\_url}\\
{\color{CodeLineNo}22}\quad
\codeclose\\
{\color{CodeLineNo}23}\quad
resource \textcolor{CodeString}{"random\_id"} \textcolor{CodeString}{"secret"} \codeopen\\
{\color{CodeLineNo}24}\quad
\quad byte\_length = 8\\
{\color{CodeLineNo}25}\quad
\codeclose\\
{\color{CodeLineNo}26}\quad
\textcolor{CodeComment}{\# ...}
};

\begin{pgfonlayer}{background}
\node[
    draw=black!70,
    rounded corners=1.5pt,
    fill=TerminalBg,
    minimum width=18mm,
    minimum height=15mm,
    anchor=north west,
    inner sep=0pt
] (shell) at ([yshift=-25mm, xshift=3.5mm]variablesfile.north west) {};

\node[
    fill=TerminalHeader,
    rounded corners=1.5pt,
    minimum width=18mm,
    minimum height=3mm,
    anchor=north west,
    inner sep=0pt
] (shellheader) at (shell.north west) {};

\fill[MacRed]    ([xshift=1.5mm,yshift=-1.5mm]shell.north west) circle (0.45mm);
\fill[MacYellow] ([xshift=3.0mm,yshift=-1.5mm]shell.north west) circle (0.45mm);
\fill[MacGreen]  ([xshift=4.5mm,yshift=-1.5mm]shell.north west) circle (0.45mm);

\node[
    anchor=west,
    text=white,
    font=\bfseries\tiny
] at ([xshift=6.2mm,yshift=-1.5mm]shell.north west) {\faTerminal\ shell};

\node[
    anchor=north west,
    align=left,
    font=\ttfamily\fontsize{4pt}{5pt}\selectfont,
    text=TerminalText,
    text width=20mm
] at ([xshift=-0.1mm,yshift=-4.2mm]shell.north west) {%
\textcolor{TerminalPrompt}{\$} terraform apply\\[-0.2mm]
Changes to Outputs:\\[-0.2mm]
shared\_secrets = \codeopen\\[-0.2mm]
\quad remote-0 = "mySecret"\\[-0.2mm]
\quad remote-1 = "rand123"\\[-0.2mm]
\codeclose
};
\end{pgfonlayer}

\node[devil, mirrored, minimum size=3mm] (attacker) at ([xshift=-4mm, yshift=12mm]shell.east) {};

\draw[leakflow]
    ([xshift=3mm,yshift=3mm]variablesfile.west)
    to[bend left=8]
    coordinate[pos=0.40] (s1)
    ([xshift=18mm,yshift=-5mm]outputfile.west);

\node[stepnode, above=0.4mm of s1] {1};

\draw[leakflow]
    ([xshift=-5mm,yshift=-6.5mm]mainfile.north)
    to[bend right=8]
    coordinate[pos=0.50] (s2)
    ([xshift=26mm,yshift=-6.5mm]outputfile.west);

\node[stepnode, left=1.5mm of s2] {1};

\draw[leakflow]
    ([xshift=-3mm,yshift=-6mm]outputfile.east)
    to[bend left=10]
    coordinate[pos=0.40] (s3)
    ([xshift=-5mm,yshift=0mm]shell.north);

\node[stepnode, right=0.4mm of s3] {2};

\draw[leakflow]
    ([xshift=0.3mm,yshift=0mm]shell.north)
    to[bend left=10]
    coordinate[pos=0.70] (s4)
    ([xshift=-0.1mm,yshift=0mm]attacker.west);

\node[stepnode, left=0.5mm of s4] {3};

\end{tikzpicture}%
}
\caption{Unprotected outputs (RQ1-04), \autoref{tab:rq1c-reports}.}
\label{fig:sensitive-output-leak}
\end{figure}
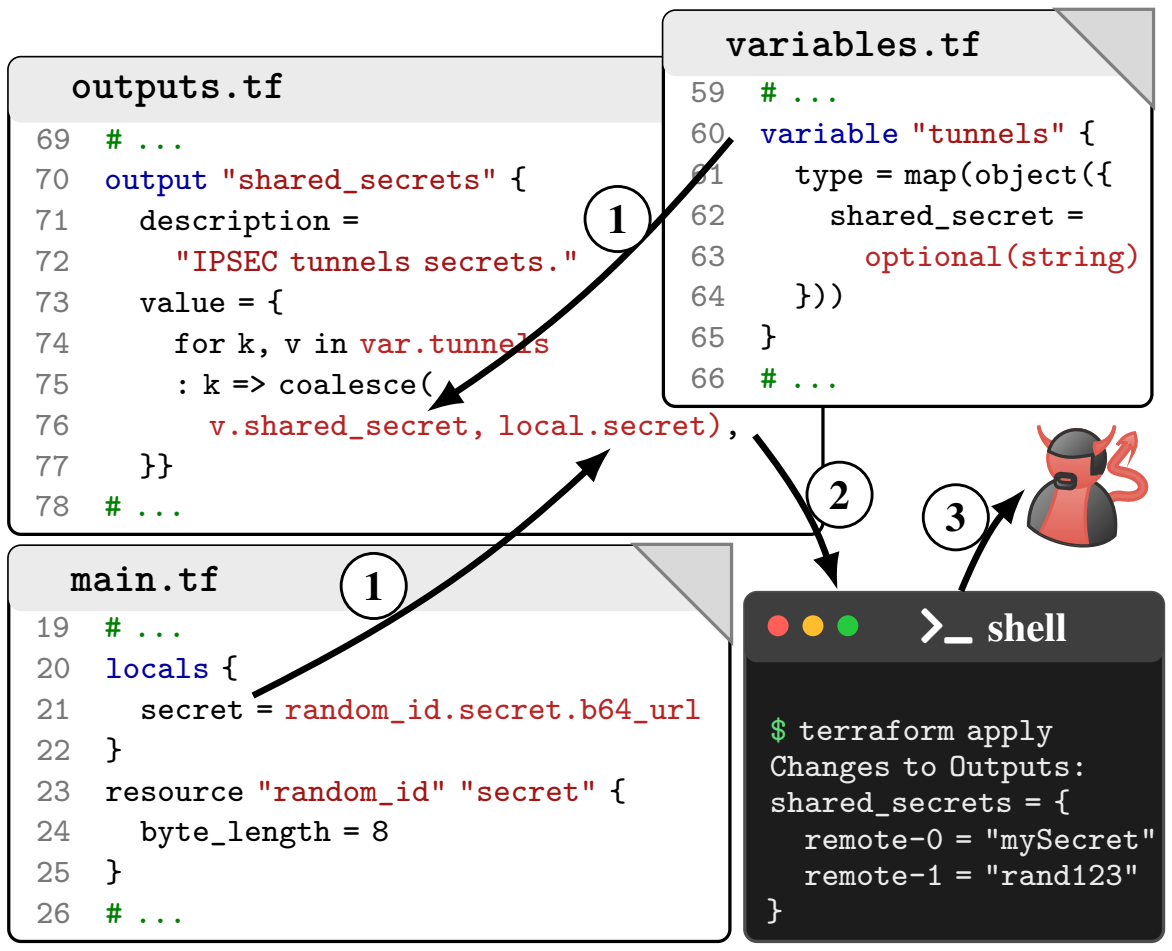

%% file: tikz/google_case_study_ephemeral.tex
\providecommand{\codeopen}{\char`\{}
\providecommand{\codeclose}{\char`\}}
\begin{figure}[t]
\centering
\resizebox{0.98\columnwidth}{!}{%
\begin{tikzpicture}[
    font=\scriptsize,
    attack/.style={-{Latex[length=1.6mm]}, thick},
    safe/.style={-{Latex[length=1.6mm]}, thick, SafeGreen},
    stepnode/.style={
        shape=circle,
        draw=black,
        fill=white,
        minimum width=2.9mm,
        minimum height=2.9mm,
        inner sep=0pt,
        font=\bfseries\tiny
    }
]
\node[
    draw,
    rounded corners=1.5pt,
    minimum width=58mm,
    minimum height=26.7mm,
    anchor=north west,
    fill=white,
    inner sep=0pt
] (providerOld) at (0,2) {};
\node[
    fill=black!8,
    minimum width=58mm,
    minimum height=3mm,
    anchor=north west,
    inner sep=0pt,
    rounded corners=1.5pt
] at (providerOld.north west) {};
\path[draw=black!50, fill=black!15]
    ([xshift=-4.2mm]providerOld.north east) --
    (providerOld.north east) --
    ([yshift=-4.2mm]providerOld.north east) --
    cycle;
\node[anchor=west, font=\bfseries\tiny ] at ([xshift=1.4mm, yshift=-1.5mm]providerOld.north west) {\texttt{secops-providers.tf}};
\node[
    anchor=north west,
    align=left,
    font=\ttfamily\fontsize{5pt}{6pt}\selectfont,
    text width=56mm
] at ([xshift=0mm,yshift=-2mm]providerOld.north west) {%
{\color{CodeLineNo}01}\quad
\textcolor{CodeKeyword}{data} \textcolor{CodeString}{"google\_client\_config"} \textcolor{CodeString}{"default"} \codeopen\\
{\color{CodeLineNo}02}\quad
\quad count = var.project == null ? 0 : 1\\
{\color{CodeLineNo}03}\quad
\codeclose\\
{\color{CodeLineNo}04}\quad
\textcolor{CodeKeyword}{provider} \textcolor{CodeString}{"restful"} \codeopen\\
{\color{CodeLineNo}05}\quad
\quad base\_url = \textcolor{CodeString}{"https://...googleapis.com/v1alpha/"}\\
{\color{CodeLineNo}06}\quad
\quad security = \codeopen\\
{\color{CodeLineNo}07}\quad\quad
http = \codeopen\\
{\color{CodeLineNo}08}\quad\quad\quad
token = \codeopen\\
{\color{CodeLineNo}09}\quad\quad\quad\quad
token = try(\\
{\color{CodeLineNo}10}\quad
\textcolor{AttackRed}{data.google\_client\_config.default[0].access\_token},\textcolor{CodeString}{""})\\
{\color{CodeLineNo}11}\quad\quad\quad\quad
\codeclose\codeclose\codeclose\codeclose\\
};
\node[
    draw,
    rounded corners=1.5pt,
    minimum width=24mm,
    minimum height=15.5mm,
    anchor=north west,
    fill=white,
    inner sep=0pt
] (variablesfile) at (42mm,25mm) {};
\node[
    fill=black!8,
    minimum width=24mm,
    minimum height=3mm,
    anchor=north west,
    inner sep=0pt,
    rounded corners=1.5pt
] at (variablesfile.north west) {};
\path[draw=black!50, fill=black!15]
    ([xshift=-4.2mm]variablesfile.north east) --
    (variablesfile.north east) --
    ([yshift=-4.2mm]variablesfile.north east) --
    cycle;
\node[
    anchor=west,
    font=\bfseries\tiny
] at ([xshift=1.4mm,yshift=-1.5mm]variablesfile.north west)
    {\texttt{variables.tf}};
\node[
    anchor=north west,
    align=left,
    font=\ttfamily\fontsize{5pt}{6pt}\selectfont,
    text width=24mm
] at ([xshift=0mm,yshift=-2mm]variablesfile.north west) {%
{\color{CodeLineNo}17}\quad
\textcolor{CodeComment}{\# ...}\\
{\color{CodeLineNo}18}\quad
\textcolor{CodeKeyword}{variable} \textcolor{CodeString}{"project"} \codeopen\\
{\color{CodeLineNo}19}\quad
\quad type = \textcolor{CodeType}{string}\\
{\color{CodeLineNo}20}\quad
\quad default = \textcolor{CodeKeyword}{null}\\
{\color{CodeLineNo}21}\quad
\codeclose\\
{\color{CodeLineNo}22}\quad
\textcolor{CodeComment}{\# ...}
};
\node[
    draw,
    rounded corners=1.5pt,
    fill=StateYellow,
    minimum width=40mm,
    minimum height=13.2mm,
    anchor=north west,
    inner sep=0pt
] (statefile) at (0.2,-0.8) {};
\node[
    fill=orange!20,
    minimum width=40mm,
    minimum height=3mm,
    anchor=north west,
    inner sep=0pt,
    rounded corners=1.5pt
] at (statefile.north west) {};
\path[draw=black!50, fill=black!15]
    ([xshift=-4.2mm]statefile.north east) --
    (statefile.north east) --
    ([yshift=-4.2mm]statefile.north east) --
    cycle;
\node[
    anchor=west,
    font=\bfseries\tiny
] at ([xshift=0.6mm, yshift=-1.3mm]statefile.north west)
    {\texttt{terraform.tfstate}};
\node[
    anchor=north west,
    align=left,
    font=\ttfamily\fontsize{5pt}{6pt}\selectfont,
    text width=37mm
] at ([xshift=0mm,yshift=-2mm]statefile.north west) {%
{\color{CodeLineNo}84}\quad
\textcolor{CodeComment}{// ...}\\
{\color{CodeLineNo}85}\quad \codeopen\\
{\color{CodeLineNo}86}\quad\textcolor{CodeString}{"access\_token"}:\textcolor{AttackRed}{"ya29.c.ElrB..."}\\
{\color{CodeLineNo}87}\quad \codeclose\\
{\color{CodeLineNo}88}\quad
\textcolor{CodeComment}{// ...}
};
\node[devil, mirrored, minimum size=4.8mm] (attacker) at (5.5,-1.2) {};
\draw[attack]
    ([xshift=3mm, yshift=-4.5mm]variablesfile.north)
    to[bend right=18]
    coordinate[pos=0.55] (s1)
    ++(-40mm, -5.5mm);
\node[stepnode,above=0.3mm of s1] {1};
\draw[attack]
    ([xshift=9mm, yshift=-5.5mm]providerOld.north)
    to[bend left=12]
    coordinate[pos=0.7] (s2)
    ++(3mm, -16mm);
\node[stepnode,left=0.7mm of s2] {2};
\draw[attack]
    ([xshift=-19mm, yshift=5.5mm]providerOld.south)
    to[bend right=45]
    coordinate[pos=0.7] (s3)
    ++(-3mm, -14mm);
\node[stepnode,left=0.7mm of s3] {3};
\draw[attack]
    ([xshift=-5mm,yshift=-1mm]statefile.east)
    to[bend left=12]
    coordinate[pos=0.65] (s4)
    (attacker.west);
\node[stepnode,above=0.3mm of s4] {4};
\end{tikzpicture}%
}
\caption{Ephemeral state boundaries (RQ1-06, \autoref{tab:rq1c-reports}).}
\label{fig:ephemeral-google-client-config}
\end{figure}
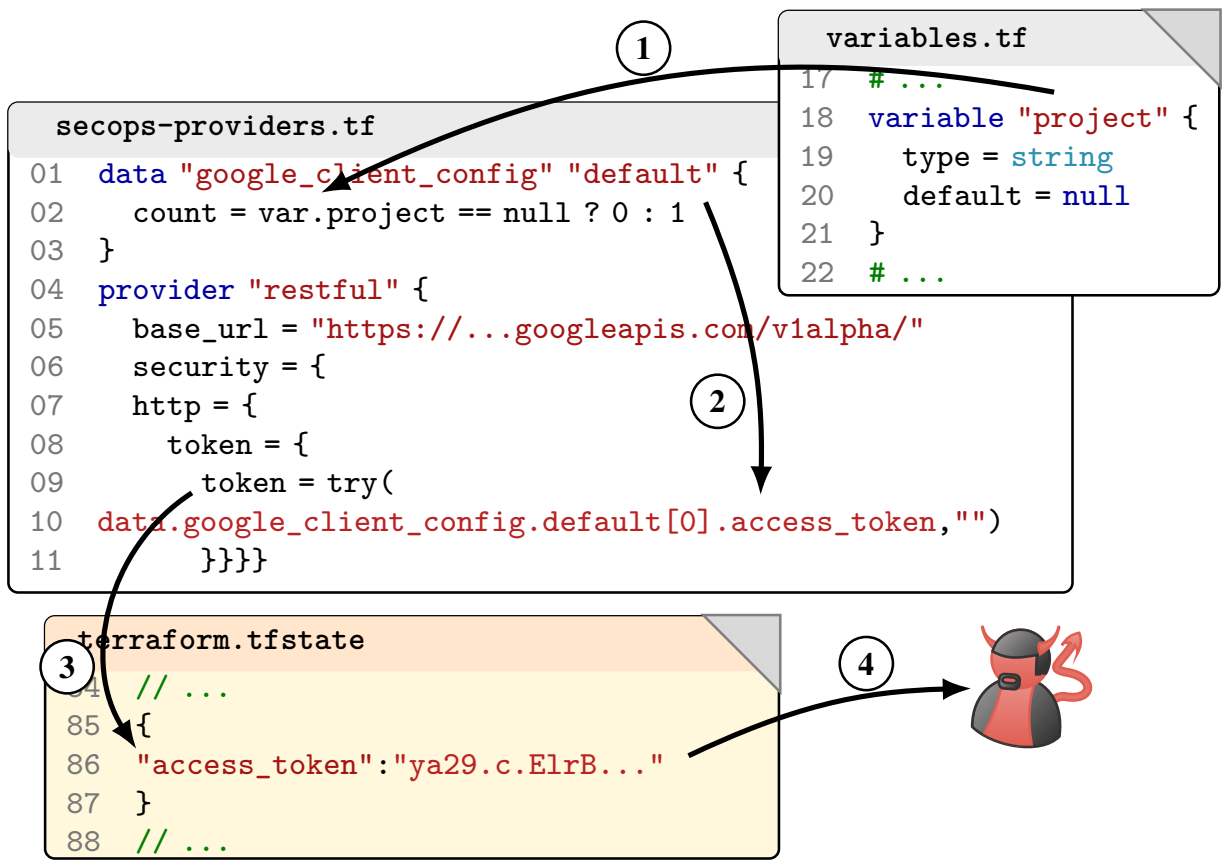

%% file: sections/evaluation.tex
\section{Evaluation} \label{sec:evaluation}
We evaluate \ToolName along three dimensions: ability to identify real-world \rev{vulnerable flows}, prevalence of security-relevant source-sink paths, and adoption of Terraform-native defenses. We address the following research questions (RQs):
\begin{itemize}[leftmargin=*]
        \item \textbf{RQ1: \ToolName Validity and \rev{Vulnerable Flows} Detection.} %
       \textit{How accurately does \ToolName identify  Terraform source--sink flows, and \rev{can these vulnerable flows be exploited}?}  We validate graph and reachability, manually assess reported paths in  real-world repositories, and \rev{report confirmed findings upstream}.
    
   \item \textbf{RQ2: Reachability of Source--Sink Paths.} \textit{How often do potentially attacker-controlled sources reach security-sensitive sinks in real-world Terraform configurations?} We measure reachable paths and affected repositories for each supported threat subclass.

   \item \textbf{RQ3: Defense Adoption.} \textit{How widely are Terraform-native defenses adopted in real-world configurations?}
    We measure observable HCL mechanisms that mitigate the threats in \autoref{sec:attacks}.
\end{itemize}

\tightpar{Dataset}
For the real-world analyses, we use TerraDS~\cite{buhler2025terrads}, which we extend from August 2024 to January 2026 using its replication package. The resulting dataset contains \totalModules Terraform configurations comprising \totalConfigs  files from \totalRepos public GitHub repositories. \rev{We use 75 selected repositories for RQ1 (\autoref{sub:rq1b-path-precision}) and the full dataset for RQ2-RQ3.}

\subsection{RQ1: Validity and Vulnerability Detection } \label{sec:rq1}
We first validate \ToolName's graph construction and reachability against configurations with known expected results. 
Then, we manually assess reported paths in real-world repositories to determine whether they represent \rev{vulnerable flows} under the threat model of \autoref{sec:attacks}. 
Finally, we report \rev{selected findings} to upstream maintainers to obtain independent evidence of their practical impact.

\subsubsection{Correctness Validation of \ToolName}

To our knowledge, \ToolName is the first Terraform analyzer to support configurable, inter-module source-sink reachability.
\autoref{subsec:related-approaches} compares its capabilities with existing Terraform analyzers which target complementary goals such as local misconfigurations and functional correctness. 
In absence of a ground truth dataset, we create one and validate \ToolName using 106 tests with explicit expected results covering Terraform constructs and expressions, inter-module propagation, reachability, supported threat subclasses, and negative flows. 
All tests pass, confirming \ToolName's intended propagation and reachability semantics. 
Appendix~\ref{appx:rq1-test-suite} details the test suite.

\subsubsection{Path Precision and Vulnerability Validation}\label{sub:rq1b-path-precision}
Correctness tests establish that \ToolName implements its intended abstraction, but not whether reported paths correspond to real \rev{vulnerable flows}. 
We manually validate every path in real-world repositories from six GitHub organizations—two for each major cloud provider: AWS, Google Cloud, and Microsoft—in the TerraDS dataset.
We excluded archived repositories and forks, retaining those with (1) at least one \texttt{.tf} file, (2) a push on or after 2025-12-01, and (3) at least 200 stars or HCL comprising at least 5\% of detected source code.
Within each organization, we ranked the remaining repositories by these criteria and selected up to the top 20. We then ran \ToolName on the 75 selected repositories and manually inspected the reported source--sink paths for practical findings.

\rev{For each path, we verify that the Terraform flow exists and that a potentially attacker-controlled source reaches a security-sensitive sink of the corresponding subclass in \autoref{sec:attacks} without an intervening defense. We call such a path a \emph{vulnerable flow}. A vulnerable flow is not necessarily exploitable: \emph{exploitation} additionally requires that a subject with fewer privileges than the runner controls the source, which depends on attacker capabilities, deployment context, and runtime conditions that cannot be inferred from Terraform configurations alone as discussed in~\autoref{sec:attacks}.}

\tightpar{Path precision}
We manually trace every reported path, including flows across root and child modules, and classify it as \rev{a true positive (TP) if it is a vulnerable flow of a flow-dependent subclass (C2.1--C2.3, C3.1--C3.3, C4.1).} One author spent approximately 20 hours (7.4 minutes per path)  inspecting all 162 reported paths across 49 repositories. We confirm 144 and identify 18 false positives (FP), yielding 88.9\% precision. False positives primarily arise from opaque provider semantics and infeasible paths retained by unevaluated meta-arguments such as \lstinline|count = 0| or an empty \lstinline|for_each|. \autoref{tab:rq1b-manual-validation} summarizes the results and  gives the distribution by provider and threat class.
\rev{For each row, it reports the number of repositories with at least one reported path by \ToolName (49 repositories) and the number and kinds of distinct sinks these paths reach, as well as the number of repositories with at least one true positive (47 repositories) after manual validation. Sink kinds follow the node kinds in \autoref{tab:node-kinds}.
Since a repository can contain flows of several classes, subtotals and totals count each repository once. A sink can be reached by multiple paths. Overall, 47 of the 49 repositories with reported paths contain at least one true positive and in the other two, all paths are false positives.}

\rev{
\tightpar{Sink severity} The sink determines a flow's potential impact and thus indicates its severity: 18 of the 144 vulnerable flows reach \lstinline|local-exec| and enable command execution with the runner's privileges; 56 reach provider configurations and control where Terraform operates, \eg the target account, region, or endpoint; 44 control resource attributes; 13 expose values through outputs; and 13 reach other sinks.
}

\begin{table*}[t]
	\centering
	\footnotesize
	\caption{Manual validation of 162 \ToolName paths.}
	\label{tab:rq1b-manual-validation}
	\setlength{\tabcolsep}{2.5pt}
	\renewcommand{\arraystretch}{0.92}
	\begin{tabular}{@{}lcrrrlrrrr@{}}
		\toprule
		\multicolumn{10}{@{}l}{\textbf{Repositories:} 75 inspected, 49 with paths, 26 without} \\
		\midrule
		& & \multicolumn{4}{c}{\rev{\textbf{Reported paths by \ToolName}}} & \multicolumn{3}{c}{\rev{\textbf{Manual validation}}} & \\
		\cmidrule(lr){3-6}\cmidrule(lr){7-9}
		\textbf{Provider} &
		\textbf{Class} &
		\textbf{Paths} &
		\rev{\textbf{Repos}} &
		\rev{\textbf{Sinks}} &
		\rev{\textbf{Sink kinds}} &
		\textbf{FP} &
		\textbf{TP} &
		\rev{\textbf{Repos}} &
		\textbf{Precision} \\
		\midrule
		\multirow{4}{*}{Amazon AWS}
		& 2 & 25 & \rev{9} & \rev{24} & \rev{attribute (18), provider\_config (6)} & 0 & 25 & \rev{9} & 100.0\% \\
		& 3 & 3  & \rev{2} & \rev{3}  & \rev{data (2), attribute (1)} & 2 & 1  & \rev{1} & 33.3\%  \\
		& 4 & 6  & \rev{3} & \rev{5}  & \rev{output (5)} & 2 & 4  & \rev{3} & 66.7\%  \\
		\cmidrule(lr){2-10}
		& \multicolumn{1}{l}{\textbf{Subtotal}}
		& \textbf{34} & \rev{\textbf{14}} & \rev{\textbf{32}} & \rev{attribute (19), provider\_config (6), output (5), data (2)} & \textbf{4} & \textbf{30} & \rev{\textbf{13}} & \textbf{88.2\%} \\
		\midrule
		\multirow{4}{*}{Google Cloud}
		& 2 & 46 & \rev{11} & \rev{34} & \rev{provider\_config (30), attribute (4)} & 5 & 41 & \rev{11} & 89.1\% \\
		& 3 & 11 & \rev{2}  & \rev{9}  & \rev{local\_exec (9)} & 2 & 9  & \rev{2}  & 81.8\% \\
		& 4 & 0  & \rev{0}  & \rev{0}  & \rev{--} & 0 & 0  & \rev{0}  & n/a    \\
		\cmidrule(lr){2-10}
		& \multicolumn{1}{l}{\textbf{Subtotal}}
		& \textbf{57} & \rev{\textbf{11}} & \rev{\textbf{43}} & \rev{provider\_config (30), local\_exec (9), attribute (4)} & \textbf{7} & \textbf{50} & \rev{\textbf{11}} & \textbf{87.7\%} \\
		\midrule
		\multirow{4}{*}{Microsoft Azure}
		& 2 & 40 & \rev{17} & \rev{34} & \rev{provider\_config (22), attribute (12)} & 1 & 39 & \rev{17} & 97.5\%  \\
		& 3 & 10 & \rev{4}  & \rev{9}  & \rev{local\_exec (9)} & 0 & 10 & \rev{4}  & 100.0\% \\
		& 4 & 21 & \rev{8}  & \rev{21} & \rev{output (21)} & 6 & 15 & \rev{7}  & 71.4\%  \\
		\cmidrule(lr){2-10}
		& \multicolumn{1}{l}{\textbf{Subtotal}}
		& \textbf{71} & \rev{\textbf{24}} & \rev{\textbf{64}} & \rev{provider\_config (22), output (21), attribute (12), local\_exec (9)} & \textbf{7} & \textbf{64} & \rev{\textbf{23}} & \textbf{90.1\%} \\
		\midrule
		\multicolumn{2}{@{}l}{\textbf{All providers}} &
		\textbf{162} & \rev{\textbf{49}} & \rev{\textbf{139}} & \rev{provider\_config (58), attribute (35), output (26), local\_exec (18), data (2)} &
		\textbf{18} &
		\textbf{144} & \rev{\textbf{47}} &
		\textbf{88.9\%} \\
		\bottomrule
	\end{tabular}
\end{table*}

\tightpar{\rev{Upstream Validation}}
\rev{We complement the manual validation above with upstream reporting of findings from both \ToolName and complementary analyses. Of the 11 reports submitted at the time of writing, five originate from \ToolName, two from pattern-based searches, and four from KICS  custom policies for dataflow-independent threats of  Class 5, as reported in \autoref{tab:rq1c-reports}.  KICS is a static analysis tool to evaluate Open Policy Agent (OPA) rules against Terraform configurations~\cite{KICS2025,openpolicyagent}.  These reports do not map one-to-one to flows or repositories. A report may cover multiple vulnerable flows or multiple repositories, and a repository may appear in more than one report. Our 11 upstream reports cover 14 unique repositories.}
\rev{Beyond manual flow validation, preparing upstream reports requires investigating how an attacker could control the source in a realistic deployment context, assessing the required attacker capabilities, and demonstrating the security impact at the sink. For the HackerOne reports, this involved developing proof-of-concept exploits through actual cloud deployments or adapting the IaC programs for local reproduction without altering the vulnerable flows. Preparing reproducible instructions and addressing follow-up requests from security teams requires considerable effort.}
The remaining validated findings are being prepared for upstream reporting. \autoref{tab:rq1c-reports}  summarizes the submitted cases. \rev{Maintainers confirmed every report}, providing independent evidence that  \ToolName identifies \rev{vulnerable flows} in real projects.

\begin{table}[t]
	\centering
	\scriptsize
	\caption{\rev{Upstream vulnerability reports and their status.}}
	\label{tab:rq1c-reports}
	\setlength{\tabcolsep}{2pt}
	\renewcommand{\arraystretch}{1.0}
	\resizebox{\columnwidth}{!}{%
	\begin{tabular}{@{}l c l l l l l l@{}}
		\toprule
		\textbf{Report} & \textbf{Cl.} & \textbf{Def.} & \rev{\textbf{Det.}} & \textbf{Org.} & \textbf{Repository} & \textbf{Type} & \textbf{Status} \\
		\midrule
		RQ1-01 & 2 & D005 & \rev{\ToolName} & Microsoft & azuresandbox & \href{https://github.com/Azure-Samples/azuresandbox/issues/346}{Issue} & fixed \\
		RQ1-02 & 3 & D006 & \rev{\ToolName} & Amazon & genai-idp-terraform & \href{https://github.com/awslabs/genai-idp-terraform/issues/84}{Issue} & fixed \\
		RQ1-03 & 3 & D008 & \rev{\ToolName} & Amazon & minimum-viable-dataspace-on-aws & \href{https://github.com/awslabs/minimum-viable-dataspace-on-aws/issues/9}{Issue} & fixed \\
		RQ1-04 & 4 & D009 & \rev{PS} & Google & cloud-foundation-fabric & \href{https://github.com/GoogleCloudPlatform/cloud-foundation-fabric/pull/3864}{PR} & merged \\
		RQ1-05 & 4 & D010 & \rev{PS} & Google & cloud-foundation-fabric & \href{https://github.com/GoogleCloudPlatform/cloud-foundation-fabric/pull/3923}{PR} & merged \\
		RQ1-06 & 5 & D011 & \rev{KICS} & Google & cloud-foundation-fabric & \href{https://github.com/GoogleCloudPlatform/cloud-foundation-fabric/pull/3832}{PR} & merged \\
		RQ1-07 & 5 & D011 & \rev{KICS} & Amazon & data-on-eks & \href{https://github.com/awslabs/data-on-eks/pull/1066}{PR} & ack. \\
		RQ1-08 & 5 & D011 & \rev{KICS} & Microsoft & azuresandbox & \href{https://github.com/Azure-Samples/azuresandbox/issues/289}{Issue} & fixed \\
		RQ1-09 & 5 & D011 & \rev{KICS} & Microsoft & edge-ai & \href{https://github.com/microsoft/edge-ai/pull/481}{PR} & merged \\
		\midrule
		RQ1-10 & 3 & D006 & \rev{\ToolName} & Amazon & security-hardened-amis-for-eks & H1 & fixed \\
		\midrule
		\multirow{8}{*}{RQ1-11} & \multirow{8}{*}{3} & \multirow{8}{*}{D006} & \multirow{8}{*}{\rev{\ToolName}} & \multirow{8}{*}{Amazon} & \rev{agentcore-samples} & \multirow{8}{*}{H1} & \rev{fixed} \\
		       &   &      &   &     & \rev{genai-idp-terraform} & & \rev{fixed} \\
		       &   &      &   &     & \rev{awsome-distributed-ai} & & \rev{partial} \\
		       &   &      &   &     & \rev{llm-evaluation-system} & & \rev{fixed} \\
		       &   &      &   &     & \rev{rtb-fabric-terraform-module} & & \rev{fixed} \\
		       &   &      &   &     & \rev{threat-designer} & & \rev{fixed} \\
		       &   &      &   &     & \rev{amazon-cloudwatch-agent-test} & & \rev{fixed} \\
		       &   &      &   &     & \rev{terraform-adobe-magento} & & \rev{fixed} \\
		\bottomrule
	\end{tabular}%
	}
	\par\vspace{2pt}
	\begin{minipage}{0.98\columnwidth}
		\scriptsize
		\rev{Cl.: threat class; Def.: defense mechanism; Org.: associated company;
		Det.: detection method (\ToolName path, KICS query, or PS: pattern search); PR: pull request; H1: HackerOne; ack.: acknowledged;
		partial: partially remediated.
		We have requested public disclosure of both HackerOne reports.}
	\end{minipage}
\end{table}

Generally, the reports were appreciated by the maintainers and led to actionable discussions.
RQ1-07 was acknowledged but remains pending because the patch requires a newer Terraform version; it can be merged once the repository updates Terraform.
\rev{RQ1-11 is a single HackerOne report covering 22 vulnerable flows from input variables to execution sinks across eight repositories. Maintainers have fixed 20 of these flows.}
This indicates that defense mechanisms are practically deployable: they can be introduced as concrete patches or actionable issue reports in real Terraform repositories.  In addition to \autoref{fig:bug-injection},  \autoref{sec:attacks}  presented three case studies from \autoref{tab:rq1c-reports} to illustrate the identified threat classes.

\begin{tcolorbox}[boxrule=0pt,frame hidden,sharp corners,enhanced,borderline north={1pt}{0pt}{black},borderline south={1pt}{0pt}{black},boxsep=2pt,left=2pt,right=2pt,top=2.5pt,bottom=2pt]
    \textbf{RQ1.}
\rev{ \ToolName identifies 162 candidate paths in 49 of 75 selected repositories. Manual validation confirms 144 vulnerable flows across 47 repositories (88.9\% precision). Separately, maintainers confirmed all 11 upstream reports.}
\end{tcolorbox}

\subsection{RQ2: Reachability of Source--Sink Paths} \label{sec:rq2}
RQ1 shows that \ToolName identifies  real-world \rev{vulnerable flows} with high precision. %
We now apply the same source--sink specifications  to the  TerraDS dataset (82.7k repositories)  to measure how frequently these security flows occur. We analyze the flow-dependent subclasses C2.1--C2.3, C3.1--C3.3, and C4.1.  C1 and C5 are excluded because they model structural supply-chain and state/backend threats,  while C4.2 concerns plan-artifact compromise rather than HCL flow  propagation.

For each subclass,  \ToolName performs forward traversal from every matching source and enumerates paths to matching sinks. Paths with identical endpoints but different intermediate nodes are counted separately. \autoref{tab:dangerous-pairs}  reports, for each subclass, the number of affected repositories and reachable paths, together with the  source and sink distributions. Because  \ToolName  statically over-approximates data-flow  propagation, these results represent candidate security flows rather than confirmed \rev{vulnerable flows}.

\ToolName  identifies 553.5k candidate paths across 47.5k repository--subclass pairs, averaging 11.7 paths per pair. Based on the RQ1 manual-validation effort of 7.4 minutes per path, validating \rev{all candidate paths of a single repository--subclass pair}  would require approximately 86.6 minutes on average per repository. Thus, while manually validating all paths at ecosystem scale is impractical, individual reports remain feasible to inspect.

As shown in \autoref{tab:dangerous-pairs}, Class~2 accounts for the largest share of candidate paths. C2.1 contains 209.1k input-to-configuration paths across 12.8k repositories, while C2.2 contains 100.3k paths affecting execution-domain configuration across 20.5k repositories. External-data poisoning (C2.3) contributes another 36.3k paths across 2.4k repositories, showing that security-relevant inputs arise not only from variables but also from external data sources.

Class~3 exposes more direct attack surfaces. C3.1 occurs in 4.4k repositories and contains 34.5k candidate paths, of which 26.2k reach  \lstinline|local_exec|  and 8.4k reach \lstinline|remote_exec|. C3.2 and C3.3 occur less frequently, with 667 and 6.7k candidate paths, respectively. Finally, C4.1 contains 165.9k paths to outputs across 6.7k repositories, including 142.3k originating from variables. These paths identify potential disclosure surfaces, hence security impact depends on the sensitivity of the propagated data and the protections applied to the output.

\begin{table}[t]
  \centering
  \scriptsize
  \setlength{\tabcolsep}{3pt}
  \renewcommand{\arraystretch}{1}
  \newcolumntype{L}{>{\raggedright\arraybackslash}X}
  \caption{Candidate vulnerable source--sink paths in TerraDS.}
  \label{tab:dangerous-pairs}
  \begin{tabularx}{\columnwidth}{@{}c r r l L@{}}
    \toprule
    \textbf{Sub.} & \textbf{Repos} & \textbf{Paths} & & \textbf{Observed flows (path counts)}\\
    \midrule
    \multirow{2}{*}{C2.1} & \multirow{2}{*}{12.8k} & \multirow{2}{*}{209.1k}
      & \textit{Src} & \src{variable} (208.5k), \src{file\_input} (662)\\
      & & & \textit{Snk} & \snk{attribute} (209.1k)\\
    \cmidrule(l){1-5}
    \multirow{2}{*}{C2.2} & \multirow{2}{*}{20.5k} & \multirow{2}{*}{100.3k}
      & \textit{Src} & \src{variable} (96.2k), \src{file\_input} (4.0k), \src{data} (172)\\
      & & & \textit{Snk} & \snk{provider\_config} (99.5k), \snk{backend\_config} (827)\\
    \cmidrule(l){1-5}
    \multirow{2}{*}{C2.3} & \multirow{2}{*}{2.4k} & \multirow{2}{*}{36.3k}
      & \textit{Src} & \src{data} (36.3k)\\
      & & & \textit{Snk} & \snk{attribute} (36.3k)\\
    \midrule
    \multirow{2}{*}{C3.1} & \multirow{2}{*}{4.4k} & \multirow{2}{*}{34.5k}
      & \textit{Src} & \src{variable} (32.1k), \src{data} (2.4k)\\
      & & & \textit{Snk} & \snk{local\_exec} (26.2k), \snk{remote\_exec} (8.4k)\\
    \cmidrule(l){1-5}
    \multirow{2}{*}{C3.2} & \multirow{2}{*}{68} & \multirow{2}{*}{667}
      & \textit{Src} & \src{data} (667)\\
      & & & \textit{Snk} & \snk{resource} (83), \snk{null\_resource\_triggers} (3),
        \snk{custom\_data} (2), \snk{data} (579)\\
    \cmidrule(l){1-5}
    \multirow{2}{*}{C3.3} & \multirow{2}{*}{583} & \multirow{2}{*}{6.7k}
      & \textit{Src} & \src{file\_input} (2.8k), \src{data} (3.8k)\\
      & & & \textit{Snk} & \snk{attribute} (6.6k), \snk{module\_input} (86)\\
    \midrule
    \multirow{2}{*}{C4.1} & \multirow{2}{*}{6.7k} & \multirow{2}{*}{165.9k}
      & \textit{Src} & \src{variable} (142.3k), \src{data} (17.2k), \src{resource} (6.5k)\\
      & & & \textit{Snk} & \snk{output} (165.9k)\\
    \bottomrule
  \end{tabularx}
\end{table}

\begin{tcolorbox}[boxrule=0pt,frame hidden,sharp corners,enhanced,borderline north={1pt}{0pt}{black},borderline south={1pt}{0pt}{black},boxsep=2pt,left=2pt,right=2pt,top=2.5pt,bottom=2pt]
    \textbf{RQ2.} In the 82.7k repositories, external-data-to-attribute, data-plane-to-execution, and output-disclosure flows appear across thousands of projects.
\end{tcolorbox}

\begin{table*}[t]
    \centering
    \footnotesize
    \caption{Adoption of detected Terraform defenses in TerraDS.}
    \label{tab:defense-policies}
    \setlength{\tabcolsep}{5pt}
    \renewcommand{\arraystretch}{0.9}
    \begin{tabular}{@{}clllrr@{}}
        \toprule
        \textbf{Class} & \textbf{ID} & \textbf{Defense} & \rev{\textbf{Matched HCL construct}}
        & \textbf{Files} & \textbf{Matches} \\
        \midrule
        1 & D001 & Provider pinning & \rev{Exact version constraint in \lstinline|required_providers|} & 12{,}777 (0.84\%) & 17{,}365 \\
        1 & D002 & Module pinning & \rev{\lstinline|version| in an external registry-module call} & 10{,}033 (0.66\%) & 16{,}917 \\
        1 & D003 & Local-path modules & \rev{Module \lstinline|source| using a local filesystem path} & 7{,}959 (0.52\%) & 17{,}233 \\
        \midrule
        2 & D004 & Typed inputs & \rev{Variable with an explicit \lstinline|type| constraint} & 2{,}042 (0.13\%) & 17{,}398 \\
        2 & D005 & Input validation & \rev{\lstinline|validation| block inside a variable} & 5{,}248 (0.35\%) & 16{,}635 \\
        \midrule
        3 & D006 & Runtime checks & \rev{Terraform \lstinline|check| block} & 451 (0.03\%) & 845 \\
        3 & D007 & Destruction guards & \rev{\lstinline|prevent_destroy| inside \lstinline|lifecycle|} & 3{,}321 (0.22\%) & 4{,}770 \\
        3 & D008 & Preconditions & \rev{\lstinline|precondition| inside \lstinline|lifecycle|} & 2{,}487 (0.16\%) & 3{,}963 \\
        \midrule
        4 & D009 & Protected outputs & \rev{Output marked \lstinline|sensitive| or \lstinline|ephemeral|} & 9{,}292 (0.61\%) & 17{,}016 \\
        4 & D010 & Protected variables & \rev{Variable marked \lstinline|sensitive| or \lstinline|ephemeral|} & 8{,}870 (0.58\%) & 17{,}609 \\
        \midrule
        5 & D011 & Ephemeral state boundaries & \rev{\lstinline|ephemeral| blocks or write-only resource arguments} & 192 (0.01\%) & 316 \\
        5 & D012 & Encrypted remote backends & \rev{Remote backend with an encryption-related setting} & 9{,}866 (0.65\%) & 9{,}866 \\
        \midrule
        \multicolumn{4}{@{}l}{\textbf{Overall}}
          & \textbf{69{,}061 (4.55\%)}
          & \textbf{139{,}933} \\
        \bottomrule
    \end{tabular}
\end{table*}

\subsection{RQ3: Adoption of Defense Mechanisms}
\label{sec:rq3}

While RQ2 quantifies candidate security flows across TerraDS, we next examine how frequently Terraform-native mechanisms that mitigate the corresponding threats are used in practice. 
We identify 12 HCL-expressible defense mechanisms spanning the five threat classes in \autoref{sec:attacks}.  \autoref{tab:defense-policies} summarizes these mechanisms and their prevalence.  We validate the mechanisms against the PoCs developed for our threat classes, and apply several of them \rev{in the upstream reports of RQ1}.

\rev{To measure their prevalence, we implement 12 OPA policies and use KICS to scan all 1.5M Terraform files in TerraDS. Each policy matches a specific HCL construct associated with a defense mechanism, as listed in \autoref{tab:defense-policies}. These policies identify the presence of a mechanism, rather than establishing that they are sufficient to mitigate every instance of the corresponding threat. \autoref{tab:defense-policies}  therefore reports  \emph{Files}, the number of files containing at least one occurrence of them, and \emph{Matches}, the total number of detected occurrences.}

As shown in  \autoref{tab:defense-policies}, we detect 139{,}933 occurrences of the 12 mechanisms in 69{,}061  files, corresponding to 4.55\% of all Terraform files in TerraDS. Supply-chain defenses are the most frequently observed, with 51{,}515 occurrences across provider pinning, module pinning, and local-path modules. Input defenses account for 34{,}033 occurrences, while protected outputs and variables account for 34{,}625. Runtime defenses are considerably less frequent, with 9{,}578 occurrences across runtime checks, destruction guards, and preconditions.

The individual mechanisms also show substantial variation. Provider pinning is the most widely distributed mechanism, appearing in 12{,}777 files, while input validation appears in 5{,}248. Runtime checks occur in only 451 files. Most notably, ephemeral state boundaries are detected only 316 times in 192 files, whereas encryption-related remote-backend configuration appears in 9{,}866 files. The low prevalence of ephemeral mechanisms should be interpreted cautiously, because their availability depends on newer Terraform versions.

These results show that  HCL-level defense mechanisms are sparsely distributed across TerraDS, but the 4.55\% figure should not be interpreted as the fraction of configurations that are secure. It uses all Terraform files as the denominator, including files that contain no relevant variable, output, module, resource, or backend on which a particular mechanism could be applied. Moreover, the analysis detects the presence of defense-related syntax rather than its effectiveness. The results therefore characterize the prevalence of observable defenses, rather than the fraction of projects that are adequately protected.
Our interaction with the vendors revealed that most defenses have low code-change overhead, typically requiring a single attribute or short block (D001, D003, D002, D004, and D006--D010). However, D005, D011, and D012 may require greater effort because they involve module restructuring, project-specific validation logic, provider compatibility changes, or backend reconfiguration.

\begin{tcolorbox}[boxrule=0pt,frame hidden,sharp corners,enhanced,borderline north={1pt}{0pt}{black},borderline south={1pt}{0pt}{black},boxsep=2pt,left=2pt,right=2pt,top=2.5pt,bottom=2pt]
    \textbf{RQ3.}
    Terraform provides defense primitives for every threat class, but adoption is sparse:
    only 69{,}061 files (4.55\%) contain at least one detected native defense,
    showing that the ecosystem remains largely secure-by-opt-in.
\end{tcolorbox}

\subsection{\texorpdfstring{\rev{Threats to Validity}}{Threats to Validity}}\label{sec:validity}
\rev{
Our threat classes are derived manually and may be incomplete.
We mitigate this by systematically enumerating the components of Terraform's execution model and checking that publicly documented Terraform attacks map to at least one class, while validating each class's feasibility with proof-of-concept exploits.

\ToolName statically over-approximates data flow in HCL, so reported paths may be infeasible.
We manually validated all RQ1 paths and report RQ2 results as candidate security flows.
Manual validation confirms vulnerable flows rather than exploitability, which depends on the deployment context.
For our upstream reports, maintainer confirmation provides independent evidence of practical relevance and exploitability.

Finally, TerraDS covers only publicly accessible repositories and may not fully reflect private deployments, although its scale and recent update provide broad coverage of current public Terraform usage.
}

%% file: sections/related_work.tex
\section{Related Work}\label{sec:rw}

\tightpar{Contextualization within \iac}%
Managing cloud infrastructure through code has become widespread, with tools broadly divided into two categories~\cite{drosos2024infrastructure}. Configuration-based systems such as Ansible, Puppet, and Chef manage software on existing machines, while provisioning engines such as Terraform~\cite{terraform2025docs}, OpenTofu~\cite{opentofu2025docs}, Pulumi~\cite{pulumi2025docs}, and AWS CloudFormation~\cite{aws-cloudformation} create and manage cloud resources. This work focuses on the latter.

\tightpar{Security of \iac}
Research on \iac has largely focused on misconfiguration concerns rather than security issues. Prior work on configuration-based tools studied code smells and control-flow anomalies in Ansible~\cite{opdebeeck2022smelly,opdebeeck2023control}, Ansible fault patterns~\cite{hassan2022ansible}, security smells in Chef and Ansible~\cite{rahman2021security}, and security-smell taxonomies spanning multiple \iac tools, including Terraform~\cite{war2025securitysmells}. Other studies examined ordering faults and non-determinism in Puppet~\cite{sotiropoulos2020fault,shambaugh2016rehearsal}, Chef idempotency~\cite{hummer2013testing}, and bug patterns across Ansible, Puppet, and Chef~\cite{drosos2024infrastructure}. More recent work on provisioning-based \iac addresses testing and validation, including Pulumi testing and the PIPr dataset~\cite{sokolowski2024automated,sokolowski2024dataset}, metamorphic testing of \iac engines~\cite{Spielmann2026Metamorphic}, and semantic checks for Terraform~\cite{Qiu2024Semantic}. Our work instead focuses on security threats in the \iac ecosystem.

\tightpar{Software supply chain security}%
Software supply chain attacks exploit trust relationships across dependencies, components, and build infrastructure. Williams et al.~\cite{williams2025research} survey open challenges in dependency management, build integrity, and distribution, while Abu Ishgair et al.~\cite{abuishgair2024sok} systematize defenses by supply chain stage.
Torres-Arias et al.~\cite{torresarias2019intoto} introduce in-toto, which provides end-to-end integrity by cryptographically linking pipeline steps to their expected inputs and outputs. We identify analogous concerns in Terraform: modules can use caller-provided provider configurations, providers execute with the runner's OS identity, and state influences subsequent plans and operations.

\tightpar{Security of CI/CD pipelines}%
Recent work has examined security threats in CI/CD pipelines and \iac toolchains through attack taxonomies~\cite{pan2024ambush}, integrity-focused threat models~\cite{reichert2022integrity}, STRIDE-based analyses~\cite{dhandapani2025stride}, and evaluations of automated threat-modeling tools~\cite{vanlanduyt2024automation}.
Several studies characterize and mitigate excessive permissions, unpinned third-party actions, and injection risks in GitHub workflows~\cite{Characterizing,Mitigating,Quantifying}. Argus~\cite{argus} applies static taint analysis to detect code injection, COSSETER~\cite{cosseter} and Granite~\cite{granite} reduce workflow permissions statically and enforce them per step at runtime, and recent work hijacks LLM agents in CI workflows through GitHub comments~\cite{commentcontrol}.
Closest to our work, Tran et al.~\cite{tran2025terrara} introduce TerrARA, which applies STRIDE to Terraform configurations. 
In contrast, we analyze Terraform's execution model and trust boundaries to identify concrete attacker capabilities, such as module privilege inheritance, state integrity violations, and provider supply-chain compromise, and quantify their prevalence in real-world configurations.

\rev{\tightpar{\ToolName Comparison with Related Approaches}}
\label{subsec:related-approaches}
\input{sections/tflow_terraform_tool_comparison.tex}
\rev{\autoref{tab:tflow-comparison} compares \ToolName with different families of approaches.
First, misconfiguration scanners such as Checkov, KICS, Trivy/tfsec, and Snyk IaC detect known misconfigurations using attribute checks, resource-graph policies, normalized HCL representations, or plan-based rules~\cite{checkov,KICS2025,tfsec,snykSnykScan}.
Some of these tools resolve modules or resource relationships and support custom policies, but their rules identify predefined configuration patterns; they do not expose configurable source--sink reachability over explicit Terraform value-flow paths.}

\rev{Second, TerrARA~\cite{tran2025terrara} and Zodiac~\cite{Qiu2024Semantic} 
reason about system structure or configuration correctness respectively, rather than tracing attacker-influenced values through HCL expressions and module interfaces.}
\rev{In contrast, \ToolName constructs a typed propagation graph whose edges represent value transfer, connects inputs and outputs across module boundaries, and evaluates user-defined source--sink pairs derived from our Terraform execution-model threat analysis.}

\rev{These approaches are therefore complementary to \ToolName: existing tools identify local violations or model-level threats, while \ToolName determines whether a concrete value-propagation chain connects a designated source to a security-sensitive sink.}

%% file: sections/tflow_terraform_tool_comparison.tex
\begin{table}[t]
\centering
\caption{\rev{\ToolName compared with Terraform analysis tools.}}
\label{tab:tflow-comparison}
\scriptsize
\setlength{\tabcolsep}{1.4pt}
\renewcommand{\arraystretch}{1.08}

\begin{tabularx}{\columnwidth}{@{}
    >{\raggedright\arraybackslash}p{1.05cm}
    >{\raggedright\arraybackslash}X
    >{\centering\arraybackslash}p{0.48cm}
    >{\centering\arraybackslash}p{0.52cm}
    >{\centering\arraybackslash}p{0.48cm}
    >{\raggedright\arraybackslash}p{0.82cm}@{}
}
\toprule
\rev{\textbf{Tool}} &
\rev{\textbf{Focus and analysis basis}} &
\rev{\textbf{IM}} &
\rev{\textbf{S--S}} &
\rev{\textbf{Sec.}} &
\rev{\textbf{Ext.}} \\
\midrule

\rev{\textbf{\ToolName}} &
\rev{Security flow detection; typed HCL propagation graph} &
\rev{Yes} &
\rev{Yes} &
\rev{Yes} &
\rev{S/S spec.} \\

\rev{Checkov} &
\rev{Misconfigurations; attribute and graph policies} &
\rev{Yes} &
\rev{No} &
\rev{Yes} &
\rev{P/Y} \\

\rev{KICS} &
\rev{Misconfigurations; normalized HCL with Rego/OPA} &
\rev{Lim.} &
\rev{No} &
\rev{Yes} &
\rev{Rego} \\

\rev{Trivy / tfsec} &
\rev{Misconfigurations; static configuration and module evaluation} &
\rev{Yes} &
\rev{No} &
\rev{Yes} &
\rev{Rego} \\

\rev{Snyk IaC} &
\rev{Misconfigurations; source and plan security rules} &
\rev{Yes} &
\rev{No} &
\rev{Yes} &
\rev{Yes} \\

\rev{TerrARA} &
\rev{Threat modeling; enriched DFDs and STRIDE} &
\rev{M} &
\rev{No} &
\rev{Yes} &
\rev{TM rules} \\

\rev{Zodiac} &
\rev{Correctness; semantic and deployment-aware checks} &
\rev{Yes} &
\rev{No} &
\rev{No} &
\rev{Sem.} \\

\bottomrule
\end{tabularx}

\vspace{2pt}
\begin{minipage}{\columnwidth}
\scriptsize
\textit{\rev{Notes.}}
\rev{IM: inter-module analysis; S--S: configurable source--sink analysis; Sec.: security focus; Ext.: extension mechanism. Lim.: limited; M: architectural/threat-model reasoning rather than inter-module HCL analysis.
S/S: source/sink; P/Y: Python/YAML; TM: threat-model; Sem.: semantic checks.}
\end{minipage}
\end{table}

%% file: sections/conclusion.tex
\section{Conclusion}\label{sec:conclusion}

We present the first systematic security analysis of Terraform, deriving
\numThreatClasses threat classes from its execution model and trust boundaries.
Across \totalConfigs files, \ToolName identifies reachable paths for every analyzed
subclass, while only \rqThreeCoveragePct contain detectable defenses. \rev{Maintainers
confirmed all 11 upstream reports, most of which led to fixes},
demonstrating that these defenses are practical.

%% file: sections/appendix.tex
\section*{Ethical Considerations}
\label{subsec:ethics}

We conducted this research with attention to ethical considerations, particularly in the database collection, initial threat validation, and responsible disclosure stages. 

\tightpar{Database collection} We updated TerraDS~\cite{buhler2025terrads}, the largest public dataset of Terraform configurations, using the artifacts released by the TerraDS authors.
These artifacts ensure that the dataset only includes Terraform configurations from repositories with permissive licenses that allow research use.
We accounted for GitHub API rate limits during the crawl.

\tightpar{Threat validation} To validate the feasibility of the identified threats, we developed proof-of-concept exploits in controlled local environments using local Terraform providers and backends. We did not execute any exploits against the real cloud infrastructure environments. 

\tightpar{Responsible disclosure} In~\autoref{sec:rq1}, we identified real-world threats in Terraform configurations from Google, Microsoft, and AWS.
\rev{All reported findings are security-relevant.
For directly exploitable vulnerabilities}, we followed each organization's coordinated-disclosure process using its designated security reporting channel.
\rev{For hardening issues and missing defenses}, we contacted maintainers through standard development channels, such as GitHub issues and pull requests, and provided details about each issue and its fix.
Most teams responded, as shown in~\autoref{tab:rq1c-reports}.
For the remaining reports, we are still following up.
We have not publicly disclosed, and will not publicly disclose, any \rev{coordinated-disclosure} finding before the corresponding team has had an opportunity to address it.

\begin{table}[h]
  \centering
  \caption{\ToolName node kinds, HCL constructs, and origin.}
  \label{tab:node-kinds}
  \renewcommand{\arraystretch}{0.8}
  \scriptsize\setlength{\tabcolsep}{2pt}
  \begin{tabular}{@{}l l l@{}}
    \toprule
    \textbf{Kind} & \textbf{HCL Construct} & \textbf{Origin} \\
    \midrule
    variable             & \lstinline|variable "x" {}|              & Top-level     \\
    local                & \lstinline|locals { x = expr }|          & Top-level     \\
    output               & \lstinline|output "x" {}|                & Top-level     \\
    resource             & \lstinline|resource "T" "N" {}|          & Top-level     \\
    data                 & \lstinline|data "T" "N" {}|              & Top-level     \\
    \midrule
    provider\_config     & \lstinline|provider "aws" {}|            & Top-level     \\
    backend\_config      & \lstinline|backend "s3" {}|              & Nested        \\
    \midrule
    module\_input        & \lstinline|module "x" { var = expr }|   & Top-level arg \\
    module\_output       & \lstinline|output| exposed to parent     & Derived       \\
    builtin              & \lstinline|var.*|, \lstinline|path.*|    & Expression    \\
    \midrule
    local\_exec          & \lstinline|provisioner "local-exec" {}| & Nested        \\
    remote\_exec         & \lstinline|provisioner "remote-exec" {}|& Nested        \\
    depends\_on          & \lstinline|depends_on = [...]|           & Attribute     \\
    null\_resource\_triggers & \lstinline|triggers = {}|            & Attribute     \\
    templatefile         & \lstinline|templatefile(...)|            & Expression    \\
    user\_data           & \lstinline|user_data = "..."|            & Attribute     \\
    custom\_data         & \lstinline|custom_data = "..."|          & Attribute     \\
    \midrule
    file\_input          & \lstinline|file(...)|                    & Expression    \\
    tfstate\_input       & State file reference                     & Abstract      \\
    policy\_artifact     & Policy / OPA input                       & Abstract      \\
    log\_artifact        & CI/CD log target                         & Abstract      \\
    \bottomrule
  \end{tabular}
\end{table}

\section*{Open Science}
\rev{Following the USENIX Security open science policy, all artifacts are permanently archived on \href{https://zenodo.org/records/25193902}{Zenodo (TFlow artifact)}:
(i) the source code of \ToolName (\autoref{sec:implementation})
(ii) the assets, sources, and sinks of each threat subclass and the proof-of-concept exploits (\autoref{sec:attacks})
(iii) the 106 ground-truth correctness tests (\autoref{appx:rq1-test-suite});
(iv) the \ToolName results and manual validation of the 162 reported paths (\autoref{tab:rq1b-manual-validation}), and the \ToolName runs, KICS queries, and pattern search behind the upstream reports (\autoref{tab:rq1c-reports})
(v) the reachability results over TerraDS (\autoref{tab:dangerous-pairs})
(vi) the KICS/Rego defense detectors and their results (\autoref{tab:defense-policies}).
The updated TerraDS dataset used in our evaluation is available on \href{https://doi.org/10.5281/zenodo.20339474}{Zenodo (TerraDS v2)}.}

\section{\ToolName Implementation}
\label{subsec:internals}

\ToolName is a static analysis tool that operates in two stages: it first constructs a typed, directed propagation graph from a project's source files, then evaluates source-to-sink reachability queries over that graph.
\rev{Class~1, Subclass~4.2, and Class~5} threats are structural by nature.
A malicious module or untrusted provider is dangerous regardless of how it is wired into the configuration.
For all remaining subclasses (2.1--2.3, 3.1--3.3, 4.1), a threat is feasible only if value flow through the configuration creates a path from a controllable input to a dangerous sink. \ToolName determines this automatically for every project and every subclass. In order to detect the presence of source-sinks in the project, we analyze the Terraform configuration with KICS.
KICS is a static analysis tool that parses Terraform configurations and converts them into a normalized JSON representation over which Rego policies are evaluated.
KICS integrates the Open Policy Agent (OPA) engine and supports custom policies, which we use to implement our analysis.
We implement \customPolicies custom Rego policies to detect the source and sink constructs used in our threat analysis.

\noindent
\textbf{Graph construction.}
\ToolName parses each \lstinline|.tf| file with a standard HCL2 parser~\cite{pypiClientChallenge} and walks the resulting abstract syntax tree one block type at a time. The graph is a directed multigraph in which nodes represent HCL constructs and edges represent value flow between them.
Node kinds are assigned based on where in the AST the construct appears (\autoref{tab:node-kinds}).
Top-level blocks each produce a single node directly from their block header.
Nested constructs are considered as a distinct kind and produce their own node, e.g., provisioner blocks. 
Also we keep the flow edges from the parent block to the nested one, so that, for example, a \lstinline|resource| node has an edge to its nested \lstinline|provisioner| node.
Expression-level constructs that have no dedicated block \eg calls to \lstinline|templatefile()| produce pseudo-nodes derived from the expression itself rather than from a named block.
Every node carries a unique qualified identifier (e.g., \lstinline|module.vpc.var.cidr|) and its kind.
To detect flow, \ToolName scans every HCL attribute value for cross-node references. 
Every matched reference is resolved to a qualified node identifier and added to the graph as a directed edge pointing from the referenced node to the consuming attribute or block, encoding the direction of value flow.
Calls to \lstinline|templatefile()| and \lstinline|file()| inside attribute strings are detected separately and introduce pseudo-source nodes of kind \lstinline|templatefile| and \lstinline|file_input|, respectively, connected to the attribute that receives their return value.

\noindent
\textbf{Inter-module wiring.}
When a project uses multiple modules, \ToolName resolves and connects them together.
For local modules, the source path is resolved relative to the current directory and the child module is parsed recursively.
For registry or remote modules already fetched by \lstinline|terraform init|, the tool reads the \lstinline|.terraform/modules/modules.json| manifest to locate each module's cache directory.
Once a child module is parsed, its inputs and outputs are wired into the parent graph: each call argument \lstinline|module.child.var = expr| produces a \lstinline|module_input| node in the parent that flows into the corresponding \lstinline|variable| node inside the child, and each child \lstinline|output| block produces a \lstinline|module_output| node reachable from the parent as \lstinline|module.child.output_name|.
This produces a single unified propagation graph over the entire module tree, enabling cross-module reachability queries that track how values flow from the root configuration through multiple layers of module composition and back.

\noindent
\textbf{Reachability analysis.}
For each threat subclass, \ToolName runs a forward graph traversal from every node that matches the subclass's source specification.
Sources and sinks are selected by node kind and, where necessary, by a regular expression on the node's qualified identifier. For example, Subclass~2.3 selects only \lstinline|data| nodes whose identifier matches \lstinline|data.terraform_remote_state.*|, isolating remote-state data sources from generic data blocks.
The traversal is an iterative depth-first search over the adjacency list, maintaining a per-path visited set to avoid revisiting nodes. 
It terminates as soon as a matching sink is reached or the reachable subgraph is exhausted.
Because the graph over-approximates data flow by creating an edge for every syntactic reference, regardless of runtime conditions, a positive reachability result is a sound warning. 
The output is a per-project, per-subclass count of reachable paths, which directly supports the large-scale dataflow analysis conducted in RQ2 (\autoref{sec:rq2}) across all \totalRepos{} repositories in our dataset.
To the best of our knowledge, \ToolName is the first Terraform IaC analysis tool to combine an execution-model-grounded taxonomy with inter-module dataflow reachability analysis at this scale.

\section{RQ1: Correctness validation of \ToolName}
\label{appx:rq1-test-suite}
The suite follows the Terraform constructs and propagation rules supported by \ToolName. It covers declarations \eg variables, meta constructs \eg \lstinline|count| and execution constructs (provisioners, connections and file input). Expression tests cover interpolation, heredocs, operators, collections and objects, conditionals, for-expressions, splats, indexing, built-in context values, and functions. We enumerate all 121 core functions in Terraform~1.15.8 and verify that references in their arguments remain in the propagation graph~\cite{terraformFunctions2026}. This matches \ToolName's dataflow contract: it tracks referenced values without evaluating function results. Provider-defined functions follow the same syntax-level rule and their provider-specific semantics are outside our scope.
Module tests cover single-level, nested, and repeated local modules; input/output bridges; recursion; unresolved modules; and remote modules resolved through Terraform's installed-module manifest. Reachability tests validate selector matching, JSON-with-comments parsing, cycle avoidance, depth and path limits, zero-length and multiple paths, serialization, and the CLI runner. Finally, an end-to-end fixture is initialized and accepted by \lstinline|terraform validate| before its expected inter-module paths are checked. We use Terraform~1.15.8 and \lstinline|python-hcl2|~8.1.2.
\begin{table}[t]
    \centering
    \footnotesize
    \caption{Ground-truth correctness tests for \ToolName.}
    \label{tab:rq1a-ground-truth-tests}
    \setlength{\tabcolsep}{4pt}
    \renewcommand{\arraystretch}{0.6}
    \begin{tabular}{@{}l r@{}}
        \toprule
        \textbf{Test dimension} & \textbf{Tests} \\
        \midrule
        Reference and expression semantics       & 27 \\
        Terraform constructs and semantic nodes  & 20 \\
        Module resolution and inter-module wiring& 9  \\
        Reachability and negative-flow oracles   & 15 \\
        Configured threat subclasses             & 9  \\
        Graph model and serialization            & 9  \\
        CLI, repository runner, and aggregation  & 10 \\
        Terraform-validated end-to-end    & 3  \\
        Basic regression tests                   & 4  \\
        \midrule
        \textbf{Total}                           & \textbf{106} \\
        \bottomrule
    \end{tabular}
\end{table}
Negative tests verify that \lstinline|depends_on| expresses ordering rather than value flow, structural attribute edges do not connect unrelated fields, indexed traversals preserve the referenced output attribute, and aliased provider configurations remain distinct. They also verify independence from file discovery order and that node locations correspond to declarations rather than arbitrary first uses. These tests exposed defects during development; after correction, all 106 tests pass, including end-to-end tests for every configured subclass.

%% file: main.bbl
\begin{thebibliography}{10}

\bibitem{aws-cloudformation}
{Amazon Web Services}.
\newblock {AWS} {CloudFormation}.
\newblock \url{https://aws.amazon.com/cloudformation/}, 2026.
\newblock Accessed: 2026-08-10.

\bibitem{tfsec}
{Aqua Security}.
\newblock {tfsec}.
\newblock \url{https://github.com/aquasecurity/tfsec}, 2026.
\newblock Accessed: 2026-06-05.

\bibitem{atlantisGHSA5vwh}
{Atlantis Maintainers}.
\newblock {GHSA-5vwh-xc92-8h64}: {Plan-Hijack}: Unbound plan file and comment-arg write leading to apply-approval bypass.
\newblock \url{https://github.com/runatlantis/atlantis/security/advisories/GHSA-5vwh-xc92-8h64}, 2026.
\newblock Accessed: 2026-12-08.

\bibitem{begoug2025understanding}
Mahi Begoug, Ali Ouni, and Jasem Khelifi.
\newblock Understanding {AWS} provider dependency updates in infrastructure-as-code: Empirical study, taxonomy, and insights.
\newblock {\em {IEEE} Trans. Serv. Comput.}, 18(6):4318--4334, 2025.

\bibitem{buhler2025terrads}
Christoph B{\"{u}}hler, David Spielmann, Roland Meier, and Guido Salvaneschi.
\newblock {TerraDS}: {A} dataset for {Terraform} {HCL} programs.
\newblock In {\em {MSR}}, pages 654--658. {IEEE}, 2025.

\bibitem{KICS2025}
{Checkmarx}.
\newblock {KICS}: Keeping infrastructure as code secure.
\newblock \url{https://docs.kics.io/}, 2025.
\newblock Accessed: 2026-08-04.

\bibitem{openpolicyagent}
{Cloud Native Computing Foundation}.
\newblock {Open Policy Agent} documentation: {Rego} policy language.
\newblock \url{https://openpolicyagent.org/docs/policy-language}, 2026.

\bibitem{Quantifying}
Hassan~Onsori Delicheh, Alexandre Decan, and Tom Mens.
\newblock Quantifying security issues in reusable javascript actions in github workflows.
\newblock In {\em {MSR}}, pages 692--703. {ACM}, 2024.

\bibitem{Mitigating}
Hassan~Onsori Delicheh and Tom Mens.
\newblock Mitigating security issues in github actions.
\newblock In {\em EnCyCriS/SVM}, pages 6--11. {ACM} / {IEEE}, 2024.

\bibitem{dhandapani2025stride}
Sowmiya Dhandapani.
\newblock Enhancing software supply chain security through {STRIDE}-based threat modelling of {CI/CD} pipelines.
\newblock {\em CoRR}, abs/2506.06478, 2025.

\bibitem{drosos2024infrastructure}
Georgios{-}Petros Drosos, Thodoris Sotiropoulos, Georgios Alexopoulos, Dimitris Mitropoulos, and Zhendong Su.
\newblock When your infrastructure is a buggy program: Understanding faults in infrastructure as code ecosystems.
\newblock {\em Proc. {ACM} Program. Lang.}, 8({OOPSLA2}):2490--2520, 2024.

\bibitem{commentcontrol}
Neil Fendley, Zhengyu Liu, Aonan Guan, Jiacheng Zhong, and Yinzhi Cao.
\newblock Comment and control: Hijacking agentic workflows via context-grounded evolution.
\newblock {\em CoRR}, abs/2605.11229, 2026.

\bibitem{firefly2025stateofiac}
{Firefly}.
\newblock The state of infrastructure as code 2025.
\newblock \url{https://www.firefly.ai/state-of-iac-2025}, 2025.
\newblock Accessed: 2026-08-21.

\bibitem{gitlabTerraformSoftware}
{GitLab}.
\newblock {Terraform} in the software supply chain: Modules \& providers.
\newblock \url{https://about.gitlab.com/blog/terraform-as-part-of-software-supply-chain-part1-modules-and-providers/}, 2026.
\newblock Accessed: 2026-06-10.

\bibitem{Guerriero2019Adoption}
Michele Guerriero, Martin Garriga, Damian~A. Tamburri, and Fabio Palomba.
\newblock Adoption, support, and challenges of infrastructure-as-code: Insights from industry.
\newblock In {\em {ICSME}}, pages 580--589. {IEEE}, 2019.

\bibitem{terraformRegistryModules2026}
{HashiCorp}.
\newblock Find and use modules in the {Terraform} registry.
\newblock \url{https://developer.hashicorp.com/terraform/registry/modules/use}, 2026.
\newblock Accessed: 2026-08-04.

\bibitem{hashicorpTerraformSecurity}
{HashiCorp}.
\newblock {HCP Terraform} security model.
\newblock \url{https://developer.hashicorp.com/terraform/cloud-docs/architectural-details/security-model}, 2026.
\newblock Accessed: 2026-08-19.

\bibitem{terraform2025docs}
{HashiCorp}.
\newblock {Terraform} docs overview.
\newblock \url{https://developer.hashicorp.com/terraform/docs}, 2026.
\newblock Accessed: 2026-08-10.

\bibitem{terraformFunctions2026}
{HashiCorp}.
\newblock {Terraform} functions.
\newblock \url{https://developer.hashicorp.com/terraform/language/functions}, 2026.
\newblock Accessed: 2026-08-18.

\bibitem{terraformHCL2026}
{HashiCorp}.
\newblock {Terraform} language documentation.
\newblock \url{https://developer.hashicorp.com/terraform/language}, 2026.
\newblock Accessed: 2026-08-26.

\bibitem{terraformfundamentalsecurity}
{HashiCorp}.
\newblock {Terraform} security: 5 foundational practices.
\newblock \url{https://www.hashicorp.com/en/blog/terraform-security-5-foundational-practices}, 2026.
\newblock Accessed: 2026-08-19.

\bibitem{terraformCount2026}
{HashiCorp}.
\newblock The \texttt{count} meta-argument.
\newblock \url{https://developer.hashicorp.com/terraform/language/meta-arguments/count}, 2026.
\newblock Accessed: 2026-08-11.

\bibitem{terraformEnterpriseWorkspacePermissions2026}
{HashiCorp}.
\newblock Workspace permissions.
\newblock \url{https://developer.hashicorp.com/terraform/enterprise/users-teams-organizations/permissions/workspace}, 2026.
\newblock Accessed: 2026-12-08.

\bibitem{hassan2022ansible}
Mohammad~Mehedi Hassan and Akond Rahman.
\newblock As code testing: Characterizing test quality in open source {Ansible} development.
\newblock In {\em {ICST}}, pages 208--219. {IEEE}, 2022.

\bibitem{hummer2013testing}
Waldemar Hummer, Florian Rosenberg, F{\'{a}}bio Oliveira, and Tamar Eilam.
\newblock Testing idempotence for infrastructure as code.
\newblock In {\em Middleware}, volume 8275 of {\em Lecture Notes in Computer Science}, pages 368--388. Springer, 2013.

\bibitem{abuishgair2024sok}
Eman~Abu Ishgair, Juanita Gomez, Marcela~S. Melara, Alvaro~A. Cardenas, and Santiago Torres{-}Arias.
\newblock {SoK}: {A} defense-oriented evaluation of software supply chain security.
\newblock In {\em EuroS{\&}P}, pages 836--859. {IEEE}, 2026.

\bibitem{Characterizing}
Igibek Koishybayev, Aleksandr Nahapetyan, Raima Zachariah, Siddharth Muralee, Bradley Reaves, Alexandros Kapravelos, and Aravind Machiry.
\newblock Characterizing the security of github {CI} workflows.
\newblock In {\em {USENIX} Security Symposium}, pages 2747--2763. {USENIX} Association, 2022.

\bibitem{vanlanduyt2024automation}
Dimitri~Van Landuyt, Laurens Sion, Walewein Philips, and Wouter Joosen.
\newblock From automation to {CI/CD:} a comparative evaluation of threat modeling tools.
\newblock In {\em SecDev}, pages 35--45. {IEEE}, 2024.

\bibitem{pentestpartnersTerraformCloud}
Jack McBride.
\newblock {Terraform Cloud} token abuse turns speculative plan into remote code execution.
\newblock \url{https://www.pentestpartners.com/security-blog/terraform-token-abuse-speculative-plan/}, 2026.
\newblock Accessed: 2026-06-05.

\bibitem{granite}
Mojtaba Moazen, Amir~M. Ahmadian, and Musard Balliu.
\newblock Granite: Granular runtime enforcement for github actions permissions.
\newblock {\em CoRR}, abs/2512.11602, 2025.

\bibitem{argus}
Siddharth Muralee, Igibek Koishybayev, Aleksandr Nahapetyan, Greg Tystahl, Bradley Reaves, Antonio Bianchi, William Enck, Alexandros Kapravelos, and Aravind Machiry.
\newblock {ARGUS:} {A} framework for staged static taint analysis of github workflows and actions.
\newblock In {\em {USENIX} Security Symposium}, pages 6983--7000. {USENIX} Association, 2023.

\bibitem{cve201919316}
{National Vulnerability Database}.
\newblock {CVE-2019-19316}: {HashiCorp} {Terraform} {Azure} backend cleartext transmission of state and {SAS} tokens.
\newblock \url{https://nvd.nist.gov/vuln/detail/CVE-2019-19316}, 2019.
\newblock Accessed: 2026-12-08.

\bibitem{cve202513432}
{National Vulnerability Database}.
\newblock {CVE-2025-13432}: {HashiCorp} {Terraform} {Enterprise} unauthorized workspace state version modification.
\newblock \url{https://nvd.nist.gov/vuln/detail/CVE-2025-13432}, 2025.
\newblock Accessed: 2026-12-08.

\bibitem{githubGitHubOffensive}
{offensive-actions}.
\newblock {terraform-provider-statefile-rce}.
\newblock \url{https://github.com/offensive-actions/terraform-provider-statefile-rce}, 2026.
\newblock Accessed: 2026-06-05.

\bibitem{opdebeeck2022smelly}
Ruben Opdebeeck, Ahmed Zerouali, and Coen~De Roover.
\newblock Smelly variables in {Ansible} infrastructure code: Detection, prevalence, and lifetime.
\newblock In {\em {MSR}}, pages 61--72. {ACM}, 2022.

\bibitem{opdebeeck2023control}
Ruben Opdebeeck, Ahmed Zerouali, and Coen~De Roover.
\newblock Control and data flow in security smell detection for infrastructure as code: Is it worth the effort?
\newblock In {\em {MSR}}, pages 534--545. {IEEE}, 2023.

\bibitem{opentofu2025docs}
{OpenTofu}.
\newblock {OpenTofu} documentation.
\newblock \url{https://opentofu.org/docs/}, 2026.
\newblock Accessed: 2026-08-10.

\bibitem{dalla2020toward}
Stefano~Dalla Palma, Dario~Di Nucci, Fabio Palomba, and Damian~Andrew Tamburri.
\newblock Toward a catalog of software quality metrics for infrastructure code.
\newblock {\em J. Syst. Softw.}, 170:110726, 2020.

\bibitem{pan2024ambush}
Ziyue Pan, Wenbo Shen, Xingkai Wang, Yutian Yang, Rui Chang, Yao Liu, Chengwei Liu, Yang Liu, and Kui Ren.
\newblock Ambush from all sides: Understanding security threats in open-source software {CI/CD} pipelines.
\newblock {\em {IEEE} Trans. Dependable Secur. Comput.}, 21(1):403--418, 2024.

\bibitem{plerionHackingTerraform}
{Plerion}.
\newblock Hacking {Terraform} state for privilege escalation.
\newblock \url{https://www.plerion.com/blog/hacking-terraform-state-for-privilege-escalation}, 2026.
\newblock Accessed: 2026-01-08.

\bibitem{checkov}
{Prisma Cloud}.
\newblock {Checkov}.
\newblock \url{https://www.checkov.io/}, 2026.
\newblock Accessed: 2026-08-10.

\bibitem{mediumErosionTrust}
Fran{\c{c}}ois Proulx.
\newblock Erosion of trust: Unmasking supply chain vulnerabilities in the {Terraform} registry.
\newblock \url{https://medium.com/boostsecurity/erosion-of-trust-unmasking-supply-chain-vulnerabilities-in-the-terraform-registry-2af48a7eb2}, 2026.
\newblock Accessed: 2026-06-05.

\bibitem{pulumi2025docs}
{Pulumi}.
\newblock {Pulumi} docs.
\newblock \url{https://www.pulumi.com/docs/}, 2026.
\newblock Accessed: 2026-08-10.

\bibitem{pypiClientChallenge}
{PyPI}.
\newblock {python-hcl2}.
\newblock \url{https://pypi.org/project/python-hcl2/}, 2026.
\newblock Accessed: 2026-05-29.

\bibitem{Qiu2024Semantic}
Yiming Qiu, Patrick Tser~Jern Kon, Ryan Beckett, and Ang Chen.
\newblock Unearthing semantic checks for cloud infrastructure-as-code programs.
\newblock In {\em {SOSP}}, pages 574--589. {ACM}, 2024.

\bibitem{rahman2019seven}
Akond Rahman, Chris Parnin, and Laurie~A. Williams.
\newblock The seven sins: security smells in infrastructure as code scripts.
\newblock In {\em {ICSE}}, pages 164--175. {IEEE} / {ACM}, 2019.

\bibitem{rahman2021security}
Akond Rahman, Md.~Rayhanur Rahman, Chris Parnin, and Laurie~A. Williams.
\newblock Security smells in {Ansible} and {Chef} scripts: {A} replication study.
\newblock {\em {ACM} Trans. Softw. Eng. Methodol.}, 30(1):3:1--3:31, 2021.

\bibitem{reichert2022integrity}
Beatriz~Michelson Reichert and Rafael~R. Obelheiro.
\newblock An integrity-focused threat model for software development pipelines.
\newblock {\em CoRR}, abs/2211.06249, 2022.

\bibitem{Saavedra2022Glitch}
Nuno Saavedra and Jo{\~{a}}o~F. Ferreira.
\newblock {GLITCH:} automated polyglot security smell detection in infrastructure as code.
\newblock In {\em {ASE}}, pages 47:1--47:12. {ACM}, 2022.

\bibitem{shambaugh2016rehearsal}
Rian Shambaugh, Aaron Weiss, and Arjun Guha.
\newblock Rehearsal: a configuration verification tool for {Puppet}.
\newblock In {\em {PLDI}}, pages 416--430. {ACM}, 2016.

\bibitem{snykGitFlopsDangers}
{Snyk}.
\newblock {GitFlops}: The dangers of {Terraform} automation platforms.
\newblock \url{https://labs.snyk.io/resources/gitflops-dangers-of-terraform-automation-platforms/}, 2026.
\newblock Accessed: 2026-06-10.

\bibitem{snykSnykScan}
{Snyk}.
\newblock {Snyk IaC}.
\newblock \url{https://docs.snyk.io/scan-fix-and-prevent/scan-with-snyk/snyk-iac}, 2026.
\newblock Accessed: 2026-06-05.

\bibitem{sokolowski2024automated}
Daniel Sokolowski, David Spielmann, and Guido Salvaneschi.
\newblock Automated infrastructure as code program testing.
\newblock {\em {IEEE} Trans. Software Eng.}, 50(6):1585--1599, 2024.

\bibitem{sokolowski2024dataset}
Daniel Sokolowski, David Spielmann, and Guido Salvaneschi.
\newblock The {PIPr} dataset of public infrastructure as code programs.
\newblock In {\em {MSR}}, pages 498--503. {ACM}, 2024.

\bibitem{sotiropoulos2020fault}
Thodoris Sotiropoulos, Dimitris Mitropoulos, and Diomidis Spinellis.
\newblock Practical fault detection in {Puppet} programs.
\newblock In {\em {ICSE}}, pages 26--37. {ACM}, 2020.

\bibitem{Spielmann2026Metamorphic}
David Spielmann, George Zakhour, Dominik Arnold, Matteo Biagiola, Roland Meier, and Guido Salvaneschi.
\newblock Metamorphic testing for infrastructure-as-code engines.
\newblock {\em Proc. {ACM} Program. Lang.}, 10({OOPSLA1}):737--765, 2026.

\bibitem{terrascan}
{Tenable}.
\newblock {Terrascan}: Detect compliance and security violations across infrastructure as code.
\newblock \url{https://github.com/tenable/terrascan}, 2026.
\newblock Accessed: 2026-06-05.

\bibitem{torresarias2019intoto}
Santiago Torres{-}Arias, Hammad Afzali, Trishank~Karthik Kuppusamy, Reza Curtmola, and Justin Cappos.
\newblock {in-toto}: Providing farm-to-table guarantees for bits and bytes.
\newblock In {\em {USENIX} Security Symposium}, pages 1393--1410. {USENIX} Association, 2019.

\bibitem{tran2025terrara}
Anh{-}Duy Tran, Laurens Sion, Koen Yskout, and Wouter Joosen.
\newblock {TerrARA}: Automated security threat modeling for infrastructure as code.
\newblock In {\em {CODASPY}}, pages 269--280. {ACM}, 2025.

\bibitem{cosseter}
Greg Tystahl, Jonah Ghebremichael, Siddharth Muralee, Sourag Cherupattamoolayil, Antonio Bianchi, Aravind Machiry, Alexandros Kapravelos, and William Enck.
\newblock {COSSETER:} github actions permission reduction using demand-driven static analysis.
\newblock In {\em {SP}}, pages 2628--2645. {IEEE}, 2026.

\bibitem{war2025securitysmells}
Aicha War, Serge~Lionel Nikiema, Jordan Samhi, Jacques Klein, and Tegawend{\'{e}}~F. Bissyand{\'{e}}.
\newblock Security smells in infrastructure as code: a taxonomy update beyond the seven sins.
\newblock {\em CoRR}, abs/2509.18761, 2025.

\bibitem{williams2025research}
Laurie~A. Williams, Giacomo Benedetti, Sivana Hamer, Ranindya Paramitha, Imranur Rahman, Mahzabin Tamanna, Greg Tystahl, Nusrat Zahan, Patrick Morrison, Yasemin Acar, Michel Cukier, Christian K{\"{a}}stner, Alexandros Kapravelos, Dominik Wermke, and William Enck.
\newblock Research directions in software supply chain security.
\newblock {\em {ACM} Trans. Softw. Eng. Methodol.}, 34(5):146:1--146:38, 2025.

\end{thebibliography}
